\pdfoutput=1
\documentclass{aa}

\usepackage{graphicx}
\usepackage{amsmath}
\usepackage{txfonts}
\usepackage{booktabs}
\usepackage{xcolor}
\usepackage{hyperref}
\usepackage{orcidlink}
\definecolor{linkblue}{rgb}{0.08, 0.20, 0.50}
\hypersetup{colorlinks=true, linkcolor=linkblue, citecolor=linkblue, urlcolor=linkblue}

\newcommand{\Gaia}{\textit{Gaia}}
\newcommand{\getgaia}{\textsc{GetGaia}}
\newcommand{\masyr}{\,{\rm mas\,yr^{-1}}}

\newcommand{\kms}{\,{\rm km\,s^{-1}}}

\newcommand{\sigR}{\sigma_{R}}
\newcommand{\sigT}{\sigma_{T}}
\newcommand{\siglos}{\sigma_{\rm los}}
\newcommand{\vlos}{v_{\rm los}}
\newcommand{\betapos}{\beta_{\rm POS}}
\newcommand{\Rh}{R_{\rm h}}
\newcommand{\Neff}{N_{\rm eff}}

\providecommand{\rdash}{\ifmmode\mbox{--}\else--\fi}
\newcommand{\nAxesDlnLRange}{2.3\rdash 3.6}
\newcommand{\nAxesNMajor}{the three}
\newcommand{\nAxesNames}{Fornax, Sculptor, and Ursa~Minor}
\newcommand{\nAxesSigRange}{2.7\rdash 3.7}
\newcommand{\nBooIVErrRatio}{four}
\newcommand{\nBooIVGmin}{20.3}
\newcommand{\nBooIVN}{six}
\newcommand{\nCalClustersGmax}{18}
\newcommand{\nCalColourPmDecClusters}{2 \pm 2}
\newcommand{\nCalColourPmDecDwarfs}{-2 \pm 3}
\newcommand{\nCalColourPmRaClusters}{2 \pm 2}
\newcommand{\nCalColourPmRaDwarfs}{1 \pm 2}
\newcommand{\nCalCrowdHigh}{1.34}
\newcommand{\nCalCrowdLow}{1.01\rdash 1.05}
\newcommand{\nCalCrowdMid}{1.11}
\newcommand{\nCalDensMax}{30}
\newcommand{\nCalErrK}{1.057}
\newcommand{\nCalFloor}{5.4 \pm 0.6}
\newcommand{\nCalGgLargeAmp}{4.0}
\newcommand{\nCalGgLargeScale}{13}
\newcommand{\nCalGgSmallAmp}{6.6}
\newcommand{\nCalGgSmallScale}{0.24}
\newcommand{\nCalGlide}{6.1}
\newcommand{\nCalGofMax}{3}
\newcommand{\nCalInflPlx}{1.050}
\newcommand{\nCalInflPlxRange}{1.045\rdash 1.052}
\newcommand{\nCalInflPm}{1.057}
\newcommand{\nCalInflPmBright}{1.08\rdash 1.11}
\newcommand{\nCalInflPmRange}{1.053\rdash 1.063}
\newcommand{\nCalIpdMax}{2}
\newcommand{\nCalKDwarfs}{0.99\rdash 1.08}
\newcommand{\nCalKFnx}{1.08}
\newcommand{\nCalKScl}{1.06}
\newcommand{\nCalNClusters}{24}
\newcommand{\nCalNClustersPlx}{six}
\newcommand{\nCalOffsetPmErr}{1\rdash 4}
\newcommand{\nCalOffsetPmMax}{4}
\newcommand{\nCalPlxLargeAmp}{8.6}
\newcommand{\nCalPlxLargeScale}{5}
\newcommand{\nCalPlxSmallClusters}{3.5 \pm 4.6}
\newcommand{\nCalPlxSmallClustersDrThree}{30 \pm 28}
\newcommand{\nCalPmLargeAmp}{3.9 \pm 0.7}
\newcommand{\nCalPmLargeRaw}{19}
\newcommand{\nCalPmLargeScale}{13 \pm 2}
\newcommand{\nCalPmSmallDwarfs}{18 \pm 5}
\newcommand{\nCalPmSmallDwarfsGrad}{4 \pm 9}
\newcommand{\nCalPmSmallEdr}{400}
\newcommand{\nCalPmSmallFaint}{3 \pm 29}
\newcommand{\nCalPmSmallFaintG}{20.75}
\newcommand{\nCalPmSmallQso}{1 \pm 3}
\newcommand{\nCalQsoGmax}{20}
\newcommand{\nCalQsoN}{2.40}
\newcommand{\nCalQsoNCov}{794\,000}
\newcommand{\nCalVisMin}{eight}
\newcommand{\nComExclErrAfter}{9}
\newcommand{\nComExclErrBefore}{15}
\newcommand{\nComExclPmOffset}{0.22}
\newcommand{\nComExclPmOffsetSig}{11}
\newcommand{\nCstarGcross}{19.0}
\newcommand{\nCstarNStars}{426\,538}
\newcommand{\nCstarRatioTwentyOne}{3.8}
\newcommand{\nDiscordantNSigma}{3}
\newcommand{\nDiscordantOfAllPctRange}{0.3\rdash 4.4}
\newcommand{\nDrFiveErrRatio}{0.35}
\newcommand{\nDrFiveNeffRange}{7\rdash 16}
\newcommand{\nDrFourVlosCommon}{49}
\newcommand{\nDrFourVlosErr}{8}
\newcommand{\nDrFourVlosErrOurs}{1.6}
\newcommand{\nDrFourVlosGmax}{17.5}
\newcommand{\nDrFourVlosN}{74}
\newcommand{\nDrFourVlosOffset}{1.4 \pm 1.2}
\newcommand{\nDrFourVlosOurs}{10\,151}
\newcommand{\nDraAllStarsBias}{36}
\newcommand{\nDraAnnPMPrec}{33}
\newcommand{\nDraAxesSig}{0.4}
\newcommand{\nDraBetaPosRh}{0.25^{+0.36}_{-0.67}}
\newcommand{\nDraBetaThreeRh}{0.68^{+0.16}_{-0.29}}
\newcommand{\nDraBetaThreeRhPuls}{0.73^{+0.14}_{-0.24}}
\newcommand{\nDraEpsFixedBias}{24}
\newcommand{\nDraFaintWidth}{0.94}
\newcommand{\nDraGlosDBic}{0.1}
\newcommand{\nDraGlosDBicPuls}{-1.3}
\newcommand{\nDraIIExclN}{two}

\newcommand{\nDraIIExclSigAfter}{1.7}
\newcommand{\nDraIIExclSigBefore}{2.9}
\newcommand{\nDraIIExclWeight}{78}
\newcommand{\nDraNPuls}{144}
\newcommand{\nDraPmLosDev}{2.1}
\newcommand{\nDraPmLosDevPuls}{2.7}
\newcommand{\nDraPmLosRatio}{0.72^{+0.15}_{-0.12}}
\newcommand{\nDraPmLosRatioPuls}{0.66^{+0.14}_{-0.11}}
\newcommand{\nDraPriorMaxKms}{2.2}
\newcommand{\nDraPulsRms}{14}
\newcommand{\nDraSigLosPuls}{9.82^{+0.23}_{-0.23}}
\newcommand{\nDraSigLosPulsChange}{8}
\newcommand{\nDraSigMajor}{7.1^{+2.2}_{-1.7}}
\newcommand{\nDraSigMinor}{6.0^{+2.0}_{-1.5}}
\newcommand{\nDraSigRLosDev}{1.3}
\newcommand{\nDraSigRLosDevPuls}{1.8}
\newcommand{\nDraSigTLosDev}{1.6}
\newcommand{\nDraSigTLosDevPuls}{2.0}
\newcommand{\nDzErrRange}{0.1\rdash 0.3}
\newcommand{\nEpsRange}{0.0\rdash 0.5}
\newcommand{\nErrContrast}{97}
\newcommand{\nErrDensMax}{80}
\newcommand{\nErrFiveMax}{150}
\newcommand{\nErrFiveMin}{2.7}
\newcommand{\nErrKZero}{1.059}
\newcommand{\nErrKZeroErr}{0.007}
\newcommand{\nErrMedianRatioRange}{5.2\rdash 38}
\newcommand{\nErrNBins}{22}
\newcommand{\nErrSlope}{1.97 \pm 0.29}
\newcommand{\nErrSlopePlxClusters}{0.42 \pm 0.02}
\newcommand{\nErrSlopePlxDwarfs}{1.18 \pm 0.29}
\newcommand{\nFFitRange}{0.99\rdash 1.02}
\newcommand{\nFFixedBiasRange}{$-5$ to $+8$}
\newcommand{\nFPriorRange}{0.95\rdash 1.00}
\newcommand{\nFPriorSys}{0.02}
\newcommand{\nFnxAxesSig}{3.7}
\newcommand{\nFnxBetaAxes}{0.54^{+0.11}_{-0.15}}
\newcommand{\nFnxBetaPosGlobal}{0.39^{+0.10}_{-0.12}}
\newcommand{\nFnxBetaPosHalfRh}{0.40^{+0.16}_{-0.22}}
\newcommand{\nFnxBetaPosRh}{0.34^{+0.13}_{-0.16}}
\newcommand{\nFnxBetaPosTwoRh}{0.39^{+0.15}_{-0.20}}
\newcommand{\nFnxBetaThreeRh}{0.30^{+0.20}_{-0.31}}
\newcommand{\nFnxFFixedBias}{8}

\newcommand{\nFnxN}{28521}
\newcommand{\nFnxNAnnPM}{five}
\newcommand{\nFnxNv}{3085}
\newcommand{\nFnxPmLosDev}{2.1}
\newcommand{\nFnxPmLosRatio}{1.13^{+0.06}_{-0.06}}
\newcommand{\nFnxPmStatErr}{5}
\newcommand{\nFnxPmSysA}{5 \pm 7}
\newcommand{\nFnxSclNAnnPM}{five annuli each}
\newcommand{\nFnxSigMajor}{14.7^{+0.9}_{-0.8}}
\newcommand{\nFnxSigMinor}{10.0^{+1.6}_{-1.4}}
\newcommand{\nFnxSigRDevDP}{1.9}
\newcommand{\nFnxSigRGlobal}{14.9^{+1.0}_{-0.9}}
\newcommand{\nFnxSigRLosDev}{3.2}
\newcommand{\nFnxSigRPrec}{6}
\newcommand{\nFnxSigTDevDP}{0.3}
\newcommand{\nFnxSigTGlobal}{11.6^{+1.1}_{-1.0}}
\newcommand{\nFnxVrotErrLimit}{0.50}
\newcommand{\nFnxVrotErrNoField}{0.32}
\newcommand{\nFreeOffsetsBiasMax}{0.06}
\newcommand{\nGlosBicFavoredList}{Sculptor and Sextans}
\newcommand{\nGlosBicFavoredValues}{$-3.6$ and $-4.2$}
\newcommand{\nGlosDetectedList}{Sculptor, Draco, Ursa~Minor, and Sextans}
\newcommand{\nHstDraDevMajor}{1.1}
\newcommand{\nHstDraDevMinor}{0.8}
\newcommand{\nHstDraNFields}{five}
\newcommand{\nHstDraProfDevMax}{1.8}
\newcommand{\nHstDraProfN}{three}
\newcommand{\nHstSclDevMax}{1.3}
\newcommand{\nJitterChiSq}{6.5}

\newcommand{\nJitterCov}{4.1 \pm 0.8}
\newcommand{\nJitterCovVetted}{0.5 \pm 0.5}

\newcommand{\nJitterKms}{2.2}
\newcommand{\nJitterN}{2792}
\newcommand{\nJitterVar}{4.8 \pm 0.6}
\newcommand{\nKRangeWG}{1.00\rdash 1.80}
\newcommand{\nLeoIDpmdec}{0.059}
\newcommand{\nLeoIDvt}{72}
\newcommand{\nLeoIIN}{498}
\newcommand{\nLeoIINv}{291}
\newcommand{\nLeoIMemN}{1\,359}
\newcommand{\nLeoIMemShift}{-0.054 \pm 0.010}
\newcommand{\nLeoIQsoDrFour}{0.000 \pm 0.008}
\newcommand{\nLeoIQsoDrThree}{+0.054 \pm 0.021}
\newcommand{\nLeoIQsoN}{127}
\newcommand{\nLeoIQsoRadius}{1}
\newcommand{\nLitSigLosDevMax}{1.8}
\newcommand{\nLitVlosMedian}{0.2}
\newcommand{\nLitVlosScatter}{0.7}

\newcommand{\nMemBlindMaxChange}{0.7}
\newcommand{\nMemBlindNAdded}{12\rdash 24}
\newcommand{\nMemBlindStatMax}{9}
\newcommand{\nMemBlindVsRefMaxChange}{3}
\newcommand{\nMemFieldMaxChange}{0.7}
\newcommand{\nMemJackN}{eight}
\newcommand{\nMemJackPmChangeMax}{10}
\newcommand{\nMemJackStatFracMax}{0.4}
\newcommand{\nMemOffGmax}{20.5}
\newcommand{\nMemOffLosChangeRange}{$-1.4$ to $+1.1$}
\newcommand{\nMemOffMag}{0.3}
\newcommand{\nMemOffNRange}{15\rdash 1630}
\newcommand{\nMemOffPmChangeRange}{$-1.5$ to $+3.8$}
\newcommand{\nMemThresholdMaxChange}{0.2}
\newcommand{\nMinNeffGlobal}{five}
\newcommand{\nMinNeffProfile}{25}
\newcommand{\nNDiscordantRange}{9\rdash 91}
\newcommand{\nNQsoRange}{112\rdash 6694}
\newcommand{\nNSysBeyondTip}{30}
\newcommand{\nNSysDistanceMaxDiff}{21}
\newcommand{\nNSysPaper}{103}
\newcommand{\nNSysRecovered}{63}
\newcommand{\nNSysTried}{107}
\newcommand{\nNeffBelowNames}{Carina}
\newcommand{\nNeffBelowVerb}{does}
\newcommand{\nNeffGlobalOnlyNames}{Sextans}
\newcommand{\nNeffLosRange}{236\rdash 2762}
\newcommand{\nNeffProfileNames}{Fornax, Sculptor, Draco, and Ursa~Minor}
\newcommand{\nNeffZeroNames}{Leo~I and Leo~II}
\newcommand{\nNoDensityBiasRange}{0\rdash 3}
\newcommand{\nNoFloorBiasRange}{2\rdash 3}
\newcommand{\nNoJitterBiasRange}{1.2\rdash 4.7}
\newcommand{\nNvMultiRange}{111\rdash 1262}
\newcommand{\nPerspGradRange}{0.8\rdash 6.3}
\newcommand{\nPmCutInfoRange}{2\rdash 4}
\newcommand{\nPmCutOneNone}{Fornax and Sextans}
\newcommand{\nPmFloor}{4.3}
\newcommand{\nPmMaxError}{5}
\newcommand{\nPmMeasuredNames}{Fornax, Sculptor, Draco, Ursa~Minor, and Sextans}
\newcommand{\nPmSysACombined}{5 \pm 6}
\newcommand{\nPmSysAMagA}{4 \pm 8}
\newcommand{\nPmSysAMagB}{2 \pm 6}
\newcommand{\nPmSysAUpper}{23}
\newcommand{\nPmSysAmpUpper}{4.8}
\newcommand{\nPmSysDSigmaMax}{0.2}
\newcommand{\nPmSysEdrAmp}{20}
\newcommand{\nPmSysEdrUpperRatio}{4.2}
\newcommand{\nPmSysEdrUpperRatioVar}{17}
\newcommand{\nPmSysLimitBiasRange}{0.9\rdash 3.0}
\newcommand{\nPmSysLimitLevel}{95}
\newcommand{\nPmSysMagA}{19}
\newcommand{\nPmSysMagB}{20}
\newcommand{\nPmSysMaxSignif}{0.9}
\newcommand{\nPmSysMaxSignifName}{Ursa Minor}
\newcommand{\nPmSysNFields}{80}
\newcommand{\nPmSysNShuffles}{30}
\newcommand{\nPmSysNullRatioRange}{0.8\rdash 1.1}
\newcommand{\nPmSysRecovered}{87}
\newcommand{\nPmSysResponseLow}{0.4}
\newcommand{\nPmSysResponseMean}{0.9}
\newcommand{\nPmSysSampleVar}{29}
\newcommand{\nPriorAmpMaxDev}{1.4}
\newcommand{\nPriorLenHalfBand}{19}
\newcommand{\nPriorLenHalfMax}{3.1}
\newcommand{\nPriorLenHalfRms}{0.6}
\newcommand{\nPriorLenTwiceMax}{2.0}
\newcommand{\nPriorLenTwiceRms}{0.5}
\newcommand{\nPulsNTotal}{190}
\newcommand{\nPulsOthersMax}{0.07}
\newcommand{\nQsoOffsetMax}{7}
\newcommand{\nQsoOffsetMedian}{3}
\newcommand{\nQsoRadius}{3}
\newcommand{\nRangeAnnLosPrec}{3.8\rdash 5.9}
\newcommand{\nRangeAnnLosWords}{one to eight}
\newcommand{\nRangeAnnPMPrec}{14\rdash 18}
\newcommand{\nRangeSigLosPrec}{1.4\rdash 4.8}
\newcommand{\nRangeSmoothLosPrec}{2\rdash 6}
\newcommand{\nRejAboveOneNames}{Carina~III and Grus~II}
\newcommand{\nRejDispLosMax}{0.14}
\newcommand{\nRejDispLosMaxName}{Leo~I}
\newcommand{\nRejDispLosOthersMax}{0.06}
\newcommand{\nRejDispLosSigmaMax}{0.5}
\newcommand{\nRejDispPmMax}{0.1}
\newcommand{\nRejDpmMedian}{1.8}
\newcommand{\nRejDpmSigmaMedian}{0.08}
\newcommand{\nRejLostNames}{Leo~VI, Aquarius~II, LGS~3, NGC~147, and Andromeda~II}
\newcommand{\nRejMembersLostMedian}{11}
\newcommand{\nRejNRuns}{63}
\newcommand{\nRejNStill}{58}
\newcommand{\nRejSampleDpmMax}{1.0}
\newcommand{\nRobustNGal}{5}
\newcommand{\nRotErrRatioN}{six}
\newcommand{\nRotErrRatioRange}{1.2\rdash 3.0}
\newcommand{\nScaleMaxMax}{1.16}
\newcommand{\nScaleMaxRange}{1.01\rdash 1.16}
\newcommand{\nSclAxesSig}{2.7}
\newcommand{\nSclBetaAxes}{0.42^{+0.10}_{-0.13}}
\newcommand{\nSclBetaPosGlobal}{0.22^{+0.14}_{-0.17}}
\newcommand{\nSclBetaPosHalfRh}{-0.04^{+0.28}_{-0.38}}
\newcommand{\nSclBetaPosRh}{0.14^{+0.20}_{-0.26}}
\newcommand{\nSclBetaPosTwoRh}{0.39^{+0.15}_{-0.21}}
\newcommand{\nSclBetaThreeRh}{0.19^{+0.24}_{-0.45}}
\newcommand{\nSclFaintWidth}{1.00}
\newcommand{\nSclGlos}{4.8 \pm 1.2}
\newcommand{\nSclGlosPA}{216}
\newcommand{\nSclKTolstoy}{2.39 \pm 0.12}

\newcommand{\nSclPmLosRatio}{1.02^{+0.06}_{-0.06}}
\newcommand{\nSclPmStatErr}{5}
\newcommand{\nSclSigMajor}{11.0^{+0.8}_{-0.8}}
\newcommand{\nSclSigMinor}{8.4^{+0.7}_{-0.6}}
\newcommand{\nSclSigRPrec}{7}
\newcommand{\nSexAllStarsBias}{37}
\newcommand{\nSexFaintWidth}{0.97}
\newcommand{\nSexKTolstoy}{2.41 \pm 0.27}
\newcommand{\nSexSigRSN}{0.9}
\newcommand{\nSexSigTSN}{3.1}
\newcommand{\nSigmaMuFarRange}{7\rdash 8}
\newcommand{\nSigmaMuNearRange}{12\rdash 25}
\newcommand{\nStrictAboveOneNames}{IC~10 and Leo~A}
\newcommand{\nStrictDispLosSigmaMax}{1.1}
\newcommand{\nStrictDispPmChangeMax}{4}
\newcommand{\nStrictSampleStarsLost}{8\rdash 35}
\newcommand{\nSysCmpBeyond}{eight galaxies differ by more than $2\sigma$, where eight are expected in two dimensions, and only Bo\"otes~IV by more than $3\sigma$}
\newcommand{\nSysCmpFracOne}{72}
\newcommand{\nSysCmpFracTwo}{96}
\newcommand{\nSysCmpN}{58}
\newcommand{\nSysCmpNBelowFloor}{38}
\newcommand{\nSysCmpNPace}{38}
\newcommand{\nSysCmpStatRatioDrThree}{2.8}
\newcommand{\nSysCmpStatRatioPace}{2.5}
\newcommand{\nSysCmpTotMedian}{19}
\newcommand{\nSysCmpTotRatioDrThree}{3.3}
\newcommand{\nSysCmpTotRatioPace}{3.1}
\newcommand{\nSysDominatedNames}{Fornax and Sculptor}
\newcommand{\nSysHighAmp}{20}
\newcommand{\nSysHighBiasRange}{15\rdash 40}
\newcommand{\nSysHighCorBiasRange}{$-2$ to $+10$}
\newcommand{\nSysLargeCorBiasRange}{$-4$ to $+3$}
\newcommand{\nSysLargeScale}{1}
\newcommand{\nSysLowAmp}{10}
\newcommand{\nSysLowBiasRange}{4\rdash 12}
\newcommand{\nSysLowCorBiasRange}{$-1$ to $+5$}
\newcommand{\nSysNReal}{40}
\newcommand{\nSysPmErrMedian}{3}
\newcommand{\nSysPmErrRange}{2\rdash 3}
\newcommand{\nSysSmallCorBiasRange}{$+5$ to $+18$}
\newcommand{\nSysSmallScale}{0.1}
\newcommand{\nSysTierFourNames}{Antlia~II, Bo\"otes~III, Draco~III, and Grus~II}
\newcommand{\nSysTierOneNames}{Reticulum~II}
\newcommand{\nTruthLosBiasMax}{0.4}
\newcommand{\nTruthNReal}{200}
\newcommand{\nTruthPmBiasRange}{$-2$ to $+1$}
\newcommand{\nTruthPmBiasRest}{$-8$}
\newcommand{\nTruthPmBiasRestName}{Sextans}
\newcommand{\nUMaIICatOffset}{1.0 \pm 1.1}
\newcommand{\nUMaIIF}{0.81 \pm 0.08}
\newcommand{\nUMaIINCommon}{six}
\newcommand{\nUMaIINPuls}{two}
\newcommand{\nUMaIINeff}{5.6}
\newcommand{\nUMaIISigLos}{5.0^{+1.1}_{-0.9}}
\newcommand{\nUMaIISigLosPuls}{6.1^{+1.1}_{-1.0}}
\newcommand{\nUMaIISigR}{6.1^{+1.6}_{-1.3}}
\newcommand{\nUMaIISigRFOne}{5.4^{+1.6}_{-1.3}}
\newcommand{\nUMaIISigRFOneSN}{3.8}
\newcommand{\nUMaIISigRSN}{4.2}
\newcommand{\nUMaIISigT}{3.1^{+2.3}_{-1.3}}
\newcommand{\nUMiAxesSig}{2.8}
\newcommand{\nUMiBetaAxes}{0.66^{+0.12}_{-0.18}}
\newcommand{\nUMiBetaPosGlobal}{0.33^{+0.21}_{-0.30}}
\newcommand{\nUMiBetaPosRh}{0.40^{+0.24}_{-0.39}}
\newcommand{\nUMiBetaThreeRh}{0.45^{+0.26}_{-0.76}}
\newcommand{\nUMiBetaThreeRhPuls}{0.47^{+0.25}_{-0.70}}
\newcommand{\nUMiGlosDBic}{2.6}
\newcommand{\nUMiNAnnPM}{two}
\newcommand{\nUMiPmLosRatio}{0.96^{+0.10}_{-0.09}}
\newcommand{\nUMiSigLosPuls}{8.44^{+0.23}_{-0.22}}
\newcommand{\nUMiSigMajor}{9.8^{+1.1}_{-1.0}}
\newcommand{\nUMiSigMinor}{5.7^{+1.3}_{-1.1}}
\newcommand{\nVcatChained}{one}
\newcommand{\nVcatDirect}{eight}
\newcommand{\nVcatGalaxies}{54}

\newcommand{\nVcatGalaxiesRef}{25}
\newcommand{\nVcatGalaxiesTied}{17}
\newcommand{\nVcatMaxError}{1}
\newcommand{\nVcatN}{20}
\newcommand{\nVcatOffsetErrRange}{0.05\rdash 0.62}
\newcommand{\nVcatOffsetMax}{+2.0}
\newcommand{\nVcatOffsetMin}{-1.2}
\newcommand{\nVcatOwn}{ten}
\newcommand{\nVcatTied}{nine}
\newcommand{\nVcatWeakFritz}{+2.3 \pm 2.1}
\newcommand{\nVcatWeakNFritz}{five}
\newcommand{\nVcatZpScatter}{0.5}
\newcommand{\nVcatZpScatterN}{seven}
\newcommand{\nVlosBrighterMax}{1.5}
\newcommand{\nVlosBrighterMaxName}{Fornax}
\newcommand{\nVlosBrighterMin}{0.1}
\newcommand{\nVlosBrighterMinName}{Carina}
\newcommand{\nVrotCurlMembers}{7.9 \pm 1.6}
\newcommand{\nVrotCurlQsoLargeScale}{0.9}
\newcommand{\nVrotCurlQsoMid}{0.4 \pm 0.5}
\newcommand{\nVrotCurlQsoMidDev}{5.0}
\newcommand{\nVrotCurlQsoMidScale}{0.5}
\newcommand{\nVrotCurlQsoSmallScale}{0.2}
\newcommand{\nVrotDetectedList}{Fornax}
\newcommand{\nVrotMockMaxBias}{0.02}
\newcommand{\nVrotMuasRange}{0.3\rdash 3.2}
\newcommand{\nVrotNNear}{six}
\newcommand{\nVrotRestMaxSig}{2.8}
\newcommand{\nVsysErrRange}{0.2\rdash 0.5}

\begin{document}

\title{Motions of the Local Group dwarf galaxies with \Gaia{} DR4}
\subtitle{Systemic proper motions and internal velocity dispersions}
\titlerunning{Motions of the Local Group dwarf galaxies with \Gaia{} DR4}

\author{Andr\'es del Pino\orcidlink{0000-0003-4922-5131}\inst{1}\corrauth{apino@iaa.csic.es}
\and Alberto M. Mart\'inez-Garc\'ia\orcidlink{0000-0001-9755-3872}\inst{1}
\and Laura L. Watkins\orcidlink{0000-0002-1343-134X}\inst{2}
\and Roeland P. van der Marel\orcidlink{0000-0001-7827-7825}\inst{3,4}
\and Jos\'e Mar\'ia Arroyo-Polonio\orcidlink{0009-0005-7509-5379}\inst{5}
\and Kevin A. McKinnon\orcidlink{0000-0001-7494-5910}\inst{6}
\and Jairo A. Alzate-Trujillo\orcidlink{0000-0002-8351-8854}\inst{1}}
\authorrunning{A. del Pino et al.}

\institute{Instituto de Astrof\'isica de Andaluc\'ia (IAA-CSIC), Glorieta de la Astronom\'ia s/n, E-18008 Granada, Spain
\and AURA for the European Space Agency (ESA), Space Telescope Science Institute, 3700 San Martin Drive, Baltimore, MD 21218, USA
\and Space Telescope Science Institute, 3700 San Martin Drive, Baltimore, MD 21218, USA
\and Center for Astrophysical Sciences, The William H. Miller III Department of Physics \& Astronomy, Johns Hopkins University, Baltimore, MD 21218, USA
\and Instituto de Astrof\'isica de Canarias, Calle V\'ia L\'actea s/n, E-38206 La Laguna, Santa Cruz de Tenerife, Spain
\and David A. Dunlap Department of Astronomy \& Astrophysics, University of Toronto, 50 St George Street, Toronto, ON M5S 3H4, Canada}

\date{Received December 8, 2026; accepted December 30, 2026}

\abstract
{The systemic motions of the Local Group dwarf galaxies determine their orbits, and their velocity dispersions trace their dark matter content. For decades, only the dispersion along the line of sight has been measurable, which leaves the mass largely degenerate with the anisotropy of the stellar orbits.}
{We aim to derive more precise three-dimensional systemic velocities of these galaxies from the proper motions (PMs) of the fourth \Gaia{} data release (DR4) and published spectroscopic catalogs, and to study the velocity dispersion of the classical dwarf spheroidal galaxies (dSphs) in three dimensions.}
{We calibrated the DR4 astrometry with quasars, globular clusters, and the dSphs themselves. We ran \getgaia{}~2.0 on \nNSysTried{} dwarf galaxies, adding line-of-sight velocities ($\vlos$) from the literature to its membership model. To study the internal kinematics of the eight classical dSphs, we combined the PMs and the published $\vlos$ of their member stars (DR4 provides $\vlos$ for only \nDrFourVlosN{} of them) in a star-by-star likelihood.}
{We provide the systemic PMs of \nNSysRecovered{} dwarf galaxies, with total uncertainties typically \nSysCmpTotRatioDrThree{} times smaller than those from DR3, and the systemic $\vlos$ of \nVcatGalaxies{} of them. We detect the internal PM dispersion (the velocity dispersion in the plane of the sky) of Fornax, Sculptor, Ursa Minor, and Draco, with radial profiles (\nFnxNAnnPM{} annuli in Fornax and Sculptor, \nUMiNAnnPM{} in Ursa~Minor and Draco) and two-dimensional maps for the first three. To our knowledge, these are the first measurements of the internal PM dispersion of Ursa Minor, and the first that cover the full extent of these galaxies. We also detect its radial component in Ursa~Major~II. Only Fornax shows a significant anisotropy between the radial and the tangential directions. However, in \nAxesNames{} the PM dispersion is larger along the major axis than along the minor one, at the $\nAxesSigRange\sigma$ level.}
{Combined with published $\vlos$, \Gaia{} DR4 gives access to the velocity dispersions of the nearest dSphs in three dimensions, without assuming any dynamical model. Their PM dispersions are larger along their major axes, as expected if their flattening is supported by velocity anisotropy.}


\maketitle
\nolinenumbers

\section{Introduction}\label{sec:intro}

The galaxies of the Local Group (LG) are the nearest systems in which we can study the formation and evolution of galaxies star by star \citep[e.g.,][]{McConnachie2012,Simon2019,BattagliaNipoti2022}. Their three-dimensional positions and velocities provide key information about their past and future locations, about possible interactions between them, and ultimately about the potential wells of the largest galaxies of the group, such as the Milky Way (MW), M31, and the Large Magellanic Cloud. However, the tangential component of their velocity, which is given by their proper motion (PM), has remained elusive until recently. The first PM measurements with the \textit{Hubble Space Telescope} (\textit{HST}) date from the 2000s \citep[e.g.,][]{Piatek2002,Kallivayalil2006}. Since then, the PMs measured with \textit{HST} have provided remarkable results. Some examples are the PMs of the Magellanic Clouds, which suggested that they are on their first passage about the MW (\citealp{Besla2007,Kallivayalil2013}; \citealp{Vasiliev2023}), the PM of M31, which implied a nearly radial orbit toward the MW \citep{Sohn2012,vanderMarel2012}, somewhat less radial with the \Gaia{} PMs \citep{vanderMarel2019}, and the PM of Leo~I, which has helped constrain the mass of the MW \citep{Sohn2013,BoylanKolchin2013}. Such measurements are now being obtained with the \textit{James Webb Space Telescope} \citep[e.g.,][]{Libralato2023,Warfield2026} and with \textit{Euclid} \citep{Libralato2024}, and the \textit{Nancy Grace Roman Space Telescope} is expected to provide them over much wider fields (\citealp{Sanderson2019}; \citealp{McKinnon2026,Sanderson2026}). However, these measurements are costly. They require at least two epochs of observations, separated by a time baseline of several years.

The \Gaia{} mission \citep{GaiaMission2016}, the successor of \textit{Hipparcos} \citep{Perryman1997}, has added a complementary view. It measures the positions, parallaxes, and PMs of all the sources within its reach ($G \lesssim 21$) over the whole sky, with a precision that improves with each data release. \Gaia{} has transformed the study of the stellar systems around the MW, from star clusters to stellar streams \citep[e.g.,][]{Vasiliev2021,HuntReffert2023,Ibata2021}. Its data have provided the systemic PMs of essentially all the known satellites of the MW (e.g., \citealp{Helmi2018,Fritz2018,Simon2018,Kallivayalil2018,MassariHelmi2018,McConnachie2020a,McConnachie2020b,Li2021,Battaglia2022,Pace2022}; \citealp{Vitral2021}). In combination with \textit{HST}, which extends the time baseline and reaches fainter stars \citep{delPino2022,McKinnon2024}, it gives access to the systemic PMs of faint or distant dwarf galaxies (\citealp[e.g.,][]{Warfield2023,Bennet2024}; \citealp{Warfield2026DracoII}). Combined with the distance and the line-of-sight velocity ($\vlos$), the systemic PM of a galaxy allows us to derive its orbit. These orbits have revealed which galaxies are falling into the MW for the first time, how the Large Magellanic Cloud perturbs the orbits of the others, and which ones are most affected by tidal forces exerted by the MW \citep[e.g.,][]{Fritz2018,Battaglia2022,Pace2022,Martinez-Garcia2023,Bennet2024,Martinez-Garcia2026}.

Proper motions also open the analysis of velocities in the plane of the sky inside the galaxies, the component that has long been missing in the study of their internal kinematics. \Gaia{} has revealed ordered motions in several galaxies of the LG. Examples are the velocity fields of the Magellanic Clouds \citep[e.g.,][]{GaiaLuri2021,Zivick2021,JimenezArranz2023}, the rotation of M31 and M33 \citep{vanderMarel2019,GaiaJimenezArranz2026}, the rotation of the core of Sagittarius \citep{delPino2021}, and the rotation in the plane of the sky of the dwarf spheroidal galaxies (dSphs) Carina, Fornax, and Sculptor \citep{Martinez-Garcia2021}.

However, most dwarf galaxies are supported by their velocity dispersion rather than by rotation \citep{Wheeler2017}, and this dispersion traces their gravitational potential. For decades, the only component within reach has been the one along the line of sight, measured for hundreds to thousands of stars per galaxy (e.g., \citealp{Walker2009a,Battaglia2011}; \citealp{Tolstoy2023,Walker2023,Geha2026}). However, with $\vlos$ alone, the distribution of mass in a galaxy, and hence its dark matter content, is largely degenerate with the anisotropy of the stellar orbits \citep{BinneyMamon1982,MerrifieldKent1990}. Proper motions can break this degeneracy, since the two components of the velocity in the plane of the sky respond to the anisotropy in a different way than the line-of-sight one \citep{Strigari2007,ReadSteger2017,LazarBullock2020,Read2021}.

The first velocity dispersions in the plane of the sky were obtained for Sculptor and Draco by combining positions from \textit{HST} and \Gaia{} \citep{Massari2018,Massari2020,delPino2022}. More recently, multiepoch \textit{HST} imaging provided the first radially resolved three-dimensional velocity dispersion profiles of Draco \citep{Vitral2024} and Sculptor \citep{Vitral2026}. However, the \textit{HST} fields cover just a low fraction of each galaxy and contain at most a few hundred stars with precise PMs, which require time baselines of decades that are only available for a few systems.

The fourth \Gaia{} data release \citep[DR4;][]{GaiaDR4} offers a way around these limitations. It is based on the first 66 months of observations. Thanks to the longer time baseline, the uncertainties of the PMs have decreased to less than 40\% of those of the third data release \citep[DR3;][]{GaiaDR3}. The systematic errors of the PMs have decreased by a similar factor \citep{Hernandez2026}.

In this paper, we use this increased precision to derive the bulk motions of \nNSysRecovered{} dwarf galaxies of the LG, and the internal velocity dispersions of eight satellites of the MW. These are the classical dSphs, that is, the dSphs known before the Sloan Digital Sky Survey other than Sagittarius: Fornax, Sculptor, Draco, Ursa~Minor, Carina, Sextans, Leo~I, and Leo~II. To do so, we used \getgaia{}~2.0\footnote{\url{https://github.com/AndresdPM/GetGaia2}} \citep{delPino2026}, a code that automatically selects the member stars of a stellar system from the \Gaia{} catalog and derives its systemic PM. We compared the resulting systemic PMs with previous measurements. \Gaia{} DR4 provides $\vlos$ for very few stars of the eight dSphs (Sect.~\ref{sec:los}). We therefore combined the PMs of their member stars with the $\vlos$ from the spectroscopic catalogs available in the literature. This allowed us to derive their velocity dispersion along the line of sight and, where the precision of the PMs allows it, in the plane of the sky, as a function of radius and as two-dimensional maps. The three components are thus derived with the same model and from the same list of member stars, which relies on the DR4 astrometry. We also derived the projected anisotropy that follows from the PM dispersions without assuming any dynamical model.

The paper is organized as follows. In Sect.~\ref{sec:data} we present the application of \getgaia{} to DR4 and the calibration of its astrometry. Section~\ref{sec:lg} presents the systemic PMs of the dwarf galaxies of the LG. The data of the eight classical dSphs are described in Sect.~\ref{sec:sample}, and Sect.~\ref{sec:method} explains our kinematic model. Section~\ref{sec:results} shows the results. Finally, a summary and the main conclusions of the paper are presented in Sect.~\ref{sec:conclusions}. Further details are provided in the appendices.

\section{\getgaia{} on \Gaia{} DR4}\label{sec:data}\label{sec:getgaia}

\subsection{Sample of galaxies and tier strategy}\label{sec:strategy}

We ran \getgaia{}~2.0 on \Gaia{} DR4 for \nNSysTried{} dwarf galaxies of the LG. These are the \nNSysPaper{} galaxies within 850\,kpc of the Sun considered by \citet{delPino2026}, plus Leo~Minor~I and Virgo~II \citep{Cerny2023}, and Bo\"otes~VI and Draco~III, which were recently discovered by \citet{Smith2026}. As in \citet{delPino2026}, the Magellanic Clouds and the Sagittarius dSph are not included, since they extend over several degrees and require dedicated settings. In short, \getgaia{} downloads all the \Gaia{} sources around a stellar system and fits a probabilistic model of the system and of the MW field to their astrometry, photometry, and positions on the sky. For each star, the resulting catalog lists its PMs with their full covariance, its magnitude, its position in the tangent plane, and its membership probability, $P$. The code also provides the systemic PM of the system, the structural parameters of the fitted elliptical profile, and the expected number of contaminants.

We followed the same procedure as in \citet{delPino2026}, which was based on the third \Gaia{} data release (DR3). Each galaxy is run in up to four tiers, each of which adds more literature information. The first tier only uses the position of the galaxy. The second tier adds its distance, and the third one its PM and structural parameters. The fourth tier is a run with options tailored to the galaxy. In addition, we repeated the first three tiers adding to the model the $\vlos$ of the catalogs described in Sect.~\ref{sec:los}. In this case, \getgaia{} describes the galaxy with a Gaussian in $\vlos$ and the MW field with a much broader one. The stars without $\vlos$ are evaluated with the rest of the terms alone. In \citet{delPino2026}, the first tier that recovers a galaxy was kept. Here we aim at the best possible measurement, and thus we compared all the runs of each galaxy. We adopted the most informed run that recovers the galaxy (i.e., the third tier), with $\vlos$ whenever the spectroscopic catalogs contain member stars. A less informed run was preferred only when its PM is at least 10\% more precise and its members are equally pure according to the $\vlos$. The tailored runs were only used for the galaxies that no other run recovers, and for Draco~III, where the other runs select a bright foreground star as a member. The former are Antlia~II, Bo\"otes~III, and Grus~II, whose expected contamination exceeds the 10\% limit of a recovery \citep{delPino2026} in all the other runs. To reduce it, their tailored runs fix the boundary between the galaxy and the annulus where the MW field is modeled at two half-light radii ($2.6\degr$ in Antlia~II), cap the velocity dispersion of the galaxy at $5\kms$ (Antlia~II) or $10\kms$ instead of $30\kms$, and only keep the stars with $P \geq 0.95$. The field of Antlia~II and Bo\"otes~III is also enlarged to a radius of $4\degr$. Their expected contamination decreases to 3, 8, and 13\%, respectively (the latter is flagged in Table~\ref{tab:lg}). In Draco~III, the tailored run excludes the sources brighter than $G = 16.5$. Table~\ref{tab:lg} indicates the adopted run of each galaxy.

\subsection{Spectroscopic catalogs}\label{sec:los}

We compiled the $\vlos$ from the \nVcatN{} spectroscopic catalogs with stars in our galaxies, which are listed in Table~\ref{tab:vcatalogs} in Appendix~\ref{app:lg}. In the case of \citet{Walker2023}, we applied the quality cuts of \citet[][their Appendix~B.2.1]{Pascale2026}. We did not use the $\vlos$ of DR4. Only \nDrFourVlosN{} member stars of the eight classical dSphs have one, all brighter than $G = \nDrFourVlosGmax$ and with a median error of $\nDrFourVlosErr\kms$, against \nDrFourVlosOurs{} stars and $\nDrFourVlosErrOurs\kms$ in the sample that we use (Sect.~\ref{sec:loscuts}). The \nDrFourVlosCommon{} stars in common agree within $\nDrFourVlosOffset\kms$. Otherwise, we kept all the $\vlos$, regardless of their errors and of the membership assigned by the authors of each catalog. Since the catalogs are not on the same zero point, we measured the zero point of each of them with respect to \citet{Walker2023}, using the stars that they have in common in the galaxies that both observed. In this way we tied \nVcatTied\space catalogs, \nVcatChained\space of them through \citet{Geha2026}. The remaining \nVcatOwn\space catalogs share too few (or no) stars with \citet{Walker2023} or the tied ones to measure a zero point with an uncertainty below $\nVcatMaxError\kms$. Their $\vlos$ remain on the zero point of the original works (Appendix~\ref{app:lg}). The measurements of the same star in several catalogs, matched with a tolerance of $1\arcsec$, were then combined weighting them by their errors.

\subsection{Quality criteria, errors, and systematics}\label{sec:systematics}

This is the first time that \getgaia{} is applied to DR4, and some of its settings depend on the details of the data release. The global astrometric solution of DR4 provides six-parameter solutions for all its sources with PMs \citep{Hernandez2026}. We corrected their parallaxes for the bias that the catalog lists for each source \citep{Lindegren2026}. For the quality of the solutions, we relied on their goodness of fit, as recommended by \citet{Hernandez2026}. We kept the sources with \texttt{astrometric\_gof\_al} below \nCalGofMax, observed in at least \nCalVisMin\space visibility periods, and with \texttt{ipd\_gof\_harmonic\_amplitude} below \nCalIpdMax. We did not apply any criterion on the excess of the BP and RP fluxes, which is not listed in the main catalog of DR4 \citep[the archive computes its corrected value, $C^*$;][]{deBruijne2026}. We did not use the flags of unreliable astrometry and photometry of DR4 either. The former is a warning, and it is also raised for many good solutions \citep{Hernandez2026}. Rejecting the flagged sources or those with anomalous $C^*$ has a negligible effect on our results, except for some galaxies that are distant or have few member stars (Appendix~\ref{app:tables}).

The astrometric errors listed in DR4 are typically underestimated by at least 5\% \citep{Hernandez2026}. We calibrated them with the quasars of the \Gaia{} celestial reference frame \citep[Gaia-CRF4;][]{Klioner2026}, whose true PMs and parallaxes are negligible. For this calibration, we also used the member stars of globular clusters and of the dSphs themselves (see Appendix~\ref{app:robustness}). For the \nCalQsoN{} million quasars that fulfill the criteria above and lie outside crowded regions, the listed errors are underestimated by factors of \nCalInflPm{} in the PMs and \nCalInflPlx{} in the parallaxes. We therefore multiplied the listed errors by these factors. It is important to note that the factors increase with crowding. In the dSphs, those of the PMs (also relative to the listed errors) lie in the range \nCalKDwarfs. For Sculptor and Fornax, we obtain \nCalKScl{} and \nCalKFnx{} outside their crowded centers, whereas \citet{Lindegren2026} found 1.06 and 1.15 for the galaxies as a whole. For this reason, we excluded the regions with more than \nCalDensMax{} sources per square arcminute from all the calibrations. In our kinematic analysis, we scaled the errors of each star according to the local density of sources, and left a residual scale as a free parameter for each galaxy (see Sect.~\ref{sec:likelihood}).

The systematic errors of the \Gaia{} astrometry are spatially correlated \citep{Lindegren2021a}. Most of the member stars of a dSph lie within a degree of its center, so they share the errors that vary on larger scales. These errors do not average out, and they shift the systemic PM of the galaxy. \getgaia{} measures these errors around each galaxy using the quasars of Gaia-CRF4. We used the quasars within $\nQsoRadius\degr$ of each galaxy, which amounts to \nNQsoRange{} quasars per field. We first removed from their PMs the pattern produced by the acceleration of the Solar System, adopting the amplitude and the direction measured by \citet{Klioner2026}. A Gaussian-process regression of the remaining PMs\footnote{With the angular covariance that we measured for the quasars of the whole sky (Appendix~\ref{app:calibration}).} provides the offset of the reference frame averaged over the member stars of the galaxy, together with its uncertainty. We subtracted this offset and the pattern of the acceleration at the position of the galaxy from its systemic PM, and added the covariance of the offset to the statistical one. The offsets have a median absolute value of \nQsoOffsetMedian$\,\mu$as\,yr$^{-1}$ per component, and reach \nQsoOffsetMax$\,\mu$as\,yr$^{-1}$. Their uncertainties lie in the range \nSysPmErrRange$\,\mu$as\,yr$^{-1}$, with a median of \nSysPmErrMedian$\,\mu$as\,yr$^{-1}$. They exceed the statistical errors in both components only in \nSysDominatedNames.

\citet{Vasiliev2021} also found a second component in the early third data release (EDR3), on $10$--$20\arcmin$ scales with a variance of $\nCalPmSmallEdr\,\mu$as$^2$\,yr$^{-2}$. Since this scale is comparable to the size of the dSphs, such errors vary inside each galaxy and can inflate its PM dispersions. We did not detect this component in DR4 with quasars or pairs of dSph member stars (Appendix~\ref{app:robustness}); its variance is below $\nPmSysAUpper\,\mu$as$^2$\,yr$^{-2}$ (\nPmSysLimitLevel\% confidence), more than \nPmSysEdrUpperRatioVar{} times smaller than in EDR3. We found no dependence on magnitude or color either: Between $G = 16$ and $21$, the mean PMs of member stars at different magnitudes agree within $\nCalOffsetPmMax\,\mu$as\,yr$^{-1}$.

\begin{figure*}
\centering
\includegraphics[width=\textwidth]{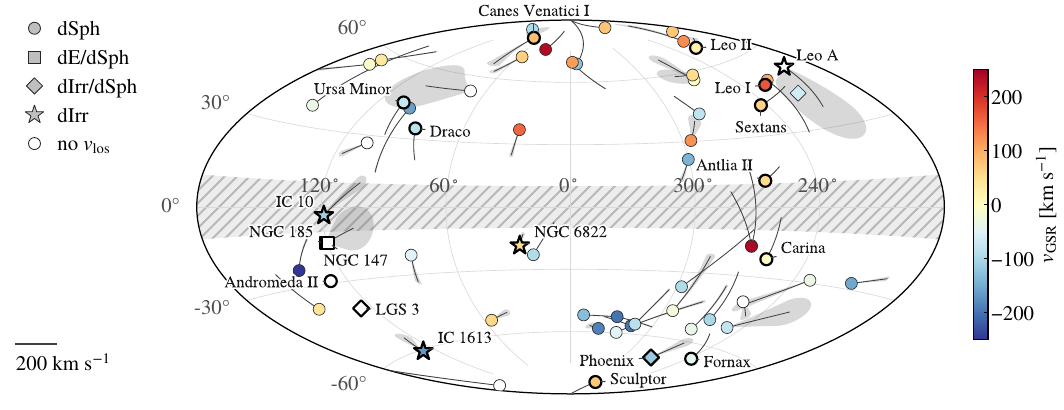}
\caption{Dwarf galaxies of the LG recovered by \getgaia{} with \Gaia{} DR4, in Galactic coordinates (Aitoff projection). Symbols indicate the morphological type \citep{McConnachie2012}; the galaxies discovered after that compilation, none of which has detected H\,{\sc i} \citep{Pace2024}, are shown as dSphs. Colors show the systemic $\vlos$ in the Galactic standard of rest (white symbols have no $\vlos$), and lines the PM of each galaxy, both after subtracting the motion of the Sun. The length of the lines is proportional to the tangential velocity, and the shaded areas enclose its $1\sigma$ uncertainty; the PM is not drawn where this uncertainty exceeds $200\kms$. The hatched band marks the disk of the MW ($|b| < 10\degr$). Names and thicker outlines indicate the galaxies brighter than $M_V = -8.5$. The motion of the Sun is that of the Galactocentric frame of Astropy \citep{astropy2022}: $(12.9, 245.6, 7.8)\kms$ at $8.12$\,kpc from the Galactic center \citep{GRAVITY2018,DrimmelPoggio2018}.}
\label{fig:lgsky}
\end{figure*}

\section{Systemic motions of the Local Group dwarf galaxies}\label{sec:lg}

Table~\ref{tab:lg} lists the systemic PMs derived by \getgaia{} from \Gaia{} DR4 for the dwarf galaxies of the LG. It contains the \nNSysRecovered{} galaxies recovered by the code, out of the \nNSysTried{} that we tried (\nNSysBeyondTip{} of which lie beyond 680\,kpc, out of the reach of \Gaia{} for an old stellar population; \citealt{delPino2026}). All the galaxies recovered correspond to the third tier, except \nSysTierOneNames{} (first tier) and \nSysTierFourNames{} (tailored runs). The runs of M~32 and NGC~205 are not included. Both galaxies are projected on the disk of M31, and their runs select the stars of the latter instead. The PMs are given before and after correcting them for the offset of the reference frame measured with the quasars. The corrected values should be used to compute the orbits of the galaxies, with their total covariance, since the correlation between the two PM components is often far from zero. Table~\ref{tab:lg} also lists the systemic $\vlos$ of the \nVcatGalaxies{} galaxies with at least three member stars in the spectroscopic catalogs. They differ from those in the Local Volume Database \citep{Pace2024} by $\nLitVlosMedian\kms$ in the median, with a robust scatter of $\nLitVlosScatter\kms$. The catalogs and their zero points are described in Appendix~\ref{app:lg}.

\begin{figure}
\centering
\includegraphics[width=\columnwidth]{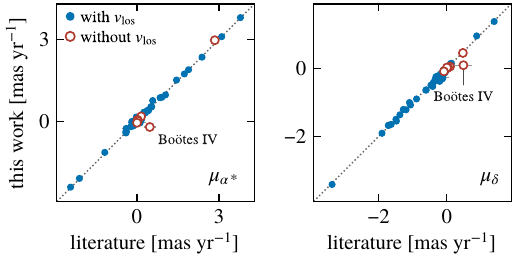}
\caption{Systemic PMs of the LG dwarf galaxies derived with \getgaia{} from \Gaia{} DR4, $\mu_{\alpha*}$ (left) and $\mu_\delta$ (right), against the literature values of the Local Volume Database \citep{Pace2024}. The error bars, smaller than the symbols in most cases, include the statistical and the systematic uncertainties of both measurements. Filled and open symbols show the runs with and without $\vlos$ in the membership model.}
\label{fig:lgpm}
\end{figure}

\begin{figure}
\centering
\includegraphics[width=\columnwidth]{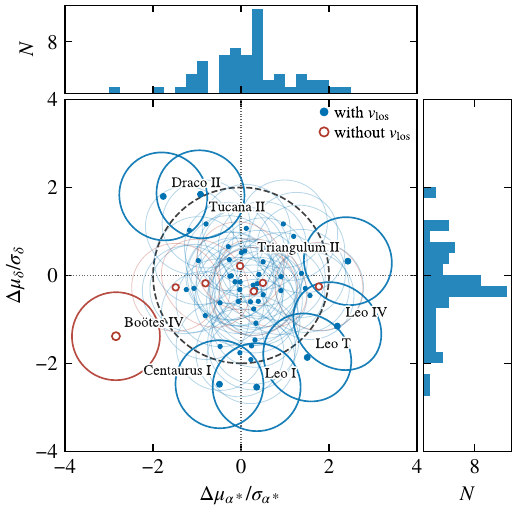}
\caption{Differences between our systemic PMs and the literature values \citep{Pace2024}, in units of the combined errors. Ellipses show the $1\sigma$ contour of the combined covariance of each galaxy (ours, statistical and systematic, plus the total literature errors). In these units they have unit size, and their orientation shows the correlation between the two components. The dashed circle marks the $2\sigma$ bound, which encloses 86\% of a two-dimensional Gaussian. Histograms show each component (values beyond the range are in the outer bins). The galaxies outside this circle are labeled; the other ellipses are fainter. Symbols as in Fig.~\ref{fig:lgpm}.}
\label{fig:lgpulls}
\end{figure}

Our sample of galaxies is shown on the sky in Fig.~\ref{fig:lgsky}, together with their PMs and their $\vlos$ after subtracting the solar motion. Figures~\ref{fig:lgpm} and \ref{fig:lgpulls} compare our quasar-corrected systemic PMs with the literature values in the Local Volume Database \citep{Pace2024}. The comparison includes the \nSysCmpN{} galaxies with a literature value, and uses the total uncertainties of both measurements. Most of the literature values rely on the reference frame of \Gaia{} and only list statistical errors. To these, we added in quadrature the systematic term of \citet{Pace2022}. The exceptions are the works whose reference frame is defined by background galaxies observed with \textit{HST} or by masers observed with very long baseline interferometry, which do not depend on \Gaia{}. The rest are not independent of our measurements: They rely on earlier \Gaia{} releases, whose observations are part of DR4. Considering the two components separately, \nSysCmpFracOne\% of the differences lie within $1\sigma$ of the combined errors, and \nSysCmpFracTwo\% within $2\sigma$, where 68\% and 95\% are expected for independent measurements. Using the full covariance of our PMs, \nSysCmpBeyond. Bo\"otes~IV has \nBooIVN{} member stars fainter than $G = \nBooIVGmin$, and its literature value was derived from EDR3, where their PM errors are about \nBooIVErrRatio{} times larger.

Among the classical dSphs, the largest difference is found in Leo~I. Our $\mu_\delta$ is $\nLeoIDpmdec\masyr$ lower than that of \citet{Bennet2024}, which corresponds to $\nLeoIDvt\kms$ at its distance. These authors combined positions from \textit{HST} and \Gaia{}, and referred their PMs to the absolute frame of DR3. We found that the difference comes from the astrometry of that release in this region of the sky. The \nLeoIQsoN{} quasars within $\nLeoIQsoRadius\degr$ of Leo~I have a mean $\mu_\delta$ of $\nLeoIQsoDrThree\masyr$ in DR3 and of $\nLeoIQsoDrFour\masyr$ in DR4, and the $\mu_\delta$ of the \nLeoIMemN{} member stars that are in both releases changed by $\nLeoIMemShift\masyr$.

\begin{figure}
\centering
\includegraphics[width=\columnwidth]{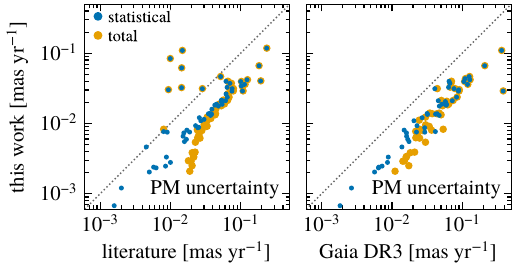}
\caption{Uncertainties of the systemic PMs (quadratic mean of the two components) against the literature ones (left), and against those obtained from \Gaia{} DR3 with the same code \citep[right;][]{delPino2026}. Blue and orange symbols show the statistical and the total errors on both axes. The total literature errors are those used in the comparison of the PMs (see text). The galaxies above the line in the left panel were measured with \textit{HST} relative to background galaxies, or with very long baseline interferometry.}
\label{fig:lgerrors}
\end{figure}

Figure~\ref{fig:lgerrors} compares the uncertainties of our systemic PMs with those of the literature, and with those obtained from DR3 with the same code \citep{delPino2026}. For the \nSysCmpNPace{} galaxies whose literature value comes from \citet{Pace2022}, our statistical uncertainties are \nSysCmpStatRatioPace{} times smaller, and the total ones \nSysCmpTotRatioPace{} times smaller (median values). With respect to DR3, the statistical and the total uncertainties are \nSysCmpStatRatioDrThree{} and \nSysCmpTotRatioDrThree{} times smaller, respectively. The total uncertainty has a median of \nSysCmpTotMedian$\,\mu$as\,yr$^{-1}$, and it is lower than the systematic floor of DR3 for a compact system \citep[$0.023\masyr$;][]{Pace2022} in \nSysCmpNBelowFloor{} galaxies. These results show the astrometric power of \Gaia{} DR4 with respect to DR3.

\section{The classical dSphs: data}\label{sec:sample}

In the rest of this paper, we focus on the internal kinematics of the eight classical dSphs. Their number of member stars ranges from \nLeoIIN{} in Leo~II to \nFnxN{} in Fornax. These lists contain the stars with $P \geq 0.9$ that fulfill the quality criteria of Sect.~\ref{sec:systematics}, and are the sample used for the kinematic analysis.

\subsection{Line-of-sight velocities}\label{sec:loscuts}\label{sec:zeropoints}

\begin{figure*}
\centering
\includegraphics[width=\textwidth]{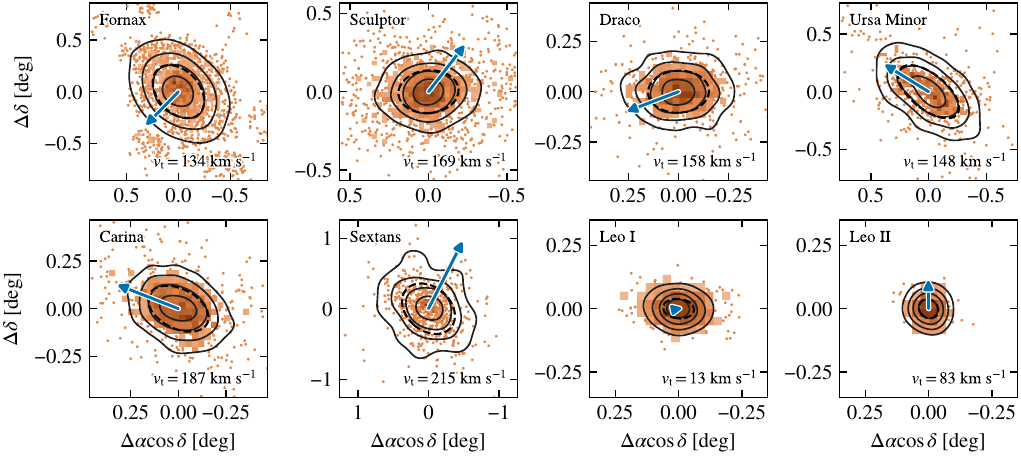}
\caption{Spatial distribution of the \getgaia{} DR4 member stars of the eight classical dSphs. The orange map shows the surface density of the members whose $\vlos$ we use (pixels of $2\arcmin$; points where one holds fewer than three). Dark contours show the surface density of all the member stars, at 8, 20, 40, and 70\% of its maximum, and dashed ellipses the half-light radius. Blue arrows show the direction of the systemic motion in the plane of the sky, after subtracting the motion of the Sun (as in Fig.~\ref{fig:lgsky}). Their length is proportional to the tangential velocity, $v_{\rm t}$ (given in each panel), with the same scale in all of them ($250\kms$ for half the width of a panel). North is up and east is to the left.}
\label{fig:sample}
\end{figure*}

The eight classical dSphs are covered by seven of the spectroscopic catalogs (Table~\ref{tab:zeropoints}): \citet[][Magellan/M2FS and MMT/Hectochelle]{Walker2023}, \citet[][Keck/DEIMOS]{Geha2026}, \citet[][Magellan/MMFS]{Walker2009a}, \citet[][VLT/FLAMES]{Tolstoy2023,Tolstoy2025}, \citet[][Keck/DEIMOS]{Pace2020}, and \citet[][Magellan/MMFS and M2FS]{Pace2021}. For the internal kinematics, unlike for the membership model (Sect.~\ref{sec:los}), we discarded the $\vlos$ with listed errors above $5\kms$ and, as a precaution, the three stars classified as borderline members by \citet{Tolstoy2023} (one of them among our members).

The catalogs were then standardized again, this time galaxy by galaxy and including the scale of their errors. In each galaxy, \nNvMultiRange{} members have $\vlos$ in more than one catalog. We used these stars to derive a zero point tied to \citet{Walker2023} and an error scale for each catalog. The same stars allowed us to identify those whose measurements in independent catalogs are not compatible with each other, as expected for unresolved binaries, blends, and wrong identifications. We did not use the $\vlos$ of these stars, which represent \nDiscordantOfAllPctRange\% of the members with $\vlos$ in each galaxy. For the rest, we adopted the measurement with the smallest standardized error. For the stars with just one measurement, we measured the excess variance of a single $\vlos$ over its scaled error, obtaining a $\vlos$ jitter of $j = \nJitterKms\kms$ ($j^2 = \nJitterVar\,{\rm km^2\,s^{-2}}$). The procedure and its results are described in Appendix~\ref{app:zeropoints} (see Table~\ref{tab:zeropoints}).

Lastly, we did not use the \nPulsNTotal{} $\vlos$ of members that DR4 classifies as RR~Lyrae stars or Cepheids (hereafter, pulsating stars). We are interested in the dispersion produced by the gravitational potential, whereas the $\vlos$ of these stars vary along their cycle. Draco has \nDraNPuls{} of them, all from \citet{Geha2026}, which scatter by $\nDraPulsRms\kms$ (rms) around its systemic $\vlos$. These stars remain in the member lists and in the systemic $\vlos$ of Table~\ref{tab:lg}, and their PMs are used. We also give the results obtained with their $\vlos$ (Sect.~\ref{sec:results}).

The final sample is shown in Fig.~\ref{fig:sample} and summarized in Table~\ref{tab:sample}. The number of members with $\vlos$ ranges from \nLeoIINv{} in Leo~II to \nFnxNv{} in Fornax. The spatial coverage of the spectroscopic samples differs from that of the members (Fig.~\ref{fig:sample}). In general, the stars with $\vlos$ are also brighter than the typical member, with a difference between the median magnitudes that ranges from \nVlosBrighterMin\,mag in \nVlosBrighterMinName{} to \nVlosBrighterMax\,mag in \nVlosBrighterMaxName.

\subsection{Information content}\label{sec:errors}

For an isotropic velocity dispersion, the intrinsic PM dispersion of a dSph is $\sigma_\mu = \siglos / (\kappa D)$, where $\kappa = 4.74\kms$ per mas\,yr$^{-1}$\,kpc. This corresponds to \nSigmaMuNearRange\,$\mu$as\,yr$^{-1}$ for the six galaxies closer than 150\,kpc, and to \nSigmaMuFarRange\,$\mu$as\,yr$^{-1}$ for Leo~I and Leo~II. These values are \nErrMedianRatioRange{} times smaller than the DR4 PM uncertainty of the median member star. Therefore, our measurement of $\sigma_\mu$ is statistical in nature. We quantified the information available in each galaxy with an effective number of stars, $\Neff$. For a Gaussian distribution of dispersion $\sigma$, a star with error $e_i$ contributes a Fisher information on $\sigma^2$ of $[2(\sigma^2 + e_i^2)^2]^{-1}$. We therefore defined the weight of star $i$ as its information relative to that of a star without errors, averaged over the velocity components and multiplied by its membership probability,
\begin{equation}
w_i = P_i \left\langle \left(\frac{\sigma^2}{\sigma^2 + e_i^2}\right)^{2} \right\rangle_{\rm comp}, \qquad \Neff = \sum_i w_i ,
\label{eq:neff}
\end{equation}
so that the expected relative precision of a dispersion measured from a set of stars is approximately $1/\sqrt{2\Neff}$ per component.

Table~\ref{tab:sample} lists $\Neff$ for each galaxy, computed with its global $\vlos$ dispersion before discarding the pulsating stars (\nDraSigLosPulsChange\% larger in Draco), so that the selection of the PMs does not depend on them. We measured PM dispersions in the galaxies with at least \nMinNeffGlobal\space effective stars in PM, and resolved them in radius in those with at least \nMinNeffProfile. \nNeffProfileNames{} fulfill both criteria, and \nNeffGlobalOnlyNames{} only the first one. \nNeffBelowNames{} \nNeffBelowVerb{} not reach it, and the PMs of \nNeffZeroNames{} carry no information at all. In comparison, the $\vlos$ behave as nearly perfect measurements, with $\Neff$ in the range \nNeffLosRange{}.

Among the rest of the galaxies listed in Table~\ref{tab:lg} with a known $\vlos$ dispersion, Ursa~Major~II is the only one with at least \nMinNeffGlobal\space effective stars in PM. We therefore include it in our analysis (see Sect.~\ref{sec:profiles}).

\begin{table}
\caption{Sample: structural parameters, \getgaia{} DR4 members, $\vlos$ used, and effective numbers of stars.}
\label{tab:sample}
\centering
\scriptsize
\setlength{\tabcolsep}{3.0pt}
\begin{tabular}{@{}l r r r r r r r r r@{}}
\toprule
Galaxy & $D$ & $\Rh$ & $1{-}b/a$ & $N$ & $N_{\rm PM}$ & $N_{\rm los}$ & $e_{\rm los}$ & $\Neff^{\rm los}$ & $\Neff^{\rm PM}$ \\
 & [kpc] & [pc] & & & & & [km\,s$^{-1}$] & & \\
\midrule
Carina & 106 & 245 & 0.39 & 2294 & 200 & 1095 & 1.5/1.7 & 767 & 2.8 \\
Draco & 82 & 179 & 0.31 & 1771 & 557 & 936 & 1.5/1.5 & 815 & 28.3 \\
Fornax & 143 & 610 & 0.31 & 28521 & 5271 & 3085 & 1.4/1.4 & 2762 & 102.6 \\
Leo I & 258 & 219 & 0.38 & 1893 & 0 & 822 & 1.4/2.1 & 665 & 0.0 \\
Leo II & 209 & 140 & 0.13 & 498 & 0 & 291 & 1.3/1.5 & 236 & 0.0 \\
Sculptor & 84 & 237 & 0.29 & 7156 & 1965 & 2256 & 0.9/1.5 & 1941 & 102.8 \\
Sextans & 86 & 539 & 0.26 & 1804 & 240 & 754 & 1.3/2.1 & 587 & 5.0 \\
Ursa Minor & 70 & 269 & 0.52 & 2217 & 1004 & 912 & 1.6/1.7 & 737 & 39.9 \\
\midrule
Ursa Major II\tablefootmark{a} & 35 & 99 & 0.49 & 62 & 45 & 30 & 1.9/2.2 & 19 & 5.6 \\
\bottomrule
\end{tabular}
\tablefoot{$D$ from the Local Volume Database \citep{Pace2024}. $\Rh$ (circularized) and the ellipticity, $1 - b/a$, are those of the density profile fitted to the stars of each galaxy (del Pino, in prep.). We used them throughout the analysis. $N$: \getgaia{} DR4 members; $N_{\rm PM}$: members with PM errors below $\nPmMaxError\,\sigma_\mu$, whose PMs are used in the fits (Sect.~\ref{sec:likelihood}; none in Leo~I and Leo~II, where the PMs of all the members enter the fits); $N_{\rm los}$: members whose $\vlos$ is used (Sect.~\ref{sec:loscuts}; by catalog in Table~\ref{tab:zeropoints}), with median error $e_{\rm los}$ as listed / after the standardization of Sect.~\ref{sec:zeropoints}. $\Neff$: effective number of stars of Eq.~(\ref{eq:neff}) for the $\vlos$ and for the PMs.
\tablefoottext{a}{$\Rh$ from the Local Volume Database, circularized with the ellipticity of the \getgaia{} profile; $\Neff$ with the $\siglos$ of the same database.}}
\end{table}

\section{Kinematic model}\label{sec:method}\label{sec:likelihood}\label{sec:pmsys}

Our kinematic model is a likelihood defined for each individual star. Let star $i$ have an observed PM $\boldsymbol{\mu}_i$ with error covariance $\mathsf{C}_i$, a membership probability $P_i$ and, when available, a line-of-sight velocity $v_{{\rm los},i}$ with standardized error $e_i$ (see Sect.~\ref{sec:zeropoints}). We modeled the member stars as
\begin{align}
\boldsymbol{\mu}_i &\sim (1-\epsilon)\,\mathcal{N}\!\left(\mathbf{m}_i,\; f^2\mathsf{C}_i + \mathsf{S}_i\right) + \epsilon\,\mathcal{N}\!\left(\mathbf{m}_i,\; (3f)^2\mathsf{C}_i + \mathsf{S}_i\right), \nonumber\\
v_{{\rm los},i} &\sim \mathcal{N}\!\left(\bar{v}_i,\; \siglos^2(R_i) + e_i^2 + u_i\,j^2\right),
\label{eq:model}
\end{align}
where $\mathcal{N}(\mathbf{a}, \mathsf{B})$ denotes a Gaussian distribution of mean $\mathbf{a}$ and covariance $\mathsf{B}$.

The first line of Eq.~(\ref{eq:model}) describes the PMs. The PM of a member star is distributed around a mean value, $\mathbf{m}_i$, with a covariance that is the sum of two terms. The first one, $f^2\mathsf{C}_i$, is the covariance of its measurement errors, rescaled by a free parameter, $f$. The second one, $\mathsf{S}_i$, is the intrinsic dispersion of the galaxy at the position of the star (i.e., the quantity that we want to measure). It is given by
\begin{equation}
\mathsf{S}_i = \frac{1}{(\kappa D)^2}\,\mathsf{R}(\phi_i)\,{\rm diag}\!\left[\sigR^2(R_i),\, \sigT^2(R_i)\right]\mathsf{R}(\phi_i)^{\rm T} ,
\label{eq:intrinsic}
\end{equation}
where $\sigR$ and $\sigT$ are the velocity dispersions along and perpendicular to the projected radius, $R_i$. The matrix $\mathsf{R}(\phi_i)$ rotates them by the position angle of the star, $\phi_i$, to the east--north frame, and the factor $(\kappa D)^2$ converts them to mas\,yr$^{-1}$ using the distance $D$.

The second Gaussian of the first line accounts for the non-Gaussian tails of the astrometric solutions. We assumed that a fraction $\epsilon$ of the member stars have errors three times larger than the rest.

The second line describes the $\vlos$ in a similar way. Its variance is the sum of the intrinsic dispersion along the line of sight, $\siglos^2$, the standardized error of the measurement, $e_i^2$, and the $\vlos$ jitter, $j^2$. The jitter only applies to the stars whose $\vlos$ could not be verified in a second independent catalog ($u_i = 1$, and $u_i = 0$ otherwise). For $j^2$, we used a Gaussian prior with the value and width measured in Sect.~\ref{sec:zeropoints}.

The means $\mathbf{m}_i$ and $\bar{v}_i$ are the PM and the $\vlos$ that a star at rest with respect to the galaxy would show at the position of star $i$. They are obtained by projecting the systemic velocity vector of the galaxy on the local reference frame of the star, which exactly accounts for the perspective expansion and rotation \citep[a gradient of $6\kms$ per degree in the $\vlos$ of Fornax;][]{Walker2008}. We described any ordered motion as the rotation of a rigid body about an arbitrary axis. Its component about the line of sight is a rotation in the plane of the sky, whose velocity is $v_{\rm rot}$ at $\Rh$, positive for counterclockwise rotation (from north to east). The other two components produce a linear gradient of the $\vlos$ across the galaxy, $\mathbf{k}\cdot\mathbf{x}_i$, where $\mathbf{x}_i$ is the position of the star on the sky and $\mathbf{k}$ is perpendicular to the projection of the rotation axis. Both $v_{\rm rot}$ and the vector $\mathbf{k}$ are free parameters.

Every star enters as a member with a weight $P_i$, and with a weight $1 - P_i$ through a broad component, with three times the listed PM errors and a $\vlos$ dispersion of $50\kms$. This component does not intend to describe the PMs of the MW field. Since the member lists only contain stars with $P \geq 0.9$, its only role is to limit the weight of the few members with large residuals (Appendix~\ref{app:tables}). The likelihood is therefore the product over all the stars of $P_i\,\mathcal{L}_{\rm mem} + (1 - P_i)\,\mathcal{L}_{\rm field}$, where the $\vlos$ factor is omitted for stars without spectroscopic measurements. This is the maximum-likelihood estimator of \citet{Pryor1993} and \citet{Walker2006}, which we generalized to two correlated PM components, to the membership probabilities of \getgaia{}, and to three nuisance parameters shared by all the stars ($f$, $\epsilon$, and $j$).

The errors of the PMs deserve special attention, since any error that is not accounted for adds to the dispersions. For the median member star of our sample, errors underestimated by just 5\% would add between \nErrFiveMin{} and \nErrFiveMax{} times the expected signal, $\sigma_\mu^2$, depending on the galaxy. We therefore multiplied the errors of each star by a factor that increases linearly with the local density of sources, and added a floor of $s_0 = \nPmFloor\,\mu$as\,yr$^{-1}$ per component in quadrature, which is not rescaled by $f$ (Appendix~\ref{app:robustness}). The scale $f$ accounts for any remaining difference. It has a Gaussian prior centered on the factor by which the parallax errors of the same stars are underestimated.

We only used the PMs of the stars with errors smaller than $\nPmMaxError\,\sigma_\mu$ (lower limits are tested in Appendix~\ref{app:tables}). The stars with larger errors are the majority of the members, but they hold just \nPmCutInfoRange\% of the information on the PM dispersions (Eq.~\ref{eq:neff}). Moreover, the membership selection removes the faint stars with the largest residuals wherever the MW field is dense, which would bias $f$ low and the PM dispersions high. These stars keep their $\vlos$ in the fits. For the stars that we use, the membership selection does not remove the wings of their PM distribution (Appendix~\ref{app:robustness}).

Lastly, the small-scale component of the systematic errors (Sect.~\ref{sec:systematics}) varies inside each galaxy. We measured its amplitude from the covariance between the PM residuals of pairs of stars, and corrected the PM of each star with the error predicted at its position, adding the uncertainty of the prediction to its covariance (Appendix~\ref{app:robustness}).

Equation~(\ref{eq:model}) is a function of the three velocity dispersions at the position of each star. In Sect.~\ref{sec:results}, we describe the different ways in which we allowed them to vary with position. In all of them, we found the maximum of the posterior with the L-BFGS-B algorithm \citep{Byrd1995}, and derived the uncertainties from the inverse of the Hessian matrix.

\section{Internal kinematics of the classical dSphs}\label{sec:results}

\subsection{Systemic velocities, nuisance parameters, and rotation}\label{sec:systemic}

Table~\ref{tab:systemic} lists the results of the global fit of each galaxy, in which a single dispersion is fitted for each velocity component. The systemic $\vlos$ are measured with uncertainties of \nVsysErrRange$\kms$.

For the galaxies with measured PM dispersions (\nPmMeasuredNames), we obtain error scales in the range $f = {}$\nFFitRange, and \nEpsRange\% of their members show inflated errors ($\epsilon$). This indicates that the PM errors of our model are correct within a few percent once their dependence on crowding is taken into account (Sect.~\ref{sec:likelihood}). The PM dispersions are, however, very sensitive to these parameters. Repeating the global fits with $f = 1$ changes them by \nFFixedBiasRange\% (see Appendix~\ref{app:robustness}). Likewise, neglecting the $\vlos$ jitter, $j$, would increase $\siglos$ by \nNoJitterBiasRange\%. Our $\siglos$ agree with those in the Local Volume Database within $\nLitSigLosDevMax\sigma$. With the $\vlos$ of the pulsating stars (Sect.~\ref{sec:loscuts}), the $\siglos$ of Draco would be $\nDraSigLosPuls\kms$ and that of Ursa~Minor $\nUMiSigLosPuls\kms$. The rest would change by less than $\nPulsOthersMax\kms$.

Table~\ref{tab:systemic} also lists the rotation of the galaxies in the plane of the sky. The rotation is only significant at more than $3\sigma$ in \nVrotDetectedList{} \citep[see also][]{Martinez-Garcia2021}, and none of the other galaxies shows rotation above $\nVrotRestMaxSig\sigma$. We tested whether that of \nVrotDetectedList{} could be an artifact of the projection of the systemic motion or of the catalog itself, and found no evidence for it (Appendix~\ref{app:robustness}). A detailed analysis of the rotation of these galaxies is presented in \citet{Martinez-Garcia2026b}.

Gradients in the $\vlos$ are also known in some of these galaxies \citep{Battaglia2008,Walker2008,Battaglia2011,delPino2017,Vitral2026}. \citet{Martinez-Garcia2023} found them in Carina, Draco, Fornax, and Ursa Minor, and showed that they are related to the orbital history of the galaxies, which indicates that they are induced by the tidal forces of the MW \citep[see also][]{Martinez-Garcia2023b}. The perspective gradient amounts to \nPerspGradRange$\kms$\,deg$^{-1}$ in these galaxies. Our fits include a linear gradient of the mean $\vlos$ on top of the perspective one (Table~\ref{tab:systemic}). This gradient differs from zero by more than $3\sigma$ in \nGlosDetectedList. However, the Bayesian information criterion (BIC) only favors the gradient in \nGlosBicFavoredList{} ($\Delta{\rm BIC} = {}$\nGlosBicFavoredValues; $+\nUMiGlosDBic$ in Ursa~Minor and $+\nDraGlosDBic$ in Draco, $\nDraGlosDBicPuls$ with its pulsating stars). In Sculptor we obtain $\nSclGlos\kms$\,deg$^{-1}$ toward a position angle of $\nSclGlosPA\degr$, which can be compared with the $7.6\kms$\,deg$^{-1}$ along the major axis found by \citet{Battaglia2008} and with the $4.0 \pm 1.5\kms$\,deg$^{-1}$ of \citet{ArroyoPolonio2024}. The PMs are less sensitive to these motions: At $\Rh$, the uncertainties of the rotation in the plane of the sky are \nRotErrRatioRange{} times larger than those of the gradients in the \nRotErrRatioN{} nearest galaxies.

\subsection{Dispersion profiles}\label{sec:profiles}\label{sec:binning}\label{sec:smooth}

\begin{figure*}
\centering
\includegraphics[width=\textwidth]{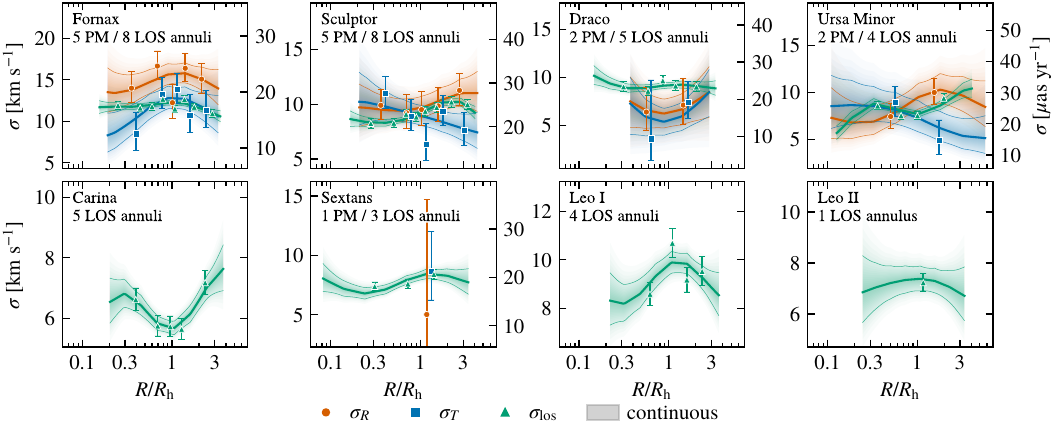}
\caption{Velocity dispersion profiles of the eight galaxies, from the \Gaia{} DR4 PMs ($\sigR$, circles; $\sigT$, squares) and from the literature $\vlos$ ($\siglos$, triangles). Symbols show the dispersions measured in annuli of equal information. Thick lines show the continuous profiles (posterior mean), with a shading that follows the density of the posterior out to its central 95\% and thin lines that enclose its central 68\%, over the radial range covered by the data of each component. Both the annuli and the profiles are fitted to the individual stars. The PM components are only shown for the galaxies with at least \nMinNeffGlobal\space effective stars in PM, with the scale in $\mu$as\,yr$^{-1}$ on the right-hand axes.}
\label{fig:profiles}
\end{figure*}

\begin{table*}
\caption{Velocity dispersions from the \Gaia{} DR4 PMs ($\sigR$, $\sigT$) and from the literature $\vlos$ ($\siglos$): global values, values at the half-light radius from the continuous profiles, and numbers of annuli.}
\label{tab:dispersions}
\centering
\fontsize{8}{10}\selectfont\medmuskip=1mu
\setlength{\tabcolsep}{3.2pt}
\begin{tabular}{@{}l r r r r r r r r r r r c@{}}
\toprule
 & \multicolumn{6}{c}{Global} & \multicolumn{5}{c}{At $\Rh$} & \\
\cmidrule(lr){2-7}\cmidrule(lr){8-12}
Galaxy & $\siglos$ & $\sigR$ & $\sigT$ & $\sigR$ & $\sigT$ & $\betapos$ & $\siglos$ & $\sigR$ & $\sigT$ & $\betapos$ & $\beta_{\rm 3D}$ & Annuli \\
 & [km\,s$^{-1}$] & [km\,s$^{-1}$] & [km\,s$^{-1}$] & [$\mu$as\,yr$^{-1}$] & [$\mu$as\,yr$^{-1}$] & & [km\,s$^{-1}$] & [km\,s$^{-1}$] & [km\,s$^{-1}$] & & & PM / $\vlos$ \\
\midrule
Carina & $6.21^{+0.17}_{-0.16}$ & -- & -- & -- & -- & -- & $5.7^{+0.2}_{-0.2}$ & -- & -- & -- & -- & 0 / 5 \\
Draco & $9.10^{+0.23}_{-0.23}$ & $6.8^{+1.9}_{-1.5}$ & $6.2^{+2.1}_{-1.5}$ & $17.7^{+5.0}_{-3.9}$ & $16.0^{+5.3}_{-4.0}$ & $0.18^{+0.41}_{-0.81}$ & $9.2^{+0.3}_{-0.3}$ & $6.3^{+1.7}_{-1.4}$ & $5.5^{+1.6}_{-1.2}$ & $0.25^{+0.36}_{-0.67}$ & $0.68^{+0.16}_{-0.29}$ & 2 / 5 \\
Fornax & $11.86^{+0.16}_{-0.16}$ & $14.9^{+1.0}_{-0.9}$ & $11.6^{+1.1}_{-1.0}$ & $22.1^{+1.4}_{-1.4}$ & $17.2^{+1.7}_{-1.5}$ & $0.39^{+0.10}_{-0.12}$ & $12.2^{+0.3}_{-0.3}$ & $15.7^{+1.2}_{-1.1}$ & $12.8^{+1.4}_{-1.2}$ & $0.34^{+0.13}_{-0.16}$ & $0.30^{+0.20}_{-0.31}$ & 5 / 8 \\
Leo I & $9.38^{+0.30}_{-0.29}$ & -- & -- & -- & -- & -- & $9.8^{+0.4}_{-0.4}$ & -- & -- & -- & -- & 0 / 4 \\
Leo II & $7.23^{+0.36}_{-0.34}$ & -- & -- & -- & -- & -- & $7.4^{+0.5}_{-0.5}$ & -- & -- & -- & -- & 0 / 1 \\
Sculptor & $9.25^{+0.15}_{-0.15}$ & $10.0^{+0.8}_{-0.7}$ & $8.8^{+0.7}_{-0.7}$ & $25.1^{+1.9}_{-1.8}$ & $22.1^{+1.9}_{-1.7}$ & $0.22^{+0.14}_{-0.17}$ & $9.2^{+0.2}_{-0.2}$ & $9.7^{+1.0}_{-0.9}$ & $9.0^{+0.9}_{-0.9}$ & $0.14^{+0.20}_{-0.26}$ & $0.19^{+0.24}_{-0.45}$ & 5 / 8 \\
Sextans & $7.81^{+0.23}_{-0.23}$ & $5.0^{+9.7}_{-3.3}$ & $8.7^{+3.3}_{-2.4}$ & $12.4^{+23.7}_{-8.1}$ & $21.3^{+8.2}_{-5.9}$ & $-1.96^{+2.56}_{-18.94}$ & $8.3^{+0.4}_{-0.3}$ & $5.0^{+9.6}_{-3.3}$ & $8.7^{+3.3}_{-2.4}$ & $-1.96^{+2.56}_{-18.89}$ & $-0.63^{+1.30}_{-\infty}$ & 1 / 3 \\
Ursa Minor & $8.28^{+0.23}_{-0.22}$ & $8.7^{+1.1}_{-0.9}$ & $7.1^{+1.3}_{-1.1}$ & $26.2^{+3.2}_{-2.8}$ & $21.4^{+3.8}_{-3.2}$ & $0.33^{+0.21}_{-0.30}$ & $7.7^{+0.3}_{-0.3}$ & $9.4^{+1.4}_{-1.3}$ & $7.3^{+1.8}_{-1.5}$ & $0.40^{+0.24}_{-0.39}$ & $0.45^{+0.26}_{-0.76}$ & 2 / 4 \\
\midrule
Ursa Major II & $5.02^{+1.13}_{-0.92}$ & $6.1^{+1.6}_{-1.3}$ & $3.1^{+2.3}_{-1.3}$ & $36.8^{+9.9}_{-7.8}$ & $19.1^{+13.7}_{-8.0}$ & $0.73^{+0.18}_{-0.58}$ & $5.1^{+1.3}_{-1.0}$ & $6.1^{+1.6}_{-1.3}$ & $3.1^{+2.3}_{-1.3}$ & $0.73^{+0.18}_{-0.58}$ & $0.83^{+0.12}_{-0.65}$ & 1 / 1 \\
\bottomrule
\end{tabular}
\tablefoot{Global: one dispersion per component over the whole sample (information-weighted), without the $\vlos$ of the pulsating stars (Sect.~\ref{sec:loscuts}). At $\Rh$: continuous profiles. $\betapos$, $\beta_{\rm 3D}$: anisotropies defined in Sect.~\ref{sec:anisotropy}; the latter includes the uncertainty of the distance. Annuli: numbers of PM and $\vlos$ annuli. The PM columns are given only for the galaxies with at least \nMinNeffGlobal\space effective stars in PM; the PM dispersions in km\,s$^{-1}$ assume the distances of Table~\ref{tab:sample} and scale with them, whereas those in $\mu$as\,yr$^{-1}$ and $\betapos$ do not. The uncertainties are 68\% intervals.}
\end{table*}

For the radial profiles, we divided each galaxy into elliptical annuli, and assigned each of them its own $\sigR$ and $\sigT$ (PM annuli) or $\siglos$ ($\vlos$ annuli). The annuli are defined on the circularized radius of the \getgaia{} ellipse, and all of them contain the same amount of information (i.e., the same $\Neff$; Eq.~\ref{eq:neff}). We used 20 effective stars per PM annulus (14 in Draco) and at least 150 per $\vlos$ annulus (eight annuli at most). The galaxies with fewer than \nMinNeffProfile{} effective stars in PM (Sect.~\ref{sec:errors}) were kept as a single PM annulus.

Binning discards the radius of each star within its bin, and its results depend on the choice of the bin edges. Therefore, we also derived the profiles as continuous functions of radius. For each component $c$, $\ln\sigma_c(R)$ is a piecewise linear function of $\log R$ between eight knots that span the 2--98\% range of the radii of the stars. We imposed a Gaussian-process prior \citep{RasmussenWilliams2006} on the values at the knots, with a squared-exponential kernel of amplitude 0.5 in $\ln\sigma$ and correlation length 0.5\,dex around a free constant. This prior makes the profile as flat as the data allow. The results are the posterior mean and its 68\% confidence band at any radius. Draco has the least information among the galaxies with PM profiles. We derived its band by sampling the posterior, and we only show its PM profiles over the radial range of its two annuli. Within this range they change by up to $\nDraPriorMaxKms\kms$ when the amplitude of the prior is halved or doubled, similar to their uncertainties, and beyond it they follow the prior. In the galaxies with a single PM annulus, we kept the PM dispersions constant and only $\siglos(R)$ was allowed to vary. The robustness of the profiles against the choice of the prior is analyzed in Appendix~\ref{app:tables}.

Figure~\ref{fig:profiles} shows the velocity dispersion profiles of the eight galaxies, and Table~\ref{tab:dispersions} lists the global values and those at the half-light radius. Along the line of sight, the dispersions are measured with a precision of \nRangeSigLosPrec\% globally and of \nRangeAnnLosPrec\% per annulus, using \nRangeAnnLosWords\space annuli. The continuous profiles reach a precision of \nRangeSmoothLosPrec\% at the half-light radius. In the plane of the sky, the dispersions of Fornax and Sculptor are resolved in \nFnxSclNAnnPM{} out to $3\Rh$, with a precision of \nRangeAnnPMPrec\% per component and annulus, and of \nFnxSigRPrec{}\% and \nSclSigRPrec{}\% globally. In the two annuli of Draco, this precision is about \nDraAnnPMPrec\%, and its inner $\sigT$ is not constrained.

In Sculptor and Ursa Minor, the two components in the plane of the sky are compatible with each other and with the line-of-sight one, as expected for nearly isotropic systems. Fornax and Draco depart from this behavior in opposite directions. In Fornax, $\sigR$ is larger than $\siglos$ over the whole radial range, with a difference of $\nFnxSigRLosDev\sigma$ in the global values, whereas $\sigT$ is compatible with $\siglos$. In Draco, both PM dispersions are lower than $\siglos$, although only by $\nDraSigRLosDev\sigma$ and $\nDraSigTLosDev\sigma$, respectively ($\nDraSigRLosDevPuls\sigma$ and $\nDraSigTLosDevPuls\sigma$ with the $\vlos$ of its pulsating stars). In Sextans, $\sigT$ differs from zero by $\nSexSigTSN\sigma$ and $\sigR$ by only $\nSexSigRSN\sigma$, and they are the most sensitive to the prior on $f$ (Table~\ref{tab:robustness}). We do not consider them a detection. The binned and the continuous estimates are in good agreement. The caveats of these measurements are discussed in Appendix~\ref{app:caveats}.

\begin{figure*}
\centering
\includegraphics[width=\textwidth]{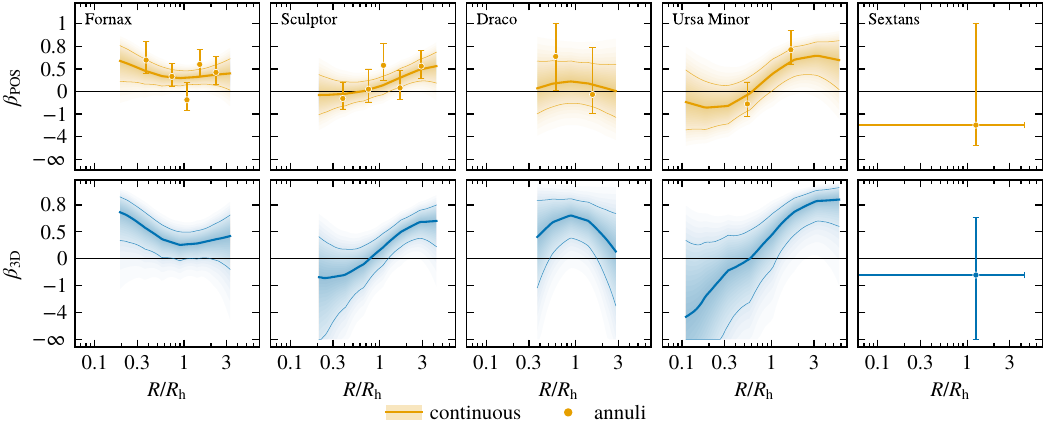}
\caption{Velocity anisotropy of the five galaxies with measured PM dispersions. Upper panels: projected anisotropy, $\betapos = 1 - \sigT^2/\sigR^2$ (orange). The shaded bands (as in Fig.~\ref{fig:profiles}) and the points show the continuous profiles and the annuli, respectively. For Sextans, the points show the global values, and the horizontal bars the radial range covered by its PM sample. Lower panels: anisotropy derived from the three velocity components, $\beta_{\rm 3D}$ (Eq.~\ref{eq:beta3d}; blue). The vertical axes are linear in $\beta/(2 - \beta)$, so that radial and tangential anisotropies of the same strength lie at the same distance from zero.}
\label{fig:anisotropy}
\end{figure*}

With the errors of DR4, a PM dispersion can also be measured in one galaxy outside the eight classical dSphs, Ursa~Major~II (Table~\ref{tab:dispersions}). We obtain $\sigR = \nUMaIISigR\kms$ and $\sigT = \nUMaIISigT\kms$, while its $\siglos = \nUMaIISigLos\kms$ ($\nUMaIISigLosPuls\kms$ with the $\vlos$ of its \nUMaIINPuls{} pulsating stars). Only $\sigR$ is detected. It should be noted that this result relies on just \nUMaIINeff{} effective stars, and that the scale of the PM errors is poorly constrained in this galaxy ($f = \nUMaIIF$). Fixing $f = 1$, we obtain $\sigR = \nUMaIISigRFOne\kms$.

\subsection{Velocity anisotropy}\label{sec:anisotropy}\label{sec:beta3d}

\begin{figure}
\centering
\includegraphics[width=\columnwidth]{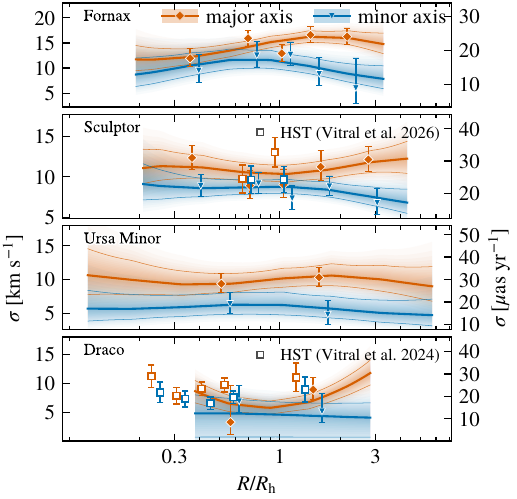}
\caption{Dispersions of the PMs along the major axis (diamonds) and the minor axis (triangles) of Fornax, Sculptor, Ursa~Minor, and Draco, with annuli and continuous profiles as in Fig.~\ref{fig:profiles}. The open squares show the \textit{HST} PM dispersions of \citet{Vitral2024,Vitral2026} in fields at fixed position angles, converted with our distances and colored by the axis that each component follows. The right-hand axes are in $\mu$as\,yr$^{-1}$.}
\label{fig:axes}
\end{figure}

The ratio between the two velocity dispersions in the plane of the sky is a direct measurement of the anisotropy of the stellar orbits projected along the line of sight, $\betapos = 1 - \sigT^2/\sigR^2$. It does not require any dynamical model, nor any assumption about the distance. Figure~\ref{fig:anisotropy} shows $\betapos$ for the five galaxies with measured PM dispersions, as a function of radius for Fornax, Sculptor, Draco, and Ursa Minor, and as a single global value for Sextans. At the half-light radius, we obtain $\betapos = \nFnxBetaPosRh$ for Fornax, $\nSclBetaPosRh$ for Sculptor, $\nUMiBetaPosRh$ for Ursa Minor, and $\nDraBetaPosRh$ for Draco. In Fornax, it varies from $\nFnxBetaPosHalfRh$ at $\Rh/2$ to $\nFnxBetaPosTwoRh$ at $2\Rh$, and in Sculptor from $\nSclBetaPosHalfRh$ to $\nSclBetaPosTwoRh$. Fornax is the only galaxy in which $\betapos$ differs significantly from zero, with a global value of $\nFnxBetaPosGlobal$.

The three velocity dispersions can be combined into a direct measurement of the anisotropy of the stellar orbits. Let us consider a velocity ellipsoid aligned with the spherical coordinates, with radial and tangential dispersions $\sigma_r$ and $\sigma_t$. In projection, $\sigT^2$ measures $\langle\sigma_t^2\rangle$ and $\siglos^2 + \sigR^2 - \sigT^2$ measures $\langle\sigma_r^2\rangle$, where the brackets denote the average along the line of sight, weighted by the density of the stars. We define the anisotropy
\begin{equation}
\beta_{\rm 3D} = 1 - \frac{\langle\sigma_t^2\rangle}{\langle\sigma_r^2\rangle} = 1 - \frac{\sigT^2}{\siglos^2 + \sigR^2 - \sigT^2} .
\label{eq:beta3d}
\end{equation}
This estimator was derived by \citet{Massari2018} from the spherical Jeans equations. Unlike $\betapos$, which tends to zero toward the center regardless of the orbits, $\beta_{\rm 3D}$ is the anisotropy of the stars averaged along the line of sight. However, it depends on the distance. We derived $\beta_{\rm 3D}$ from the continuous profiles at each projected radius, including the uncertainties of the three dispersions and of the distance.

The lower panels of Fig.~\ref{fig:anisotropy} show $\beta_{\rm 3D}$. At the half-light radius, we obtain $\beta_{\rm 3D} = \nFnxBetaThreeRh$ for Fornax, $\nSclBetaThreeRh$ for Sculptor, $\nUMiBetaThreeRh$ for Ursa Minor, and $\nDraBetaThreeRh$ for Draco (see Table~\ref{tab:dispersions}). With the $\vlos$ of the pulsating stars, we would obtain $\nDraBetaThreeRhPuls$ for Draco and $\nUMiBetaThreeRhPuls$ for Ursa~Minor. It is important to note that this estimator is exact only if the two tangential dispersions are equal, as is the case in a spherical system. Therefore, $\beta_{\rm 3D}$ should not be directly compared with the intrinsic anisotropy of an axisymmetric model.

\begin{figure*}
\centering
\includegraphics[width=\textwidth]{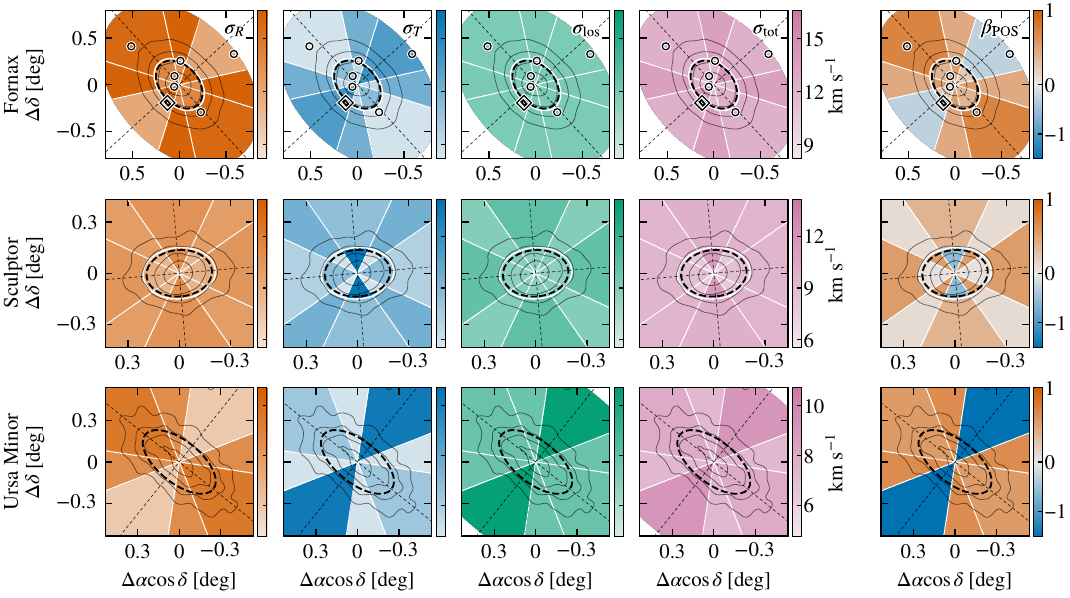}
\caption{Two-dimensional maps of the three velocity dispersions, of the total dispersion, $\sigma_{\rm tot}$ (their quadratic mean, shown where the three are measured), and of $\betapos$ for Fornax (top), Sculptor (middle), and Ursa~Minor (bottom), measured in the sectors of Sect.~\ref{sec:anisotropy}: within $30\degr$ in position angle of the major axis, within $30\degr$ of the minor axis, and the rest. In Fornax and Sculptor, the sectors are divided at the radius that contains half of the PM information. White lines separate the cells, which are drawn out to the radius that contains 98\% of the information of each component. The four dispersion maps of each galaxy share the same range of values, which covers all their cells and is given in the color bar of the fourth one. In Fornax, the open circles mark its globular clusters \citep[positions from SIMBAD;][]{Wenger2000}, and the diamond marks the shell found by \citet{Coleman2004}. Thin contours show the surface density of member stars, the thin dashed lines the major and the minor axes, and the dashed ellipse the half-light radius. North is up and east is to the left.}
\label{fig:maps}
\end{figure*}

The three-dimensional anisotropy of dSphs has been measured before with this estimator, combining PMs from \textit{HST} and \Gaia{} with $\vlos$. For Sculptor, \citet{Massari2018} obtained $\beta = 0.86^{+0.12}_{-0.83}$, and \citet{delPino2022} $0.46 \pm 0.44$. For Draco, \citet{Massari2020} found $\beta = 0.25^{+0.47}_{-1.38}$, and \citet{delPino2022} $0.75 \pm 0.30$. More recently, \citet{Vitral2024} and \citet{Vitral2026} fitted axisymmetric Jeans models to \textit{HST} PMs with time baselines of about 20 years. Their anisotropies cannot be compared directly with $\beta_{\rm 3D}$, which assumes spherical symmetry. For Draco, the spherical model of \citet{Vitral2024} yields $0.39^{+0.13}_{-0.14}$. For Sculptor, the models of \citet{ArroyoPolonio2025} predicted isotropy at the center and radial anisotropy in the outskirts, in line with our profiles. Our measurements are compatible with these works within the uncertainties, which are still large in all cases. The main difference is found in Fornax, for which \citet{delPino2022} measured $\sigR = 8.0 \pm 3.5\kms$ and $\sigT = 13 \pm 4\kms$. We obtain $\sigR = \nFnxSigRGlobal\kms$ and $\sigT = \nFnxSigTGlobal\kms$, which differ from those values by $\nFnxSigRDevDP\sigma$ and $\nFnxSigTDevDP\sigma$, respectively. It should be noted that those measurements are based on tens to a few hundred stars located in the \textit{HST} fields, whereas ours use all the member stars of each galaxy.

As mentioned above, $\betapos$ tends to zero toward the center of a spherical galaxy. This is not what we observe in Fornax, where $\sigR$ exceeds $\sigT$ at all radii. We therefore tested whether the difference between the two PM dispersions follows the radial direction or the axes of the galaxies. To this end, we repeated the fits of \nAxesNames{} with the PM of each star decomposed into its components parallel to the major and to the minor axis of the galaxy. The stars and the annuli are the same as in the radial and tangential case. In \nAxesNMajor{} galaxies, the dispersion is larger along the major axis (Fig.~\ref{fig:axes}). The global fits yield $\nFnxSigMajor$ and $\nFnxSigMinor\kms$ in Fornax, $\nSclSigMajor$ and $\nSclSigMinor\kms$ in Sculptor, and $\nUMiSigMajor$ and $\nUMiSigMinor\kms$ in Ursa Minor. The differences are significant at the $\nFnxAxesSig\sigma$, $\nSclAxesSig\sigma$, and $\nUMiAxesSig\sigma$ levels, respectively, once the correlation between the two dispersions is taken into account, and these fits are slightly better than those with the radial and tangential components ($\Delta\ln L = \nAxesDlnLRange$ for the same number of parameters). In Draco, fitted in the same way, the two dispersions are $\nDraSigMajor$ and $\nDraSigMinor\kms$ ($\nDraAxesSig\sigma$). To compare this difference with $\betapos$, we define the anisotropy between the two axes in the same way, $\beta_{\rm axes} = 1 - \sigma_{\rm min}^2/\sigma_{\rm maj}^2$. Here, $\sigma_{\rm maj}$ and $\sigma_{\rm min}$ are the dispersions along the major and the minor axis. We obtain $\beta_{\rm axes} = \nFnxBetaAxes$ for Fornax, $\nSclBetaAxes$ for Sculptor, and $\nUMiBetaAxes$ for Ursa Minor. Their global $\betapos$ are lower, $\nFnxBetaPosGlobal$, $\nSclBetaPosGlobal$, and $\nUMiBetaPosGlobal$, respectively (Table~\ref{tab:dispersions}). Therefore, the two PM dispersions differ more when they are measured along the axes of the galaxy than along the radial and tangential directions. A larger dispersion along the major axis is the behavior expected if the flattening of these galaxies is supported by the anisotropy of their velocity dispersions. Their rotation is too small to explain it \citep{Martinez-Garcia2026b}. It also means that part of the difference between $\sigR$ and $\sigT$ is not a radial anisotropy, and that the spherical symmetry assumed by $\beta_{\rm 3D}$ is just an approximation in these galaxies.

The radial anisotropy and the alignment with the major axis can be separated with the position angle. Near the major axis, the radial direction coincides with the major axis, and both effects increase $\sigR$ with respect to $\sigT$. Near the minor axis, they act in opposite senses. Therefore, $\betapos$ should be highest near the major axis and lowest near the minor axis. We tested this with the individual stars of Fornax and Sculptor, fitting $\sigR$ and $\sigT$ separately to those within $\pm30\degr$ in position angle of each axis and combining opposite sectors. The remaining stars keep their own dispersions in the same fit, so that all the stars constrain the nuisance parameters and the mean motion, as in the global fit. Both galaxies follow the expected pattern: $\betapos$ is higher near the major axis than near the minor axis. In Fornax, we obtain $\betapos = 0.56^{+0.13}_{-0.20}$ near the major axis, where the PM dispersions are $15.0 \pm 1.2$ and $10.0 \pm 1.8\kms$, and $0.03^{+0.27}_{-0.37}$ near the minor axis, where the two effects compensate each other and the dispersions are similar ($14.2 \pm 1.9$ and $14.0 \pm 1.5\kms$). In Sculptor, we obtain $0.34^{+0.18}_{-0.25}$ and $-0.15^{+0.31}_{-0.42}$. In both galaxies, the stars of the two sets of sectors have compatible radial distributions, and $\betapos$ remains higher near the major axis in both halves when each sector is split at the median radius (Fig.~\ref{fig:maps}). These values are the ones expected when both effects are present. A radial anisotropy alone would give the same $\betapos$ at all position angles. A velocity ellipsoid aligned with the axes alone, with the dispersions of the global fit along them, would reproduce the values near the major axis ($0.47$ in Fornax and $0.37$ in Sculptor), but it would give $-0.86$ and $-0.54$ near the minor axis, below the measured ones. The combination of both effects also explains why $\betapos$ is positive over most of Fornax (Sect.~\ref{sec:maps}): It only vanishes near the minor axis.

The PM dispersions measured with \textit{HST} in Draco \citep{Vitral2024} and Sculptor \citep[][E.~Vitral, priv.\ comm.]{Vitral2026} allow an external test (Fig.~\ref{fig:axes}). Their fields lie close to the major axis of Draco and along the minor axis of Sculptor, where the radial and tangential directions approximately coincide with these axes. The comparison is not exact, since in an axisymmetric system the dispersions vary with position angle at a given radius \citep{Vitral2024}, whereas ours average over all angles. In PM, the \textit{HST} values differ from our profiles by at most $\nHstSclDevMax\sigma$ in Sculptor and $\nHstDraProfDevMax\sigma$ in Draco (\nHstDraProfN{} of its \nHstDraNFields{} radii lie within our profiles), where their mean exceeds our global values by $\nHstDraDevMajor\sigma$ and $\nHstDraDevMinor\sigma$ along the major and the minor axis.

\subsection{Two-dimensional maps}\label{sec:maps}

Figure~\ref{fig:maps} shows the two-dimensional maps of the three velocity dispersions, of their quadratic mean, and of $\betapos$ for Fornax, Sculptor, and Ursa~Minor. The maps are divided into the sectors of Sect.~\ref{sec:anisotropy}: the stars within $30\degr$ in position angle of the major axis, those within $30\degr$ of the minor axis, and the remaining ones, with opposite sectors combined. In Fornax and Sculptor, each sector is also divided at the radius that contains half of the PM information ($1.08$ and $1.10\,\Rh$, respectively). Each cell has its own $\sigR$, $\sigT$, and $\siglos$, and all the cells of a galaxy are fitted together to the individual stars, as the annuli of Sect.~\ref{sec:profiles}. The PM dispersions of the cells have a precision of 10--36\% in Fornax and Sculptor, and of 14--60\% in Ursa~Minor.

Maps of the velocity dispersions in the plane of the sky had been obtained for Sagittarius and the Large Magellanic Cloud \citep{VasilievBelokurov2020,GaiaLuri2021}. To our knowledge, ours are the first for the galaxies of our sample, which we resolve in sectors. In the three galaxies, $\betapos$ is higher near the major axis than near the minor axis, as expected when the dispersion is larger along the major axis (Sect.~\ref{sec:anisotropy}). Over the whole radial range, the difference is significant at the $1.7\sigma$ level in Fornax, $1.2\sigma$ in Sculptor, and $2.0\sigma$ in Ursa~Minor, where we obtain $\betapos = 0.55^{+0.18}_{-0.30}$ near the major axis and $-1.9^{+1.7}_{-4.1}$ near the minor axis. Since the three galaxies are independent, the probability that these differences arise by chance is below 1\%. Here and below, the significances are those of the likelihood ratio with respect to a fit without the difference. They cannot be an artifact of the two corrections applied to the PMs either: The quasars give a single offset per galaxy (Sect.~\ref{sec:systematics}), and the correlated errors change the PM dispersions by \nPmSysDSigmaMax\% at most (Appendix~\ref{app:robustness}).

In Fornax and Sculptor, the cells also show how this dependence changes with radius. In Fornax, it arises outside $\Rh$, where we obtain $\betapos = 0.71^{+0.14}_{-0.26}$ near the major axis and $-0.28^{+0.55}_{-0.98}$ near the minor axis ($2.0\sigma$), against $0.37^{+0.23}_{-0.35}$ and $0.20^{+0.26}_{-0.39}$ inside ($0.4\sigma$). This is the radius beyond which its dispersions along the two axes separate (Fig.~\ref{fig:axes}). In Sculptor, the PM dispersions inside $\Rh$ are larger near the minor axis than near the major axis ($12.5 \pm 1.3$ and $8.7 \pm 1.0\kms$ in quadratic mean, a $2.2\sigma$ difference). Outside $\Rh$, they are similar ($9.7 \pm 1.4$ and $9.0 \pm 1.1\kms$), and $\betapos$ is positive near both axes, in line with the radial anisotropy of its outer parts (Fig.~\ref{fig:anisotropy}). These changes could be related to the several chemo-kinematic stellar components of these galaxies \citep{Battaglia2008,delPino2017,ArroyoPolonio2024}. Their rotation in the plane of the sky also changes around $\Rh$: The rotation curve of Fornax peaks at $0.75\,\Rh$ and flattens beyond $\Rh$, and Sculptor shows hints of counterrotation between its inner and outer regions \citep{Martinez-Garcia2026b}.

Along the line of sight, the dispersion of Fornax is the same in all the cells ($11.8$--$11.9\kms$), and that of Sculptor increases outward, as in its profile (Fig.~\ref{fig:profiles}). In Ursa~Minor, $\siglos$ is larger near the minor axis ($10.5 \pm 0.7\kms$) than near the major axis ($7.9 \pm 0.3\kms$) and in the remaining sectors ($7.8 \pm 0.4\kms$), by $4.1\sigma$ and $3.6\sigma$, respectively. This could be related to its two stellar populations: The metal-poor one is kinematically hotter and rounder than the metal-rich one \citep{Pace2020}, so its fraction should be higher near the minor axis.

\section{Conclusions}\label{sec:conclusions}

In this work, we have presented the systemic PMs of \nNSysRecovered{} dwarf galaxies of the LG derived with \getgaia{}~2.0 from \Gaia{} DR4. We also analyzed the internal kinematics of the eight classical dSph satellites of the MW, and measured the three components of their velocity dispersion in the galaxies where the \Gaia{} PMs allow it, covering the full extent of their main bodies. We combined the PMs of \Gaia{} DR4 for the member stars selected by \getgaia{} with the $\vlos$ from seven published spectroscopic catalogs, using a likelihood defined star by star that allowed us to derive binned and continuous profiles. We searched for spatially correlated errors of the PMs using the member stars themselves. The main results can be summarized as follows.

\begin{itemize}
\item We provide the systemic PMs of \nNSysRecovered{} dwarf galaxies of the LG, and the systemic $\vlos$ of \nVcatGalaxies{} of them from published catalogs. The total uncertainties of the PMs have a median of \nSysCmpTotMedian$\,\mu$as\,yr$^{-1}$, and are typically \nSysCmpTotRatioDrThree{} times smaller than those obtained from DR3 with the same code. In \nSysCmpNBelowFloor{} galaxies, they are already below the systematic floor of that release. Our PMs agree with the previous measurements, with \nSysCmpFracTwo\% of the differences within $2\sigma$.
\item We detect the PM dispersion of Fornax, Sculptor, Ursa Minor, and Draco. Fornax and Sculptor show resolved profiles, with \nFnxNAnnPM\space annuli out to $3\Rh$ and a precision of \nRangeAnnPMPrec\% per annulus, and Ursa Minor and Draco are resolved in \nUMiNAnnPM\space annuli. Together with the $\vlos$, they provide the three components of the velocity dispersion of these galaxies. To our knowledge, these are the first PM dispersions of these galaxies obtained with \Gaia{} alone, the first of any kind for Ursa Minor, and the first profiles and maps that cover their full extent. We also detect the radial PM dispersion of Ursa~Major~II at the $\nUMaIISigRSN\sigma$ level ($\nUMaIISigRFOneSN\sigma$ with $f = 1$).
\item Fornax is the only galaxy with a significant anisotropy in the plane of the sky ($\betapos = \nFnxBetaPosGlobal$ globally). However, the largest differences are not found between the radial and the tangential directions, but between the axes of the galaxies. In \nAxesNames, the PM dispersions are larger along the major axis than along the minor one, at the $\nAxesSigRange\sigma$ level, and the anisotropy between both axes exceeds $\betapos$. This is the behavior expected if the flattening of these galaxies is supported by the anisotropy of their velocity dispersions. Accordingly, $\betapos$ is higher near the major axis than near the minor axis in the three galaxies ($1.7\sigma$, $1.2\sigma$, and $2.0\sigma$, with a probability below 1\% of arising by chance in all of them). In Fornax, this difference arises outside $\Rh$, and in Sculptor the PM dispersions inside $\Rh$ are larger near the minor axis ($2.2\sigma$). In Ursa~Minor, $\siglos$ is larger near the minor axis than near the major axis ($4.1\sigma$), which could be related to its two stellar populations.
\item We do not detect spatially correlated errors in the DR4 PMs of these galaxies on scales of about $0\fdg3$. Their amplitude is lower than $\nPmSysAmpUpper\,\mu$as\,yr$^{-1}$ at the \nPmSysLimitLevel\% confidence level, which is more than \nPmSysEdrUpperRatio{} times below the value found in EDR3. On the other hand, the listed errors of the PMs are underestimated by a factor of \nCalInflPm{} for isolated sources. This factor increases with crowding, by up to a factor of \nScaleMaxMax{} in our sample (Eq.~\ref{eq:kcrowd}). The PM dispersions are very sensitive to these errors, and to the selection of the stars that are used to measure them.
\end{itemize}

Future \Gaia{} data releases will greatly improve the precision of the PMs, whose errors decrease with the time baseline, $T$, as $T^{-3/2}$. With twice the time baseline of DR4, the PM errors would be \nDrFiveErrRatio{} times the present ones. Assuming these errors for the fifth \Gaia{} data release, the effective numbers of stars listed in Table~\ref{tab:sample} would be multiplied by factors of \nDrFiveNeffRange. This will allow us to resolve the PM dispersion profiles of Draco and Ursa Minor in several annuli, and will bring Carina and Sextans to the level currently achieved for those two galaxies.

\begin{acknowledgements}
We thank the anonymous referee for a thorough and constructive review, which has improved this paper. This project is part of the HSTPROMO (High-resolution Space Telescope PROper MOtion) Collaboration (\url{https://www.stsci.edu/~marel/hstpromo.html}), a set of projects aimed at improving our dynamical understanding of stars, clusters, and galaxies in the nearby Universe through measurement and interpretation of PMs from \textit{HST}, \Gaia{}, \textit{JWST}, \textit{Roman} and other space observatories. We thank the collaboration members for the sharing of their ideas and software. A.~del~Pino, A.~M.~Mart\'inez-Garc\'ia, and J.~A.~Alzate-Trujillo acknowledge financial support from the Severo Ochoa grant CEX2021-001131-S (MICIU/AEI/10.13039/501100011033), from the Spanish Ministry of Science and Innovation project PID2024-155572NB-C22 (MICIU/AEI/10.13039/501100011033, FEDER, EU), and from the RyC-MAX grant 20245MAX008 (CSIC). A.~del~Pino and J.~A.~Alzate-Trujillo also acknowledge support from grant CNS2025-166660. A.~del~Pino also acknowledges funding from the Ram\'on y Cajal fellowship RYC2022-038448-I (MICIU/AEI/10.13039/501100011033, co-funded by the European Social Fund Plus). A.~del~Pino also thanks Dr.~Sara Bertran de Lis Mas for her support during this project. This work has made use of data from the European Space Agency (ESA) mission \Gaia{} (\url{https://www.cosmos.esa.int/gaia}), processed by the \Gaia{} Data Processing and Analysis Consortium (DPAC, \url{https://www.cosmos.esa.int/web/gaia/dpac/consortium}). Funding for the DPAC has been provided by national institutions, in particular the institutions participating in the \Gaia{} Multilateral Agreement. This work has also made use of the Local Volume Database \citep{Pace2024}, and of the following software: NumPy \citep{Harris2020}, SciPy \citep{Virtanen2020}, pandas \citep{McKinney2010}, Matplotlib \citep{Hunter2007} and Astropy \citep{astropy2022}. The code used for this analysis was developed with the assistance of a large language model, used as a programming assistant under the direction of the first author; all the methods were specified, reviewed and validated by the first author through the tests described in Appendix~\ref{app:robustness}. A large language model also assisted in the writing of the text, which the authors reviewed and edited.
\end{acknowledgements}

\section*{Data availability}
The catalogs of member stars of all the galaxies analyzed in this work are publicly available at \url{https://github.com/AndresdPM/Dwarfs_DR4_kinematics}. The repository also contains the systemic PMs listed in Table~\ref{tab:lg}, the velocity dispersions measured in annuli, and the figures that are not included in this paper.

\begin{appendix}
\nolinenumbers
\section{Systemic proper motions and line-of-sight velocities of the Local Group dwarf galaxies}\label{app:lg}

Table~\ref{tab:lg} lists the systemic PMs of Sect.~\ref{sec:lg}. The distances adopted for the runs \citep{delPino2026} differ from those of the table by \nNSysDistanceMaxDiff\% at most.

The table also lists the systemic $\vlos$ of the \nVcatGalaxies{} galaxies with at least three member stars in the \nVcatN{} catalogs of Table~\ref{tab:vcatalogs} (Sect.~\ref{sec:los}). This is the mean $\vlos$ of the members. We fitted it by maximum likelihood together with their intrinsic dispersion, after an iterative $3\sigma$ clipping.

The standardization of Appendix~\ref{app:zeropoints} refers the catalogs of each galaxy to \citet{Walker2023}, but this catalog has member stars in only \nVcatGalaxiesRef{} of these galaxies. We therefore measured the zero point of each catalog with respect to it using all the stars in common, in all the galaxies and regardless of their membership. We only used the $\vlos$ with errors below $5\kms$. The zero point is the mean of the $\vlos$ differences, weighted by their errors and clipped at $3\sigma$. We tied \nVcatDirect\space catalogs in this way, and \nVcatChained\space more through \citet{Geha2026}, since it shares no stars with \citet{Walker2023}. The zero points range from $\nVcatOffsetMin$ to $\nVcatOffsetMax\kms$, with uncertainties of \nVcatOffsetErrRange$\kms$ (Table~\ref{tab:vcatalogs}). We subtracted them from the $\vlos$ of each catalog, and added their uncertainties to those of the systemic $\vlos$. These zero points are means over the galaxies. In the \nVcatZpScatterN{} galaxies with a standardization of their own that \citet{Geha2026} covers, its zero point changes with a scatter of $\nVcatZpScatter\kms$. We added this scatter in quadrature to the systemic $\vlos$ of the \nVcatGalaxiesTied{} galaxies whose zero point relies on these means.

The remaining \nVcatOwn\space catalogs could not be tied, most of them for lack of stars in common. \citet{Fritz2019} shares \nVcatWeakNFritz\space stars with \citet{Walker2023}, which yield a zero point of $\nVcatWeakFritz\kms$. We did not apply zero points with uncertainties above $\nVcatMaxError\kms$, since they would add more error than they remove. The $\vlos$ of these catalogs remain on the zero point of the original works. This affects the 12 galaxies marked in Table~\ref{tab:lg}. Judging from the zero points of the tied catalogs, their systemic $\vlos$ may be off by up to about $2\kms$.

We also considered the catalogs of the satellites of M31 of \citet{Geha2006}, \citet{Geha2010}, \citet{Tollerud2012}, \citet{Collins2013}, \citet{Kirby2020}, \citet{Charles2023}, and \citet{Preston2019}. Most of their stars are fainter than our magnitude limit, and none is among our members.

\begin{table*}
\caption{Systemic PMs of the dwarf galaxies of the LG derived with \getgaia{} from \Gaia{} DR4.}
\label{tab:lg}
\centering
\footnotesize
\renewcommand{\arraystretch}{0.76}
\setlength{\aboverulesep}{0.3ex}\setlength{\belowrulesep}{0.5ex}
\setlength{\tabcolsep}{1.6pt}
\begin{tabular}{l r r r c c r c c r r r}
\toprule
 & & & & \multicolumn{3}{c}{Uncorrected} & \multicolumn{3}{c}{Corrected with the quasars} & \multicolumn{2}{c}{Line of sight} \\
\cmidrule(lr){5-7}\cmidrule(lr){8-10}\cmidrule(lr){11-12}
Galaxy & $D$ & $N$ & $S$ & $\mu_{\alpha*}$ & $\mu_\delta$ & \multicolumn{1}{c}{$\rho$} & $\mu_{\alpha*}$ & $\mu_\delta$ & \multicolumn{1}{c}{$\rho$} & $N_v$ & $\vlos$ \\
 & [kpc] & & & [mas\,yr$^{-1}$] & [mas\,yr$^{-1}$] & & [mas\,yr$^{-1}$] & [mas\,yr$^{-1}$] & & & [km\,s$^{-1}$] \\
\midrule
Andromeda II\smash{$^\S$} & 667 & 5 & 3.4 & $-0.118 \pm 0.075$ & $-0.177 \pm 0.081$ & $+0.21$ & $-0.113 \pm 0.075$ & $-0.175 \pm 0.081$ & $+0.21$ & -- & -- \\
Antlia II\tablefootmark{b} & 124 & 395 & 38.9 & $-0.091 \pm 0.002$ & $+0.096 \pm 0.003$ & $+0.09$ & $-0.098 \pm 0.003$ & $+0.100 \pm 0.003$ & $+0.06$ & 59 & $292.3 \pm 0.6$ \\
Aquarius II\smash{$^\S$} & 108 & 18 & 8.0 & $-0.006 \pm 0.031$ & $-0.498 \pm 0.026$ & $-0.02$ & $-0.000 \pm 0.032$ & $-0.496 \pm 0.026$ & $-0.02$ & 5 & $-61.8 \pm 2.5$ \\
Bo\"otes I & 66 & 178 & 30.3 & $-0.367 \pm 0.007$ & $-1.082 \pm 0.007$ & $-0.10$ & $-0.371 \pm 0.007$ & $-1.079 \pm 0.007$ & $-0.09$ & 109 & $103.0 \pm 0.5$ \\
Bo\"otes II & 42 & 18 & 11.2 & $-2.400 \pm 0.036$ & $-0.538 \pm 0.039$ & $-0.18$ & $-2.405 \pm 0.036$ & $-0.535 \pm 0.039$ & $-0.18$ & 16 & $-128.8 \pm 0.7$ \\
Bo\"otes III\tablefootmark{b} & 49 & 58 & 8.3 & $-1.128 \pm 0.008$ & $-0.905 \pm 0.008$ & $-0.07$ & $-1.134 \pm 0.008$ & $-0.901 \pm 0.008$ & $-0.07$ & 20 & $191.2 \pm 0.3$ \\
Bo\"otes IV & 209 & 6 & 3.6 & $-0.204 \pm 0.105$ & $+0.087 \pm 0.130$ & $+0.01$ & $-0.207 \pm 0.105$ & $+0.092 \pm 0.130$ & $+0.01$ & -- & -- \\
Bo\"otes V & 102 & 8 & 6.0 & $-0.189 \pm 0.018$ & $-0.233 \pm 0.024$ & $+0.07$ & $-0.192 \pm 0.018$ & $-0.227 \pm 0.024$ & $+0.07$ & 7 & $-9.7 \pm 0.8$$^{\ddagger}$ \\
Canes Venatici I & 211 & 169 & 80.3 & $-0.037 \pm 0.012$ & $-0.101 \pm 0.012$ & $-0.36$ & $-0.043 \pm 0.013$ & $-0.097 \pm 0.012$ & $-0.34$ & 85 & $30.8 \pm 0.9$ \\
Canes Venatici II & 160 & 16 & 13.6 & $-0.135 \pm 0.043$ & $-0.273 \pm 0.035$ & $-0.20$ & $-0.141 \pm 0.044$ & $-0.267 \pm 0.035$ & $-0.20$ & 14 & $-131.5 \pm 1.1$ \\
Carina & 106 & 2294 & 238.4 & $+0.529 \pm 0.002$ & $+0.122 \pm 0.002$ & $+0.06$ & $+0.527 \pm 0.003$ & $+0.127 \pm 0.003$ & $+0.03$ & 1137 & $224.3 \pm 0.2$ \\
Carina II & 37 & 45 & 15.7 & $+1.886 \pm 0.007$ & $+0.142 \pm 0.008$ & $-0.34$ & $+1.885 \pm 0.007$ & $+0.148 \pm 0.008$ & $-0.30$ & 18 & $477.6 \pm 1.3$$^{\ddagger}$ \\
Carina III\smash{$^\S$} & 28 & 10 & 8.5 & $+3.095 \pm 0.013$ & $+1.371 \pm 0.022$ & $+0.09$ & $+3.094 \pm 0.013$ & $+1.377 \pm 0.023$ & $+0.08$ & 5 & $281.5 \pm 3.5$$^{\ddagger}$ \\
Centaurus I & 118 & 30 & 16.0 & $-0.164 \pm 0.018$ & $-0.316 \pm 0.020$ & $-0.07$ & $-0.168 \pm 0.018$ & $-0.314 \pm 0.020$ & $-0.07$ & 26 & $47.1 \pm 1.0$ \\
Cetus II & 30 & 7 & 4.6 & $+2.960 \pm 0.021$ & $+0.449 \pm 0.052$ & $-0.16$ & $+2.963 \pm 0.021$ & $+0.452 \pm 0.053$ & $-0.16$ & -- & -- \\
Columba I & 183 & 8 & 7.7 & $+0.069 \pm 0.027$ & $-0.435 \pm 0.035$ & $+0.16$ & $+0.069 \pm 0.027$ & $-0.429 \pm 0.035$ & $+0.16$ & 7 & $147.7 \pm 1.6$ \\
Coma Berenices\tablefootmark{c} & 42 & 43 & 22.0 & $+0.400 \pm 0.010$ & $-1.687 \pm 0.008$ & $-0.19$ & $+0.395 \pm 0.010$ & $-1.682 \pm 0.008$ & $-0.18$ & 26 & $94.3 \pm 1.0$ \\
Crater II & 117 & 446 & 50.8 & $-0.058 \pm 0.007$ & $-0.119 \pm 0.005$ & $-0.25$ & $-0.064 \pm 0.007$ & $-0.117 \pm 0.006$ & $-0.23$ & 74 & $88.8 \pm 0.3$ \\
DELVE 2 & 71 & 9 & 6.5 & $+0.868 \pm 0.047$ & $-1.008 \pm 0.039$ & $+0.10$ & $+0.871 \pm 0.047$ & $-1.006 \pm 0.039$ & $+0.10$ & 6 & $129.8 \pm 0.9$$^{\ddagger}$ \\
Draco & 82 & 1771 & 372.9 & $+0.038 \pm 0.002$ & $-0.181 \pm 0.002$ & $+0.04$ & $+0.038 \pm 0.003$ & $-0.174 \pm 0.003$ & $+0.02$ & 1093 & $-292.0 \pm 0.3$ \\
Draco II\tablefootmark{c} & 22 & 37 & 21.2 & $+0.968 \pm 0.032$ & $+0.947 \pm 0.030$ & $-0.07$ & $+0.966 \pm 0.032$ & $+0.953 \pm 0.030$ & $-0.07$ & 19 & $-342.4 \pm 0.8$ \\
Draco III\tablefootmark{b} & 130 & 21 & 8.2 & $-0.046 \pm 0.022$ & $+0.282 \pm 0.022$ & $-0.03$ & $-0.048 \pm 0.022$ & $+0.286 \pm 0.023$ & $-0.03$ & -- & -- \\
Eridanus II & 370 & 25 & 17.7 & $+0.168 \pm 0.034$ & $+0.010 \pm 0.038$ & $-0.05$ & $+0.169 \pm 0.035$ & $+0.016 \pm 0.038$ & $-0.05$ & 15 & $75.6 \pm 1.2$$^{\ddagger}$ \\
Eridanus IV & 70 & 40 & 11.9 & $+0.330 \pm 0.023$ & $-0.051 \pm 0.019$ & $+0.59$ & $+0.331 \pm 0.023$ & $-0.048 \pm 0.020$ & $+0.58$ & 26 & $-32.1 \pm 1.4$ \\
Fornax & 143 & 28521 & 5780.2 & $+0.381 \pm 0.001$ & $-0.375 \pm 0.001$ & $-0.14$ & $+0.385 \pm 0.002$ & $-0.370 \pm 0.002$ & $-0.01$ & 3359 & $54.4 \pm 0.2$ \\
Grus I & 126 & 17 & 13.0 & $+0.082 \pm 0.018$ & $-0.339 \pm 0.033$ & $+0.06$ & $+0.089 \pm 0.018$ & $-0.337 \pm 0.033$ & $+0.06$ & 5 & $-141.2 \pm 1.6$ \\
Grus II\tablefootmark{b}\smash{$^\S$}$^\ast$ & 55 & 33 & 5.7 & $+0.393 \pm 0.014$ & $-1.552 \pm 0.014$ & $+0.00$ & $+0.397 \pm 0.014$ & $-1.553 \pm 0.014$ & $+0.00$ & 22 & $-109.9 \pm 0.4$$^{\ddagger}$ \\
Hercules & 131 & 46 & 24.0 & $-0.046 \pm 0.017$ & $-0.328 \pm 0.015$ & $-0.20$ & $-0.048 \pm 0.017$ & $-0.323 \pm 0.015$ & $-0.19$ & 34 & $46.2 \pm 1.0$ \\
Horologium I & 79 & 17 & 13.5 & $+0.858 \pm 0.014$ & $-0.636 \pm 0.014$ & $+0.07$ & $+0.864 \pm 0.014$ & $-0.633 \pm 0.014$ & $+0.07$ & 5 & $112.5 \pm 2.4$ \\
Hydra II & 151 & 16 & 10.4 & $-0.254 \pm 0.043$ & $-0.005 \pm 0.041$ & $-0.14$ & $-0.259 \pm 0.043$ & $-0.003 \pm 0.041$ & $-0.14$ & 6 & $304.7 \pm 1.0$ \\
Hydrus I & 28 & 126 & 33.5 & $+3.787 \pm 0.007$ & $-1.505 \pm 0.008$ & $-0.04$ & $+3.791 \pm 0.007$ & $-1.501 \pm 0.008$ & $-0.03$ & 22 & $80.5 \pm 0.8$ \\
IC 10\smash{$^\S$} & 769 & 173 & 45.0 & $-0.020 \pm 0.008$ & $+0.031 \pm 0.008$ & $-0.20$ & $-0.015 \pm 0.008$ & $+0.032 \pm 0.008$ & $-0.17$ & 4 & $-318 \pm 12$$^{\ddagger}$ \\
\quad screened &  & 77 & 27.0 & $-0.007 \pm 0.012$ & $+0.001 \pm 0.012$ & $-0.20$ & $-0.002 \pm 0.012$ & $+0.002 \pm 0.013$ & $-0.19$ &  &  \\
IC 1613 & 731 & 969 & 531.0 & $+0.036 \pm 0.006$ & $-0.035 \pm 0.005$ & $+0.24$ & $+0.039 \pm 0.007$ & $-0.032 \pm 0.006$ & $+0.19$ & 3 & $-249 \pm 12$$^{\ddagger}$ \\
Leo I & 258 & 1893 & 978.1 & $-0.051 \pm 0.005$ & $-0.170 \pm 0.004$ & $-0.09$ & $-0.055 \pm 0.006$ & $-0.170 \pm 0.005$ & $-0.06$ & 826 & $284.8 \pm 0.3$ \\
Leo II & 209 & 498 & 327.1 & $-0.092 \pm 0.009$ & $-0.140 \pm 0.006$ & $-0.11$ & $-0.097 \pm 0.009$ & $-0.137 \pm 0.007$ & $-0.09$ & 294 & $79.4 \pm 0.5$ \\
Leo IV & 151 & 10 & 9.0 & $-0.028 \pm 0.052$ & $-0.147 \pm 0.040$ & $-0.43$ & $-0.032 \pm 0.052$ & $-0.145 \pm 0.040$ & $-0.43$ & 10 & $130.0 \pm 1.0$ \\
Leo V & 169 & 8 & 6.6 & $-0.047 \pm 0.079$ & $-0.284 \pm 0.052$ & $-0.42$ & $-0.052 \pm 0.079$ & $-0.281 \pm 0.052$ & $-0.42$ & 8 & $172.6 \pm 1.1$ \\
Leo VI\smash{$^\S$} & 111 & 6 & 5.2 & $-0.003 \pm 0.045$ & $-0.297 \pm 0.035$ & $-0.14$ & $-0.008 \pm 0.045$ & $-0.293 \pm 0.036$ & $-0.14$ & 5 & $169.7 \pm 1.7$ \\
Leo A\smash{$^\S$} & 798 & 79 & 72.4 & $-0.047 \pm 0.035$ & $-0.090 \pm 0.025$ & $+0.00$ & $-0.052 \pm 0.035$ & $-0.091 \pm 0.025$ & $+0.00$ & -- & -- \\
\quad screened &  & 41 & 38.8 & $-0.089 \pm 0.037$ & $-0.118 \pm 0.026$ & $+0.00$ & $-0.094 \pm 0.037$ & $-0.118 \pm 0.027$ & $+0.00$ &  &  \\
Leo T & 413 & 11 & 8.4 & $+0.163 \pm 0.122$ & $-0.313 \pm 0.096$ & $-0.09$ & $+0.159 \pm 0.122$ & $-0.311 \pm 0.096$ & $-0.09$ & 10 & $38.2 \pm 2.3$ \\
LGS 3\smash{$^\S$} & 605 & 6 & 6.6 & $+0.016 \pm 0.092$ & $+0.020 \pm 0.076$ & $-0.05$ & $+0.021 \pm 0.092$ & $+0.021 \pm 0.076$ & $-0.05$ & -- & -- \\
NGC 147\smash{$^\S$} & 734 & 5 & 4.3 & $+0.053 \pm 0.065$ & $+0.024 \pm 0.059$ & $-0.26$ & $+0.056 \pm 0.065$ & $+0.027 \pm 0.059$ & $-0.26$ & -- & -- \\
NGC 185 & 649 & 67 & 26.9 & $-0.009 \pm 0.034$ & $-0.003 \pm 0.031$ & $-0.27$ & $-0.006 \pm 0.034$ & $-0.000 \pm 0.031$ & $-0.27$ & -- & -- \\
NGC 6822 & 570 & 3725 & 445.3 & $-0.042 \pm 0.003$ & $-0.081 \pm 0.002$ & $+0.24$ & $-0.039 \pm 0.004$ & $-0.078 \pm 0.004$ & $+0.11$ & 78 & $-56.2 \pm 2.9$$^{\ddagger}$ \\
Pegasus IV & 90 & 21 & 11.5 & $+0.344 \pm 0.019$ & $-0.388 \pm 0.036$ & $+0.04$ & $+0.347 \pm 0.019$ & $-0.384 \pm 0.036$ & $+0.04$ & 17 & $-273.1 \pm 1.0$ \\
Phoenix & 409 & 275 & 224.6 & $+0.120 \pm 0.011$ & $-0.109 \pm 0.012$ & $-0.09$ & $+0.124 \pm 0.012$ & $-0.106 \pm 0.012$ & $-0.09$ & 75 & $-20.8 \pm 1.5$$^{\ddagger}$ \\
Phoenix II & 83 & 12 & 8.8 & $+0.521 \pm 0.019$ & $-1.223 \pm 0.022$ & $-0.14$ & $+0.526 \pm 0.019$ & $-1.220 \pm 0.022$ & $-0.13$ & 6 & $24.5 \pm 5.5$ \\
Pictor I & 115 & 9 & 8.2 & $+0.178 \pm 0.032$ & $+0.046 \pm 0.036$ & $-0.03$ & $+0.181 \pm 0.032$ & $+0.051 \pm 0.036$ & $-0.03$ & -- & -- \\
Reticulum II\tablefootmark{a} & 32 & 76 & 25.5 & $+2.342 \pm 0.009$ & $-1.373 \pm 0.009$ & $+0.03$ & $+2.345 \pm 0.009$ & $-1.367 \pm 0.009$ & $+0.03$ & 24 & $64.6 \pm 0.9$ \\
Sagittarius II & 64 & 75 & 35.6 & $-0.765 \pm 0.018$ & $-0.886 \pm 0.007$ & $+0.14$ & $-0.762 \pm 0.018$ & $-0.884 \pm 0.008$ & $+0.13$ & 19 & $-176.1 \pm 0.8$ \\
Sculptor & 84 & 7156 & 1977.6 & $+0.106 \pm 0.001$ & $-0.154 \pm 0.001$ & $+0.13$ & $+0.110 \pm 0.003$ & $-0.152 \pm 0.002$ & $+0.03$ & 2284 & $111.1 \pm 0.2$ \\
Segue 1 & 23 & 25 & 10.6 & $-2.081 \pm 0.017$ & $-3.416 \pm 0.019$ & $-0.05$ & $-2.085 \pm 0.017$ & $-3.416 \pm 0.019$ & $-0.05$ & 21 & $202.8 \pm 0.9$ \\
Segue 2 & 36 & 22 & 14.0 & $+1.506 \pm 0.018$ & $-0.256 \pm 0.019$ & $+0.29$ & $+1.509 \pm 0.018$ & $-0.255 \pm 0.019$ & $+0.28$ & 19 & $-41.0 \pm 0.7$ \\
Sextans & 86 & 1804 & 203.4 & $-0.377 \pm 0.004$ & $+0.035 \pm 0.003$ & $-0.16$ & $-0.381 \pm 0.004$ & $+0.038 \pm 0.004$ & $-0.12$ & 785 & $224.5 \pm 0.3$ \\
Triangulum II & 28 & 13 & 7.0 & $+0.755 \pm 0.040$ & $+0.135 \pm 0.023$ & $-0.25$ & $+0.759 \pm 0.040$ & $+0.136 \pm 0.023$ & $-0.25$ & 9 & $-383.4 \pm 1.2$ \\
Tucana II & 56 & 39 & 9.2 & $+0.874 \pm 0.009$ & $-1.213 \pm 0.012$ & $-0.31$ & $+0.880 \pm 0.010$ & $-1.211 \pm 0.012$ & $-0.30$ & 10 & $-121.4 \pm 1.3$ \\
Tucana III & 23 & 37 & 13.4 & $-0.099 \pm 0.010$ & $-1.652 \pm 0.015$ & $+0.22$ & $-0.094 \pm 0.010$ & $-1.652 \pm 0.016$ & $+0.21$ & 19 & $-102.1 \pm 0.3$$^{\ddagger}$ \\
Tucana IV & 47 & 14 & 4.5 & $+0.534 \pm 0.020$ & $-1.673 \pm 0.023$ & $+0.15$ & $+0.539 \pm 0.020$ & $-1.672 \pm 0.023$ & $+0.15$ & 11 & $15.6 \pm 1.1$$^{\ddagger}$ \\
Ursa Major I & 97 & 53 & 28.2 & $-0.419 \pm 0.013$ & $-0.644 \pm 0.014$ & $-0.12$ & $-0.422 \pm 0.013$ & $-0.643 \pm 0.014$ & $-0.12$ & 29 & $-58.3 \pm 1.2$ \\
Ursa Major II & 35 & 62 & 29.8 & $+1.735 \pm 0.010$ & $-1.909 \pm 0.009$ & $+0.17$ & $+1.730 \pm 0.010$ & $-1.911 \pm 0.009$ & $+0.16$ & 34 & $-117.4 \pm 1.3$ \\
Ursa Major III & 10 & 13 & 9.9 & $-0.744 \pm 0.049$ & $+1.176 \pm 0.036$ & $+0.23$ & $-0.748 \pm 0.050$ & $+1.177 \pm 0.036$ & $+0.23$ & 11 & $88.7 \pm 1.3$ \\
Ursa Minor & 70 & 2217 & 367.2 & $-0.118 \pm 0.002$ & $+0.054 \pm 0.002$ & $+0.04$ & $-0.121 \pm 0.003$ & $+0.059 \pm 0.003$ & $+0.02$ & 968 & $-245.9 \pm 0.3$ \\
Willman 1 & 38 & 14 & 12.1 & $+0.308 \pm 0.017$ & $-1.010 \pm 0.029$ & $-0.21$ & $+0.306 \pm 0.017$ & $-1.008 \pm 0.029$ & $-0.20$ & 14 & $-12.2 \pm 1.3$ \\
\bottomrule
\end{tabular}
\tablefoot{$D$: distance from the Local Volume Database \citep{Pace2024}. $N$: member stars with $P \geq 0.9$ (0.95 in the runs tailored to Antlia~II, Bo\"otes~III, and Grus~II). $S$: detection significance. Uncorrected: systemic PM of the member stars with its statistical uncertainty. Corrected with the quasars: the same after subtracting the offset of the reference frame (Sect.~\ref{sec:systematics}), with the total uncertainty. $\rho$: correlation coefficient between $\mu_{\alpha*}$ and $\mu_\delta$, in the statistical and in the total covariance. $\ast$: expected contamination between 10\% and 20\%. \S: sensitive to the rejection of flagged or anomalous-$C^*$ sources (Appendix~\ref{app:tables}); the rows ``screened'' list the values with both rejections. $N_v$ and $\vlos$: number of member stars with a $\vlos$ in the spectroscopic catalogs (Table~\ref{tab:vcatalogs}) and their systemic $\vlos$, on the zero point of \citet{Walker2023} except those marked with $\ddagger$ (see text).
\tablefoottext{a}{Run of the first tier; the unmarked runs are of the third tier.}
\tablefoottext{b}{Run tailored to the galaxy.}
\tablefoottext{c}{Run without one (Coma~Berenices) or two (Draco~II) stars, excluded by hand (Appendix~\ref{app:tables}).}}
\end{table*}

\begin{table}
\caption{Spectroscopic catalogs used for the systemic $\vlos$ of Table~\ref{tab:lg}, and their zero points.}
\label{tab:vcatalogs}
\centering
\footnotesize
\setlength{\tabcolsep}{3.5pt}
\begin{tabular}{l r r c r l}
\toprule
Catalog & $N_{\rm gal}$ & $N_{\rm m}$ & Tied to & $N_{\rm c}$ & $\delta$ \\
 & & & & & [km\,s$^{-1}$] \\
\midrule
\citet{Walker2023} & 25 & 4638 & -- & -- & $0$ (reference) \\
\citet{Geha2026} & 32 & 4253 & W23 & 1214 & $-0.15 \pm 0.12$ \\
\citet{Pace2021} & 1 & 2726 & W23 & 727 & $+0.57 \pm 0.05$ \\
\citet{Walker2009a} & 3 & 2580 & W23 & 1096 & $-0.47 \pm 0.62$ \\
\citet{Tolstoy2023} & 1 & 1582 & W23 & 619 & $+0.23 \pm 0.14$ \\
\citet{Pace2020} & 1 & 722 & W23 & 283 & $+1.32 \pm 0.25$ \\
\citet{Tolstoy2025} & 1 & 318 & W23 & 192 & $+2.02 \pm 0.38$ \\
\citet{Heiger2024} & 2 & 50 & G26 & 14 & $-1.18 \pm 0.52$ \\
\citet{Koposov2015} & 2 & 23 & W23 & 14 & $+0.38 \pm 0.62$ \\
\citet{Sandford2026}\tablefootmark{a} & 1 & 23 & W23 & 49 & $-0.27 \pm 0.11$ \\
\citet{Kacharov2017} & 1 & 75 & -- & -- & not tied \\
\citet{Thompson2016} & 1 & 62 & -- & -- & not tied \\
\citet{Simon2020} & 2 & 33 & -- & -- & not tied \\
\citet{Li2018} & 2 & 23 & -- & -- & not tied \\
\citet{Simon2017} & 1 & 19 & -- & -- & not tied \\
\citet{Li2017} & 1 & 15 & -- & -- & not tied \\
\citet{deWit2025} & 3 & 15 & -- & -- & not tied \\
\citet{Cerny2026b} & 2 & 13 & -- & -- & not tied \\
\citet{Fritz2019} & 2 & 10 & -- & 5 & not tied \\
\citet{Kirby2014} & 2 & 9 & -- & -- & not tied \\
\bottomrule
\end{tabular}
\tablefoot{$N_{\rm gal}$: galaxies of Table~\ref{tab:lg} with member stars in the catalog. $N_{\rm m}$: member stars with $\vlos$ in the catalog. Tied to: catalog with which the zero point was measured (W23: \citealt{Walker2023}; G26: \citealt{Geha2026}). $N_{\rm c}$: stars in common with that catalog. $\delta$: zero point with respect to W23 ($v_{{\rm los},s} = v_{\rm los,W23} + \delta$). For the catalogs tied to G26, it includes the zero point of G26.
\tablefoottext{a}{Only the stars of Bo\"otes~I that are not in W23 or G26, since its $\vlos$ include those of W23.}}
\end{table}

\section{Standardization of the spectroscopic catalogs and global fits}\label{app:zeropoints}

This appendix describes the procedure that brings the spectroscopic catalogs to a common $\vlos$ zero point and error scale (Sect.~\ref{sec:zeropoints}). The version of \citet{Walker2023} filtered as in \citet{Pascale2026} excludes photometric variables, RR~Lyrae stars, nonstellar sources, carbon stars, stars with variable $\vlos$, and poor template fits. It keeps the measurements with errors below $5\kms$ and nearly symmetric posteriors, and combines the repeated ones. For \citet{Walker2009a}, we adopted the weighted mean of the repeated measurements of each star. We did not use the Draco sample of \citet{Walker2015}, since \citet{Walker2023} rereduced the same Hectochelle spectra and the stars missing in its filtered version were removed by the quality cuts. Likewise, we did not use the Fornax sample of \citet{Walker2009a}, whose MMFS measurements are included in the compilation of \citet{Pace2021}. The procedure has four steps, the first three applied to each galaxy independently.

\begin{itemize}
\item Error scales. For each pair of independent catalogs, we modeled the $\vlos$ differences of the stars in common, $\Delta\vlos = v_{{\rm los},A} - v_{{\rm los},B}$, as a mixture of two Gaussians. With probability $1 - \eta$, they follow a Gaussian of free mean and variance $k_A^2 e_A^2 + k_B^2 e_B^2$, where $k_s \geq 1$ is the error scale of catalog $s$, shared by all its pairs. With probability $\eta$, they follow the same Gaussian broadened by $10\kms$ in quadrature, which accounts for binaries and blends. We fitted the scales, the means, and one outlier fraction per galaxy by maximum likelihood. With only two catalogs, we fitted a single common scale, since one pair only constrains the combination of both.
\item Zero points. With the scaled errors, the mean difference of each pair, $\mu_{AB} \pm s_{AB}$, provides the zero point $\delta_s$ of each catalog with respect to \citet{Walker2023}, the only catalog that covers the eight galaxies. We obtained them from a least-squares fit over all the pairs.
\item Final $\vlos$. For each star, we adopted the measurement with the smallest scaled error, $k_s e$, corrected by $\delta_s$.
\item Stars with variable $\vlos$. We did not use the $\vlos$ of a star when two of its measurements from mutually independent catalogs differ by more than $\nDiscordantNSigma\sigma$, where $\sigma$ is the quadratic sum of their scaled errors. The stars measured only once cannot be tested in this way. However, the stars in common also provide the excess variance of a single $\vlos$ over its scaled error, which we call jitter. Let $v_{{\rm los},A}$ and $v_{{\rm los},B}$ be the two best independent measurements of a star, corrected by the zero points, and $e_A$ and $e_B$ their scaled errors. Any change of the $\vlos$ between both, such as the orbital motion of a binary, increases the variance of their difference. If both measurements are equally affected, the jitter is
\begin{equation}
j^2 = \frac{1}{2}\left\langle (v_{{\rm los},A} - v_{{\rm los},B})^2 - e_A^2 - e_B^2 \right\rangle ,
\label{eq:jitter}
\end{equation}
where the average runs over all the stars of the eight galaxies with two independent measurements, including the discordant ones. We excluded the stars with any of the two $\vlos$ beyond five dispersions from the systemic $\vlos$, which the field term of the likelihood treats as contaminants (Sect.~\ref{sec:likelihood}).
\end{itemize}

A star measured in $m$ catalogs has $m - 1$ independent differences, and its $m(m-1)/2$ pairs are weighted accordingly. Two pairs of catalogs are not independent. \citet{Walker2023} and \citet{Pace2021} share part of their M2FS spectra of Fornax, and the DEIMOS spectra of Ursa~Minor of \citet{Pace2020} are among those reduced again by \citet{Geha2026}. We used these pairs in the second step but not in the first one.

Table~\ref{tab:zeropoints} lists the results. The zero points are smaller than $1\kms$ in most cases, with uncertainties of \nDzErrRange$\kms$. The largest ones are those of \citet{Tolstoy2025} in Sextans, of \citet{Pace2020} in Ursa~Minor, and of \citet{Walker2009a} in Carina. That of \citet{Walker2009a} is not the same in the three galaxies in which we used it, which shows that the zero points must be derived galaxy by galaxy. The listed errors of \citet{Walker2023}, \citet{Walker2009a}, and \citet{Geha2026} are the closest to the observed scatter ($k = {}$\nKRangeWG{} over the sample), with the differences likely caused by binaries. The errors of the FLAMES samples, as small as $0.1\kms$ for spectra with high signal-to-noise ratio, need to be scaled by $k = \nSclKTolstoy$ in Sculptor and $\nSexKTolstoy$ in Sextans. After the standardization, the normalized $\vlos$ differences have $\chi^2_\nu$ close to one in most of the pairs. In Fornax they are lower, as expected for \citet{Walker2023} and \citet{Pace2021}, which share part of their spectra. We kept the listed errors in this galaxy, since $k_s \geq 1$. The distributions of these differences are available in the repository. We did not propagate the uncertainties of the zero points to the fits. Leaving a residual zero point free for each catalog, with a Gaussian prior of the width of its uncertainty, changes the global $\siglos$ by \nFreeOffsetsBiasMax\% at most. In Ursa~Major~II, whose two catalogs share only \nUMaIINCommon{} stars, we used the listed errors and zero points (they differ by $\nUMaIICatOffset\kms$).

Depending on the galaxy, \nNDiscordantRange{} stars show discordant $\vlos$. The jitter of Eq.~(\ref{eq:jitter}) was derived from \nJitterN{} stars. The values of the individual galaxies are compatible with it ($\chi^2 = \nJitterChiSq$ for seven degrees of freedom), and thus we adopted the same jitter for the eight of them. We tested it with a second estimator that does not depend on the errors of the second measurement. The covariance of the two measurements across stars, $\langle (v_{{\rm los},A} - v_{\rm los,sys})(v_{{\rm los},B} - v_{\rm los,sys}) \rangle$, where $v_{\rm los,sys}$ is the systemic $\vlos$, is the intrinsic variance of the $\vlos$ alone, since nothing that changes between both measurements affects it. The variance of the best measurement, after subtracting its errors, exceeds this covariance by $\nJitterCov\,{\rm km^2\,s^{-2}}$, in good agreement with $j^2$. For the stars with compatible measurements, the excess is $\nJitterCovVetted\,{\rm km^2\,s^{-2}}$, and thus they require no jitter. Table~\ref{tab:systemic} lists the results of the global fits (Sect.~\ref{sec:systemic}).

\begin{table}
\caption{Zero points and error scales of the spectroscopic catalogs from their common members.}
\label{tab:zeropoints}
\centering
\footnotesize
\setlength{\tabcolsep}{3.5pt}
\begin{tabular}{l r r r l l l}
\toprule
Catalog & $N_{\rm m}$ & $N_{\rm kept}$ & $N_{\rm ref}$ & $k_s$ & $\delta_s$ & $\chi^2_\nu$ \\
 & & & & & [km\,s$^{-1}$] & \\
\midrule
\rlap{Carina} & & & & & & \\
\quad W23 & 766 & 733 & -- & $1.12 \pm 0.07$ & 0 (ref.) & -- \\
\quad W09 & 632 & 362 & 274 & $1.12 \pm 0.07$ & $-0.98 \pm 0.16$ & 1.15 / 1.00 \\
\rlap{Draco} & & & & & & \\
\quad W23 & 440 & 354 & -- & $1.05 \pm 0.08$ & 0 (ref.) & -- \\
\quad G26 & 878 & 582 & 218 & $1.05 \pm 0.08$ & $-0.39 \pm 0.12$ & 1.06 / 1.00 \\
\rlap{Fornax} & & & & & & \\
\quad W23 & 752 & 706 & -- & $1.00 \pm 0.51$ & 0 (ref.) & -- \\
\quad P21 & 2452 & 1863 & 567 & $1.00 \pm 0.19$ & $0.40 \pm 0.05$ & 0.25 / 0.25 \\
\quad G26 & 593 & 516 & 22 & $1.00 \pm 0.16$ & $-0.45 \pm 0.17$ & 0.30 / 0.30 \\
\rlap{Leo I} & & & & & & \\
\quad W23 & 310 & 225 & -- & $1.46 \pm 0.09$ & 0 (ref.) & -- \\
\quad G26 & 717 & 597 & 186 & $1.46 \pm 0.09$ & $0.75 \pm 0.19$ & 1.76 / 0.99 \\
\rlap{Leo II} & & & & & & \\
\quad W23 & 181 & 141 & -- & $1.12 \pm 0.11$ & 0 (ref.) & -- \\
\quad G26 & 233 & 150 & 110 & $1.12 \pm 0.11$ & $-0.07 \pm 0.21$ & 1.14 / 1.00 \\
\rlap{Sculptor} & & & & & & \\
\quad W23 & 912 & 437 & -- & $1.54 \pm 0.09$ & 0 (ref.) & -- \\
\quad T23 & 1582 & 1016 & 619 & $2.39 \pm 0.12$ & $0.33 \pm 0.07$ & 1.93 / 0.98 \\
\quad W09 & 1211 & 676 & 405 & $1.15 \pm 0.06$ & $0.62 \pm 0.09$ & 1.52 / 1.06 \\
\quad G26 & 388 & 127 & 113 & $1.23 \pm 0.09$ & $-0.38 \pm 0.13$ & 1.39 / 0.93 \\
\rlap{Sextans} & & & & & & \\
\quad W23 & 482 & 316 & -- & $1.80 \pm 0.22$ & 0 (ref.) & -- \\
\quad W09 & 389 & 239 & 188 & $1.00 \pm 0.13$ & $-0.60 \pm 0.14$ & 0.99 / 0.78 \\
\quad T25 & 318 & 136 & 195 & $2.41 \pm 0.27$ & $1.70 \pm 0.12$ & 2.05 / 1.10 \\
\quad G26 & 172 & 63 & 76 & $1.56 \pm 0.19$ & $-0.85 \pm 0.28$ & 1.27 / 0.98 \\
\rlap{Ursa Minor} & & & & & & \\
\quad W23 & 496 & 440 & -- & $1.00 \pm 0.22$ & 0 (ref.) & -- \\
\quad P20 & 665 & 198 & 227 & $1.00 \pm 0.10$ & $1.24 \pm 0.16$ & 0.83 / 0.83 \\
\quad G26 & 590 & 274 & 194 & $1.15 \pm 0.17$ & $0.24 \pm 0.14$ & 1.13 / 1.01 \\
\bottomrule
\end{tabular}
\tablefoot{$N_{\rm m}$: members measured in the catalog; $N_{\rm kept}$: members whose $\vlos$ is taken from it; $N_{\rm ref}$: members in common with the reference catalog (W23); $k_s$: error scale (a single common scale for the galaxies with two catalogs); $\delta_s$: zero point with respect to W23 ($v_{{\rm los},s} = v_{\rm los,W23} + \delta_s$); $\chi^2_\nu$: reduced $\chi^2$ of the differences with W23, with the listed / with the scaled errors (narrow component of the mixture). The catalogs are labeled by first author and year (e.g., W23: \citealt{Walker2023}).}
\end{table}

\begin{table*}
\caption{Systemic $\vlos$, nuisance parameters, rotation, and $\vlos$ gradient of the global fit.}
\label{tab:systemic}
\centering
\footnotesize
\setlength{\tabcolsep}{5pt}
\begin{tabular}{l r r r r r r}
\toprule
Galaxy & $v_{\rm los,sys}$ & $f$ & $\epsilon$ & $v_{\rm rot}$ & $k_{\rm E}$ & $k_{\rm N}$ \\
 & [km\,s$^{-1}$] & & & [km\,s$^{-1}$] & [km\,s$^{-1}$\,deg$^{-1}$] & [km\,s$^{-1}$\,deg$^{-1}$] \\
\midrule
Carina & $224.2 \pm 0.2$ & $0.951 \pm 0.055$ & $0.000 \pm 0.002$ & $-0.6 \pm 0.7$ & $-2.5 \pm 1.4$ & $5.0 \pm 1.8$ \\
Draco & $-291.6 \pm 0.3$ & $0.989 \pm 0.026$ & $0.005 \pm 0.005$ & $-1.2 \pm 0.6$ & $-7.7 \pm 2.1$ & $2.6 \pm 3.2$ \\
Fornax & $54.6 \pm 0.2$ & $1.020 \pm 0.011$ & $0.000 \pm 0.000$ & $-1.3 \pm 0.4$ & $0.0 \pm 1.0$ & $1.6 \pm 0.9$ \\
Leo I & $284.7 \pm 0.3$ & $0.954 \pm 0.014$ & $0.005 \pm 0.004$ & $-1.5 \pm 3.7$ & $2.1 \pm 4.8$ & $1.7 \pm 7.8$ \\
Leo II & $79.4 \pm 0.5$ & $0.965 \pm 0.021$ & $0.005 \pm 0.005$ & $10.4 \pm 5.2$ & $15.3 \pm 10.7$ & $10.8 \pm 11.4$ \\
Sculptor & $111.0 \pm 0.2$ & $0.987 \pm 0.015$ & $0.000 \pm 0.001$ & $-0.8 \pm 0.3$ & $-2.8 \pm 0.8$ & $-3.9 \pm 1.3$ \\
Sextans & $224.4 \pm 0.3$ & $1.000 \pm 0.050$ & $0.000 \pm 0.001$ & $-1.3 \pm 0.9$ & $3.4 \pm 1.0$ & $1.8 \pm 1.0$ \\
Ursa Minor & $-246.0 \pm 0.3$ & $1.022 \pm 0.020$ & $0.000 \pm 0.001$ & $0.1 \pm 0.4$ & $3.0 \pm 1.3$ & $-4.9 \pm 1.5$ \\
\bottomrule
\end{tabular}
\tablefoot{Statistical errors only, except for $v_{\rm rot}$, whose uncertainty includes the spatially correlated errors of the PMs (Sect.~\ref{sec:pmsys}). $f$: scale of the listed \Gaia{} PM errors; $\epsilon$: fraction of members with errors three times larger; $v_{\rm rot}$: velocity at $\Rh$ of a rigid rotation in the plane of the sky (positive counterclockwise); $k_{\rm E}$, $k_{\rm N}$: gradient of the mean $\vlos$ toward the east and toward the north. Unlike in Table~\ref{tab:lg}, the pulsating stars are not used.}
\end{table*}

\section{Calibration of the DR4 astrometry and robustness of the PM dispersions}\label{app:robustness}

This appendix describes the calibration of the errors and of the systematic errors of the DR4 astrometry (Sect.~\ref{sec:systematics}), and the treatment of the spatially correlated errors of the PMs inside each galaxy (Sect.~\ref{sec:pmsys}). It also quantifies the impact on the PM dispersions of the ingredients of the error model that cannot be verified star by star. The tests were made on the global fits of the galaxies with measured PM dispersions (\nPmMeasuredNames), and are listed in Table~\ref{tab:robustness}.

\subsection{Errors and systematic errors of the quasars}\label{app:calibration}

\begin{figure*}
\centering
\includegraphics[width=0.80\textwidth]{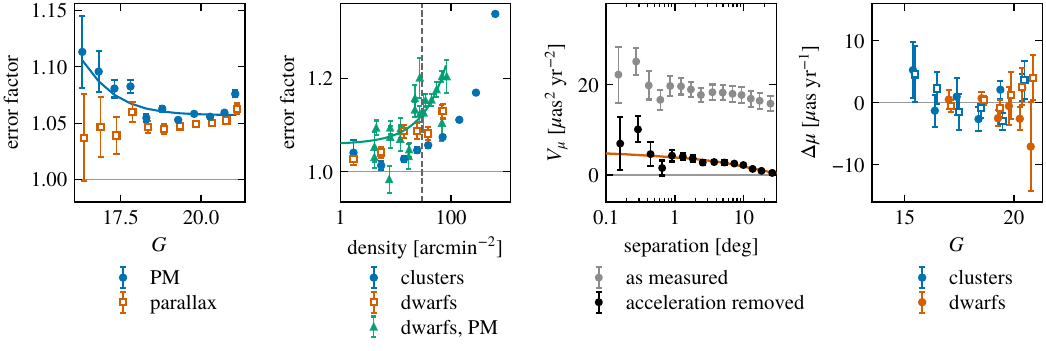}
\caption{Calibration of the DR4 astrometry. From left to right: the factor by which the listed errors of the PMs (blue circles) and of the parallaxes (orange squares) of the quasars are underestimated, against magnitude, with the model with a factor and a floor fitted to the PMs (blue line); the factor of the parallax errors of the members of the globular clusters (blue circles) and the dSphs (orange squares) against the local density of sources, with the adopted limit for crowded regions (dashed line), and that of the PM errors of the members of the dSphs (green triangles) with the fit of Eq.~(\ref{eq:kcrowd}) (green line); the covariance of the PMs of the quasars against their separation, as measured (gray) and after removing the pattern of the solar acceleration (black), with the fit of Eq.~(\ref{eq:vqso}) (orange line); and the mean PM of the members in bins of magnitude, with respect to that of the reference stars of the same system, for the globular clusters (blue) and the dSphs (orange), in right ascension (filled) and declination (open).}
\label{fig:calibration}
\end{figure*}

We calibrated the astrometry of DR4 with the quasars of Gaia-CRF4 \citep{Klioner2026}, selected with the quality criteria of Sect.~\ref{sec:systematics}. The results are summarized in Table~\ref{tab:calibration} and Fig.~\ref{fig:calibration}.

All the samples of this appendix exclude the crowded regions, except those of the crowding term (Sect.~\ref{app:errormodel}). We defined the local density of a source as the number of sources of the main catalog of DR4 within $1\arcmin$ of it, divided by the corresponding area. The second panel of Fig.~\ref{fig:calibration} shows the factor by which the parallax errors of the member stars of \nCalNClusters{} globular clusters and of the eight dSphs are underestimated, as a function of this density. Since the members of a system share the same parallax, this factor is the robust dispersion of their parallaxes in units of their errors. In the clusters it is \nCalCrowdLow{} below \nCalDensMax{} sources per square arcminute, \nCalCrowdMid{} between 100 and 200, and \nCalCrowdHigh{} above 400. We therefore kept only the sources below \nCalDensMax{} sources per square arcminute.

We first fitted the pattern produced by the acceleration of the Solar System, together with a rigid rotation, and removed both from the PMs. We obtain an amplitude of $\nCalGlide\,\mu$as\,yr$^{-1}$ for the former \citep[$5.83 \pm 0.14\,\mu$as\,yr$^{-1}$ in][]{Klioner2026}, and a rotation compatible with zero. For each quasar, we then computed the square of its PM in units of its listed covariance. With correct errors, this quantity would follow a $\chi^2$ distribution with two degrees of freedom. The factor by which the errors are underestimated is the square root of the ratio between its median and that of this distribution. The median is not sensitive to the tails. For the parallaxes, we used the robust dispersion of their values in units of their errors, after correcting them for their bias \citep{Lindegren2026}.

The left panel of Fig.~\ref{fig:calibration} shows both factors as a function of magnitude. For $18 < G < 21$, that of the PMs lies in the range \nCalInflPmRange{} and that of the parallaxes in the range \nCalInflPlxRange. For brighter quasars, the factor of the PMs increases up to \nCalInflPmBright. This is expected if the true errors are the listed ones multiplied by a factor $k$, plus a floor $s$ added in quadrature. Fitting this model to the PMs, we obtain $k = \nCalErrK$ and $s = \nCalFloor\,\mu$as\,yr$^{-1}$ per component.

We then computed the covariance of the PMs of the \nCalQsoNCov{} quasars brighter than $G = \nCalQsoGmax$ as a function of their separation (third panel of Fig.~\ref{fig:calibration}). For each pair, we used the products of the PM components along and across the great circle that joins the two quasars. The uncertainties come from a jackknife resampling of regions of the sky.

Using the member stars of four globular clusters, \citet{Vasiliev2021} approximated the covariance of the small-scale errors of the EDR3 PMs by
\begin{equation}
V_\mu(\theta) = \frac{a^2}{1 + \theta/\theta_0} ,
\label{eq:vmu}
\end{equation}
where $\theta$ is the angular separation between two sources, $\theta_0 = 0\fdg3$, and $a = \nPmSysEdrAmp\,\mu$as\,yr$^{-1}$. We described the covariance of the quasars as the sum of this component and an exponential one,
\begin{equation}
V_{\rm Q}(\theta) = V_\mu(\theta) + b^2 \exp\left(-\theta/\theta_{\rm L}\right) ,
\label{eq:vqso}
\end{equation}
keeping $\theta_0$ fixed and leaving $a^2$, $b^2$, and $\theta_{\rm L}$ free. We obtain $b^2 = \nCalPmLargeAmp\,\mu$as$^2$\,yr$^{-2}$, $\theta_{\rm L} = \nCalPmLargeScale\degr$, and $a^2 = \nCalPmSmallQso\,\mu$as$^2$\,yr$^{-2}$. If the pattern of the acceleration is not removed, the covariance at separations of a few degrees is about $\nCalPmLargeRaw\,\mu$as$^2$\,yr$^{-2}$ per component, which is comparable to the rms of $4.1\,\mu$as\,yr$^{-1}$ reported by \citet{Hernandez2026} for scales larger than $1\degr$. For the parallaxes, the covariance of the quasars is well described by an exponential with a variance of $\nCalPlxLargeAmp\,\mu$as$^2$ and a scale of $\nCalPlxLargeScale\degr$.

\getgaia{} describes the covariance as a sum of exponentials, and removes the pattern of the acceleration from the quasars of each field before the regression of the reference frame. For this regression we therefore adopted the fit of two exponentials to the covariance without the pattern. They have variances of \nCalGgLargeAmp{} and $\nCalGgSmallAmp\,\mu$as$^2$\,yr$^{-2}$ on scales of \nCalGgLargeScale{} and $\nCalGgSmallScale\degr$, respectively. These errors are common to neighboring sources, and are part of the floor of the quasars derived above. The rest of its variance corresponds to $\nPmFloor\,\mu$as\,yr$^{-1}$ per component, the floor that we added to the errors of each star (Sect.~\ref{sec:likelihood}). In Eq.~(\ref{eq:model}), $\mathsf{S}_i$ is replaced by $\mathsf{S}_i + s_0^2\,\mathsf{I}$, where $\mathsf{I}$ is the identity matrix, so that $f$ does not rescale the floor.

\begin{table}
\caption{Calibration of the DR4 astrometry.}
\label{tab:calibration}
\centering
\footnotesize
\setlength{\tabcolsep}{3pt}
\begin{tabular}{l l r r}
\toprule
Quantity & Sources & DR3 & DR4 \\
\midrule
Error factor, PMs & Quasars & -- & $1.057$ \\
Error factor, parallaxes & Quasars & -- & $1.050$ \\
Error floor, PMs [$\mu$as\,yr$^{-1}$] & Quasars & -- & $5.4 \pm 0.6$ \\
$b^2$ [$\mu$as$^2$\,yr$^{-2}$] & Quasars & -- & $3.9 \pm 0.7$ \\
$\theta_{\rm L}$ [deg] & Quasars & -- & $13 \pm 2$ \\
$a^2$, PMs [$\mu$as$^2$\,yr$^{-2}$] & Quasars & -- & $1 \pm 3$ \\
$a^2$, PMs [$\mu$as$^2$\,yr$^{-2}$] & Dwarf galaxies & $-4 \pm 40$ & $18 \pm 5$ \\
\quad with linear gradients & Dwarf galaxies & -- & $4 \pm 9$ \\
$a^2$, parallaxes [$\mu$as$^2$] & Globular clusters & $30 \pm 28$ & $3.5 \pm 4.6$ \\
\bottomrule
\end{tabular}
\tablefoot{Error factor: factor by which the listed errors are underestimated ($18 < G < 21$). $b^2$, $\theta_{\rm L}$, and $a^2$: parameters of Eqs.~(\ref{eq:vmu}) and (\ref{eq:vqso}); for the quasars, after removing the pattern of the acceleration of the Solar System. All the samples exclude the crowded regions. The values of DR3 were obtained with the same procedure from the member stars of \citet{delPino2026}.}
\end{table}

\subsection{Errors of the member stars}\label{app:errormodel}

The quasars are isolated sources, whereas the stars of a dSph are not. We therefore measured the factor of the PM errors with the member stars themselves, as a function of the local density defined above. We used the stars whose listed PM errors are more than five times larger than $\sigma_\mu$. Their PM residuals with respect to the systemic motion of their galaxy are essentially pure error. As for the quasars, the factor follows from the median of their squared residuals in units of their covariance, after subtracting the small contribution of the intrinsic dispersion. This measurement does not depend on the kinematic model. However, the membership selection removes the stars with the largest residuals wherever the MW field is dense, which would bias the factor low. We therefore only used the bins of density in which at least \nErrContrast\% of the candidate members ($P \geq 0.1$) have $P \geq 0.9$.

The factor on the listed errors is well described by
\begin{equation}
k(\rho) = k_0\,(1 + \lambda\rho) ,
\label{eq:kcrowd}
\end{equation}
where $\rho$ is the local density in sources per square arcminute. Fitting the \nErrNBins{} bins of the dSphs, which reach \nErrDensMax{} sources per square arcminute, we obtain $k_0 = \nErrKZero \pm \nErrKZeroErr$ and $\lambda$${} = (\nErrSlope) \times 10^{-3}$\,arcmin$^2$. The uncertainty of $\lambda$ includes the scatter of the bins around the fit. The value at zero density agrees with the factor of the quasars, \nCalInflPm. The parallaxes of the same stars behave alike, with a slope of $(\nErrSlopePlxDwarfs) \times 10^{-3}$\,arcmin$^2$. In the globular clusters, however, the factor of the parallaxes increases more slowly, with a slope of $(\nErrSlopePlxClusters) \times 10^{-3}$\,arcmin$^2$. The density of sources in the catalog is therefore not a universal measure of crowding, and Eq.~(\ref{eq:kcrowd}) should only be applied to fields similar to those of the dSphs, below the density indicated above.

The errors provided by \getgaia{} already include the factor of the quasars. In the kinematic fits, we multiplied them by $1 + \lambda\rho$, kept constant above \nErrDensMax{} sources per square arcminute. Its highest values in each galaxy lie in the range \nScaleMaxRange. The parallaxes of the stars whose PMs are used yield factors of \nFPriorRange{} on these errors, which are the centers of the priors on $f$. The width of the priors includes \nFPriorSys{} in quadrature, the order of the differences that we found between the factors of the PMs and of the parallaxes of the same stars.

Table~\ref{tab:robustness} lists the change of the global PM dispersions when each ingredient of this model is removed. They increase by \nNoDensityBiasRange\% without the dependence on crowding, and by \nNoFloorBiasRange\% without the floor. The selection of the stars matters more. With the PMs of all the members, the PM dispersions increase by \nDraAllStarsBias\% in Draco and by \nSexAllStarsBias\% in Sextans. In these galaxies the scatter of the PMs of the faint members is the smallest with respect to their errors, with ratios of \nDraFaintWidth{} and \nSexFaintWidth, respectively. In Sculptor, where the MW field is negligible, this ratio is \nSclFaintWidth{} and the PM dispersions do not change. The prior on $f$ changes them by less than their statistical uncertainties in all the galaxies.

We also accounted for the depth of the galaxy along the line of sight, which scatters the systemic PM by $\mu_{\rm sys} z / D$, using the expectation $\langle z^2 | R \rangle$ of a Plummer profile. Its contribution is small (a median of $0.1$--$2.4\,\mu$as\,yr$^{-1}$ per star).

\subsection{Correlated errors of the member stars}

In each galaxy we adopted the covariance of Eq.~(\ref{eq:vmu}) with a free amplitude. We kept $\theta_0$ fixed, since a single galaxy only covers one or two correlation lengths and cannot constrain it.

For each star, the global fit provides the residual of its PM with respect to the mean motion of the galaxy, $\mathbf{d}_i$, and the precision of this residual, $\mathsf{J}_i$, which includes the intrinsic dispersion. Since the PM of a star follows a mixture of distributions (Eq.~\ref{eq:model}), we used the score and the Fisher information of the mixture, which reduce the weight of the stars in its tails. For a field of errors that is isotropic and independent in the two PM components, the covariance between pairs of different stars at separation $\theta$ can be estimated as
\begin{equation}
\xi(\theta) = \frac{\sum_{i<j} (\mathsf{J}_i\mathbf{d}_i)\cdot(\mathsf{J}_j\mathbf{d}_j)}{\sum_{i<j} {\rm tr}(\mathsf{J}_i\mathsf{J}_j)} ,
\label{eq:xi}
\end{equation}
where the sums run over the pairs in each bin of separation. Without correlated errors the pairs are independent, and the variance of $\xi$ is the inverse of the denominator. All the pairs contribute to $\xi$, including those of faint stars that carry no information about the dispersions. This is why the correlated errors are measured more precisely than the dispersions themselves.

The mean motion of the galaxy (its systemic PM and its rotation) is fitted together with the dispersions. These parameters absorb the part of the field that resembles a common motion or a rotation, and $\xi$ becomes negative at separations comparable to the size of the galaxy \citep[see also][]{Vasiliev2021}. We therefore computed the expected $\xi$ for the covariance of Eq.~(\ref{eq:vmu}) after projecting out these parameters, and fitted its amplitude, $a^2$, to the measured values. We combined the galaxies with a random-effects model, in which the amplitude of each galaxy is its own value shrunk toward the mean of the sample according to their variances. Since the scatter between the galaxies is compatible with their errors, the amplitude adopted for all of them is the weighted mean of the sample. Negative amplitudes are set to zero, and then no correction is applied (Table~\ref{tab:pmsys}).

We verified the uncertainties of the amplitudes with a null test. We repeated the measurement \nPmSysNShuffles{} times after exchanging the positions of stars of similar magnitude, which removes any spatial correlation between the PMs but preserves the errors of the stars and the shape of the galaxy. The standard deviation of these amplitudes is \nPmSysNullRatioRange{} times their formal uncertainty (Table~\ref{tab:pmsys}).

\begin{table}
\caption{Spatially correlated errors of the PMs in each galaxy.}
\label{tab:pmsys}
\centering
\footnotesize
\setlength{\tabcolsep}{3pt}
\begin{tabular}{l r r r r c}
\toprule
Galaxy & $a^2$ & Shuffled & Adopted & $\Delta\sigma_{\rm PM}^{\rm lim}$ & $\sigma(v_{\rm rot})$ \\
 & \multicolumn{3}{c}{[$\mu$as$^2$\,yr$^{-2}$]} & [\%] & [km\,s$^{-1}$] \\
\midrule
Carina & $-15 \pm 116$ & $93$ & $5$ & -- & -- \\
Draco & $8 \pm 91$ & $86$ & $5$ & $+1.4$ & $0.54$ / $0.58$ \\
Fornax & $5 \pm 7$ & $7$ & $5$ & $+1.5$ & $0.32$ / $0.50$ \\
Leo I & $-331 \pm 633$ & $515$ & $5$ & -- & -- \\
Leo II & $71 \pm 1491$ & $1177$ & $5$ & -- & -- \\
Sculptor & $15 \pm 23$ & $20$ & $5$ & $+0.9$ & $0.26$ / $0.33$ \\
Sextans & $-24 \pm 139$ & $148$ & $5$ & $+3.0$ & $0.89$ / $0.92$ \\
Ursa Minor & $-56 \pm 60$ & $53$ & $5$ & $+1.1$ & $0.38$ / $0.41$ \\
\bottomrule
\end{tabular}
\tablefoot{$a^2$: amplitude of Eq.~(\ref{eq:vmu}) measured in each galaxy; Shuffled: standard deviation of the amplitudes measured after shuffling the positions of the stars; Adopted: amplitude used for the correction; $\Delta\sigma_{\rm PM}^{\rm lim}$: increase that errors with the amplitude of our upper limit would produce if they were not corrected; $\sigma(v_{\rm rot})$: uncertainty of the rotation without correlated errors / with errors at the upper limit. The last two columns are given only for the galaxies with measured PM dispersions.}
\end{table}

We applied the same estimator to the parallaxes of the member stars of the globular clusters, which we also obtained with \getgaia{} from DR4. All the members of a cluster share the same parallax, and their residuals contain only errors. Outside the crowded regions, \nCalNClustersPlx\space clusters have enough stars brighter than $G = \nCalClustersGmax$. They yield $a^2 = \nCalPlxSmallClusters\,\mu$as$^2$, and $\nCalPlxSmallClustersDrThree\,\mu$as$^2$ in DR3. The PMs of the clusters are not useful here. Their residuals are dominated by internal motions, which yield the same covariance in DR3 and in DR4.

Lastly, we tested in two ways whether the systematic errors depend on the magnitude or the color of the stars. First, we measured $a^2$ with pairs of stars of the same magnitude bin and with pairs of different bins. Errors common to all the stars yield the same amplitude in both cases, whereas errors that depend on the magnitude yield a smaller one between bins. In the dSphs, both amplitudes are compatible with each other and with the combined value. In particular, the pairs that include a star fainter than $G = \nCalPmSmallFaintG$ yield $\nCalPmSmallFaint\,\mu$as$^2$\,yr$^{-2}$. Second, we compared the mean PMs of the member stars of each system in bins of magnitude (right panel of Fig.~\ref{fig:calibration}). Between $G = 16$ and $21$, they differ by less than $\nCalOffsetPmMax\,\mu$as\,yr$^{-1}$, with uncertainties of \nCalOffsetPmErr$\,\mu$as\,yr$^{-1}$, both in the clusters and in the dSphs. The mean PMs of the red and blue halves of the members differ by $\nCalColourPmRaDwarfs$ and $\nCalColourPmDecDwarfs\,\mu$as\,yr$^{-1}$ in the dSphs, and by $\nCalColourPmRaClusters$ and $\nCalColourPmDecClusters\,\mu$as\,yr$^{-1}$ in the clusters.

\subsection{Map of the correlated errors}

When the adopted amplitude was not zero, we mapped the field inside the galaxy. We modeled the errors as a Gaussian random field with the covariance of Eq.~(\ref{eq:vmu}), and derived it from the PM residuals of the member stars by Gaussian-process regression, as \getgaia{} does with the quasars for the offset of the reference frame. We represented the field by its values on a set of nodes, located at the centroids of a $k$-means partition of the member stars weighted by their precision. Between the nodes the field is interpolated with the same covariance, and the part that the nodes cannot represent is treated as an independent error of each star with the corresponding variance. The values on the nodes and their covariance follow from a linear system that also solves the systemic PM and the rotation, so that the field does not absorb a rotation pattern. For each star, we then removed its own contribution to the solution. This gives the field predicted from all the other stars, $\hat{\mathbf{g}}_i$, and the covariance of this prediction, $\mathsf{E}_i$. In Eq.~(\ref{eq:model}), $\boldsymbol{\mu}_i$ is replaced by $\boldsymbol{\mu}_i - \hat{\mathbf{g}}_i$, and $\mathsf{S}_i$ by $\mathsf{S}_i + \mathsf{E}_i$. Since the prediction for a star does not use its own PM, the likelihood remains a product over the stars. We iterated the global fit and the map until the dispersions converged, which took two or three iterations.

\subsection{Tests}\label{app:tables}

\begin{table}[!ht]
\caption{Change of the global PM dispersions, in percent, in the tests of the error model and of the selection of the sources.}
\label{tab:robustness}
\centering
\footnotesize
\setlength{\tabcolsep}{1.2pt}
\begin{tabular}{l *{\nRobustNGal}{r}}
\toprule
Test & Dra & Fnx & Scl & Sex & UMi \\
\midrule
Statistical uncertainty & $19$ & $5$ & $5$ & $36$ & $9$ \\
$f = 1$ & $-5$ & $+8$ & $-3$ & $0$ & $+6$ \\
$\epsilon = 0$ & $+24$ & $0$ & $0$ & $0$ & $0$ \\
$f = 1$ and $\epsilon = 0$ & $+17$ & $+8$ & $-3$ & $0$ & $+6$ \\
No prior on $f$ & $+2$ & $-2$ & $-2$ & $-26$ & $-3$ \\
No crowding term & $+2$ & $+3$ & $+2$ & $0$ & $+1$ \\
No error floor & $+3$ & $+2$ & $+2$ & $+3$ & $+2$ \\
All the PMs & $+36$ & $+5$ & $0$ & $+37$ & $+7$ \\
All the PMs, no prior & $+38$ & $+5$ & $-1$ & $+37$ & $+7$ \\
Errors $< 2\,\sigma_\mu$ & $-6 \pm 23$ & $+3 \pm 7$ & $-1 \pm 6$ & -- & $+4 \pm 10$ \\
Errors $< \sigma_\mu$ & $-62 \pm 38$ & -- & $-3 \pm 9$ & -- & $+8 \pm 13$ \\
No correction & $+0.0$ & $+0.2$ & $+0.2$ & $+0.2$ & $+0.0$ \\
\multicolumn{6}{l}{Correlated errors added:} \\
\quad $a = 10$, no correction & $+5 \pm 7$ & $+6 \pm 2$ & $+4 \pm 2$ & $+12 \pm 12$ & $+5 \pm 3$ \\
\quad $a = 10$ & $+0 \pm 6$ & $+0 \pm 1$ & $-1 \pm 2$ & $+5 \pm 12$ & $+2 \pm 2$ \\
\quad $a = 20$, no correction & $+25 \pm 15$ & $+23 \pm 5$ & $+15 \pm 5$ & $+40 \pm 18$ & $+17 \pm 7$ \\
\quad $a = 20$ & $+3 \pm 16$ & $+0 \pm 4$ & $-2 \pm 5$ & $+10 \pm 20$ & $+2 \pm 6$ \\
\quad $a = 20$, scale of $0.1\degr$ & $+15 \pm 21$ & $+8 \pm 4$ & $+5 \pm 5$ & $+18 \pm 21$ & $+7 \pm 10$ \\
\quad $a = 20$, scale of $1\degr$ & $-2 \pm 7$ & $-4 \pm 4$ & $-3 \pm 4$ & $+3 \pm 15$ & $+2 \pm 6$ \\
Simulated velocities & $-2 \pm 13$ & $+1 \pm 7$ & $-2 \pm 6$ & $-8 \pm 32$ & $-1 \pm 9$ \\
$C^*$ and flags & $+4$ & $+2$ & $-3$ & $+1$ & $-2$ \\
\bottomrule
\end{tabular}
\tablefoot{Columns: Draco (Dra), Fornax (Fnx), Sculptor (Scl), Sextans (Sex), and Ursa Minor (UMi). The PM dispersion is the quadratic mean of $\sigR$ and $\sigT$. No crowding term: errors not scaled with the local density. All the PMs: fits that also include the PMs of the stars with errors larger than $\nPmMaxError\,\sigma_\mu$. No correction: fits in which the correlated errors are not corrected. $a$: amplitude of the correlated errors added to the PMs, in $\mu$as\,yr$^{-1}$; these rows list the mean and the standard deviation of \nSysNReal{} realizations. Errors $< 2\,\sigma_\mu$ and $< \sigma_\mu$: limits on the PM errors, with their uncertainties (dashes: too few stars). Simulated velocities: mean and standard deviation of the realizations.}
\end{table}

We first tested the likelihood (Sect.~\ref{sec:likelihood}) on data with known velocities: those of the particles of a stationary triaxial system in a cuspy halo, scaled to each galaxy and assigned to its member stars at the same projected positions. We then generated their PMs and $\vlos$ with the error model of the adopted fit, and repeated the global fits. In \nTruthNReal{} realizations per galaxy, the PM dispersions differ from the input ones by \nTruthPmBiasRange\% in the mean (\nTruthPmBiasRest\% in \nTruthPmBiasRestName; Table~\ref{tab:robustness}), and the $\siglos$ by less than \nTruthLosBiasMax\%.

We then repeated the fits fixing the error scale ($f = 1$), the outlier fraction ($\epsilon = 0$), or both. Fixing $f$ changes the PM dispersions by \nFFixedBiasRange\%. The largest change is that of Fornax, \nFnxFFixedBias\%, larger than its statistical uncertainty. Fixing $\epsilon$ only matters in Draco, where the PM dispersion increases by \nDraEpsFixedBias\%. Both parameters are therefore necessary, even though the fitted scales are close to one. With a limit of $2\,\sigma_\mu$ on the PM errors, the changes are within their uncertainties. With $\sigma_\mu$, too few stars remain in \nPmCutOneNone.

A selection based on the PMs (Sect.~\ref{sec:strategy}) could remove the wings of their distribution and bias the PM dispersions. In \nAxesNames, keeping only the members with $P \geq 0.99$, or adding the stars with $0.5 \leq P < 0.9$, changes them by less than \nMemThresholdMaxChange\%. Replacing the field component of the likelihood by a Gaussian of 1 to $5$\,mas\,yr$^{-1}$, as broad as the PMs of the MW stars, changes them by less than \nMemFieldMaxChange\%. We also selected the stars without their PMs, using the rest of the terms of the membership probability and the parallaxes. This adds \nMemBlindNAdded{} stars per galaxy to the members that fulfill it, all of them clear outliers in PM, beyond the contour that encloses 99.9\% of the members. With a broad field component, including these stars changes the PM dispersions by less than \nMemBlindMaxChange\%. With respect to the adopted fits, the PM dispersions of this selection differ by \nMemBlindVsRefMaxChange\% at most, whereas their statistical uncertainties are up to \nMemBlindStatMax\%. The PM term of the membership therefore only removes stars that the likelihood would assign to the field.

Some member stars lie off the giant branch in the color--magnitude diagram. We repeated the global fits without the members brighter than $G = \nMemOffGmax$ whose color differs by more than \nMemOffMag\,mag from that of the giant branch at their magnitude (\nMemOffNRange{} stars per galaxy). The PM dispersions change by \nMemOffPmChangeRange\%, and $\siglos$ by \nMemOffLosChangeRange\%. Leaving out, one at a time, the \nMemJackN{} stars with the most precise PMs of each galaxy changes the PM dispersions by \nMemJackPmChangeMax\% at most, no more than \nMemJackStatFracMax{} times their statistical uncertainties. We inspected the selection of every galaxy, and excluded one star by hand from the run of Coma~Berenices. Its PM differs from that of the galaxy by $\nComExclPmOffset\masyr$ ($\nComExclPmOffsetSig\sigma$), and it increased the uncertainty of $\mu_\delta$ from \nComExclErrAfter{} to \nComExclErrBefore$\,\mu$as\,yr$^{-1}$. In Draco~II, we excluded \nDraIIExclN{} bright stars at three and five half-light radii without $\vlos$, which carried \nDraIIExclWeight\% of the weight of its PM. With them, the difference with the \textit{HST} value of \citet{Warfield2026DracoII} would be $\nDraIIExclSigBefore\sigma$ instead of $\nDraIIExclSigAfter\sigma$.

We also repeated the adopted run of each of the \nRejNRuns{} recovered galaxies rejecting the sources that DR4 flags as unreliable (Sect.~\ref{sec:systematics}), which \getgaia{} removes before fitting the membership model. The galaxies lose \nRejMembersLostMedian\% of their member stars in the median, nearly all of them flagged, and \nRejNStill{} are still recovered. The systemic PMs of the latter change by $\nRejDpmMedian\,\mu$as\,yr$^{-1}$ in the median (\nRejDpmSigmaMedian{} times their total uncertainty), and their uncertainties barely change. The galaxies with few member stars are the exception. \nRejLostNames{} are no longer recovered, and the PMs of \nRejAboveOneNames{} change by more than $1\sigma$. In the eight classical dSphs, the systemic PMs change by $\nRejSampleDpmMax\,\mu$as\,yr$^{-1}$ at most. Their PM dispersions change by $\nRejDispPmMax\kms$ at most, since practically none of the flagged stars is among those whose PMs enter the fits. Their $\siglos$ change by less than $\nRejDispLosOthersMax\kms$, except in \nRejDispLosMaxName{} ($\nRejDispLosMax\kms$, i.e., $\nRejDispLosSigmaMax\sigma$).

We also rejected the sources whose corrected excess of the BP and RP fluxes, $C^*$ \citep{Riello2021}, exceeds three times its scatter (\citealp{deBruijne2026}; Sect.~\ref{sec:systematics}). We computed $C^*$ as the \Gaia{} archive does, and measured its scatter for $G > \nCstarGcross$ from \nCstarNStars{} isolated stars, since that of the faint stars is up to \nCstarRatioTwentyOne{} times the published one. The PM dispersions of the classical dSphs, which lose \nStrictSampleStarsLost\% of their member stars, change by \nStrictDispPmChangeMax\% at most (Table~\ref{tab:robustness}), and their $\siglos$ by $\nStrictDispLosSigmaMax\sigma$ at most. The same galaxies are no longer recovered, and the PMs of \nStrictAboveOneNames{} also change by more than $1\sigma$ (Table~\ref{tab:lg}).

\begin{figure*}
\centering
\includegraphics[width=0.72\textwidth]{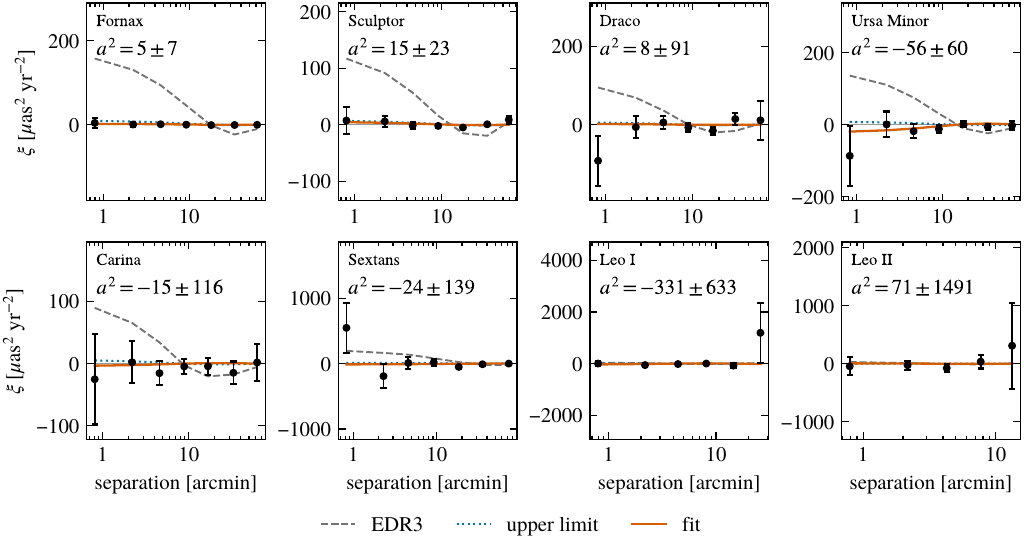}
\caption{Covariance of the PM residuals between pairs of members, $\xi$, against their separation. Black points show the measurements, with the uncertainties expected without correlated errors. Orange lines show the fit of Eq.~(\ref{eq:vmu}) with $\theta_0 = 0\fdg3$, whose amplitude, $a^2$, is given in each panel in $\mu$as$^2$\,yr$^{-2}$. Dashed gray lines show that expected for the amplitude found in EDR3 by \citet{Vasiliev2021}, and dotted blue lines that of our upper limit. All the lines include the effect of fitting the mean motion of the galaxy, which makes them negative at large separations.}
\label{fig:pmsys}
\end{figure*}

We also compared the PM dispersions with $\siglos$ (Sect.~\ref{sec:profiles}). In a spherical galaxy, the quadratic mean of $\sigR$ and $\sigT$ equals $\siglos$ when the three are averaged over the same stars, whatever the anisotropy of its orbits. Our global values do not fulfill this condition exactly, since each star is weighted by its information and the stars with PMs and with $\vlos$ are not the same. Sculptor and Ursa~Minor are compatible with it, with ratios of $\nSclPmLosRatio$ and $\nUMiPmLosRatio$. In Fornax the ratio is $\nFnxPmLosRatio$, and in Draco $\nDraPmLosRatio$, which differ from unity by $\nFnxPmLosDev\sigma$ and $\nDraPmLosDev\sigma$ ($\nDraPmLosRatioPuls$ and $\nDraPmLosDevPuls\sigma$ in Draco with the $\vlos$ of its pulsating stars). The most likely reason is that these galaxies are not spherical \citep[][their Fig.~17]{Vitral2024}, although statistical fluctuations or errors of the PMs that our model does not account for (Appendix~\ref{app:caveats}) cannot be excluded.

We also tested whether the rotation in the plane of the sky (Sect.~\ref{sec:systemic}) could be an artifact. First, we replaced the PMs and the $\vlos$ of the member stars by those of galaxies that do not rotate, and repeated the fits. They return velocities below $\nVrotMockMaxBias\kms$, which rules out a spurious rotation introduced by the projection of the systemic motion. Second, we measured the mean rotation of the PMs of the Gaia-CRF4 quasars over the whole sky, in cells of $\nVrotCurlQsoMidScale\degr$. We obtain $\nVrotCurlQsoMid\,\mu$as\,yr$^{-1}$ per degree, whereas the \nVrotNNear{} galaxies closer than 150\,kpc yield a mean of $\nVrotCurlMembers\,\mu$as\,yr$^{-1}$ per degree in absolute value. This rules out a rotation pattern common to the whole catalog at the $\nVrotCurlQsoMidDev\sigma$ level, also with cells of \nVrotCurlQsoSmallScale{} and $\nVrotCurlQsoLargeScale\degr$. Errors of zero mean cannot be excluded in a single galaxy. The measured velocities correspond to PMs of \nVrotMuasRange$\,\mu$as\,yr$^{-1}$ at $\Rh$, below our upper limit on the amplitude of the correlated errors.

We then tested the correction of the correlated errors. We generated \nSysNReal{} realizations of a Gaussian random field with the covariance of Eq.~(\ref{eq:vmu}), independently for each PM component, and added them to the PMs of the member stars of the eight galaxies. We then repeated the whole procedure (the measurement of the amplitudes, their combination, the maps, and the global fits). We considered two amplitudes, $a = \nSysLowAmp$ and $\nSysHighAmp\,\mu$as\,yr$^{-1}$, the latter being the value found in EDR3.

Without the correction, these fields increase the PM dispersions by \nSysLowBiasRange\% and \nSysHighBiasRange\%, respectively. With it, they change by \nSysLowCorBiasRange\% and \nSysHighCorBiasRange\%. The correction is nearly complete in Fornax and Sculptor, where the field can be mapped. In Draco, Ursa~Minor, and Sextans, it mostly relies on the adopted amplitude, and the scatter between realizations is larger. The procedure recovers \nPmSysRecovered\% of the amplitude of the added fields, with a scatter of \nPmSysSampleVar\% between realizations.

The same realizations provide the upper limit of the amplitude. We used the mean of the amplitudes of the eight galaxies, weighted by the inverse of their variances. Each realization gives the response of this mean to the errors (its increase divided by the variance of the added field). This response has a mean of \nPmSysResponseMean{} and is lower than \nPmSysResponseLow{} in 5\% of the \nPmSysNFields{} realizations with $\theta_0 = 0\fdg3$. For a given amplitude, we computed the probability of measuring a mean as low as the observed one, considering both the distribution of the response and the measurement error. For the latter, we adopted the larger of the formal uncertainty and the standard deviation of the null test. The upper limit is the amplitude for which this probability is 5\%, that is, $a^2 < \nPmSysAUpper\,\mu$as$^2$\,yr$^{-2}$.

We also computed the effect of errors at this limit (Table~\ref{tab:pmsys}). The variance that a field adds to the PM dispersions is proportional to $a^2$, with a factor that we measured in the fits of the added fields. The uncertainty of $v_{\rm rot}$ follows from the generalized least-squares solution of the mean motion, which includes a field with that amplitude.

Lastly, we added fields of the same form with scales of $\nSysSmallScale\degr$ and $\nSysLargeScale\degr$, keeping $\theta_0 = 0\fdg3$ in the analysis. The PM dispersions after the correction then change by \nSysSmallCorBiasRange\% and \nSysLargeCorBiasRange\%, respectively. The correction is therefore incomplete if the errors vary on scales smaller than assumed. This is the main limitation of the method, since the pairs of stars provide no information below the smallest separations sampled, of about $1\arcmin$. Errors of this kind bias the dispersions toward higher values. Any residual would thus imply true PM dispersions lower than the ones reported here.

We also tested the profiles (Sect.~\ref{sec:profiles}) against the choice of the prior. Halving or doubling its amplitude shifts them by at most \nPriorAmpMaxDev{} times the half-width of their 68\% bands. The correlation length matters more. With half the length, the profiles follow the annuli more closely. They depart from the adopted ones by \nPriorLenHalfRms{} half-widths in rms (\nPriorLenHalfMax{} at most), and their bands are \nPriorLenHalfBand\% wider. With twice the length, the differences are \nPriorLenTwiceRms{} half-widths (\nPriorLenTwiceMax{} at most).

\subsection{Results}\label{sec:pmsys_results}
Figure~\ref{fig:pmsys} shows the covariance of the PM residuals between pairs of stars in the eight galaxies. We do not detect spatially correlated errors in any of them. In Fornax, where the measurement is most precise, we obtain $a^2 = \nFnxPmSysA\,\mu$as$^2$\,yr$^{-2}$. The largest deviation from zero is that of \nPmSysMaxSignifName, at the $\nPmSysMaxSignif\sigma$ level (Table~\ref{tab:pmsys}). The weighted mean of the eight galaxies is $a^2 = \nPmSysACombined\,\mu$as$^2$\,yr$^{-2}$. Table~\ref{tab:calibration} lists a higher value, $\nCalPmSmallDwarfs\,\mu$as$^2$\,yr$^{-2}$, which corresponds to pairs of stars from which only the mean PM of their galaxy was removed. It includes any ordered motion of the stars, such as rotation, and is therefore an upper bound of the errors. It decreases to $\nCalPmSmallDwarfsGrad\,\mu$as$^2$\,yr$^{-2}$ when a linear gradient of the PMs is fitted in each galaxy. The brightest stars show no signal either. For those brighter than $G = \nPmSysMagA$ and $G = \nPmSysMagB$, we obtain $a^2 = \nPmSysAMagA$ and $\nPmSysAMagB\,\mu$as$^2$\,yr$^{-2}$, respectively.

These uncertainties only include the measurement errors. The amplitude measured in a galaxy also depends on the realization of the errors over its area, since each galaxy covers only one or two correlation lengths. The upper limit derived above takes this into account. It corresponds to $a < \nPmSysAmpUpper\,\mu$as\,yr$^{-1}$ at the \nPmSysLimitLevel\% confidence level. This is more than \nPmSysEdrUpperRatio{} times smaller than the amplitude found by \citet{Vasiliev2021} in the globular clusters with EDR3 (more than \nPmSysEdrUpperRatioVar{} times in variance).

Since the amplitudes are compatible with zero, the correction has no practical effect. It changes the PM dispersions by \nPmSysDSigmaMax\% at most (Table~\ref{tab:robustness}). Even errors at our upper limit would increase them by only \nPmSysLimitBiasRange\% if they were not corrected. This is below their statistical uncertainties, which are \nFnxPmStatErr\% in Fornax and \nSclPmStatErr\% in Sculptor for the quadratic mean of $\sigR$ and $\sigT$. The rotation in the plane of the sky is more sensitive to these errors. A rotation of $1\kms$ at the distance of Fornax corresponds to $1.5\,\mu$as\,yr$^{-1}$, which is below our upper limit. Errors at that limit would increase the uncertainty of $v_{\rm rot}$ in Fornax from \nFnxVrotErrNoField{} to \nFnxVrotErrLimit$\kms$.

\section{Caveats}\label{app:caveats}\label{sec:caveats}

The PM dispersions rely on the errors of the PMs. Our error model reproduces the scatter of the parallaxes of the member stars within a few percent (Appendix~\ref{app:errormodel}). However, differences of this order between the errors of the PMs and those of the parallaxes cannot be excluded, and they would change the PM dispersions by up to \nFnxFFixedBias\% in Fornax (Table~\ref{tab:robustness}). The excess of $\sigR$ in this galaxy and the low PM dispersions of Draco could have this origin, and should be taken with caution (see also Appendix~\ref{app:tables}). In Draco, the PM dispersions also depend on the fraction of stars with inflated errors, and increase by \nDraEpsFixedBias\% when it is set to zero. Regarding the spatially correlated errors, our upper limit relies on the assumed scale of the errors. If these varied on scales three times smaller, errors with the amplitude found in EDR3 would leave residual biases of \nSysSmallCorBiasRange\% in the PM dispersions after their correction (Appendix~\ref{app:robustness}). Along the line of sight, unresolved binaries are frequent among the red giants of these galaxies, with binary fractions of $0.5$ in Draco and $0.8$ in Ursa Minor \citep{Spencer2018}. In samples of red giants, binaries are not expected to inflate dispersions of $4$--$10\kms$ by more than 20\% \citep{Minor2010}. The $\vlos$ jitter is only sensitive to the binaries whose $\vlos$ change between the epochs of observation. Binaries with longer periods are not included, although their orbital velocities are lower.

\end{appendix}


\begin{thebibliography}{124}
\expandafter\ifx\csname natexlab\endcsname\relax\def\natexlab#1{#1}\fi

\bibitem[{{Arroyo-Polonio} {et~al.}(2024){Arroyo-Polonio}, {Battaglia},
  {Thomas}, {Pascale}, {et~al.}}]{ArroyoPolonio2024}
{Arroyo-Polonio}, J.~M., {Battaglia}, G., {Thomas}, G.~F., {Pascale}, R.,
  {et~al.} 2024, \href{https://doi.org/10.1051/0004-6361/202451102}{\aap, 692,
  A195}

\bibitem[{{Arroyo-Polonio} {et~al.}(2025){Arroyo-Polonio}, {Pascale},
  {Battaglia}, {Thomas}, {Nipoti}, {Vasiliev}, \&
  {Tolstoy}}]{ArroyoPolonio2025}
{Arroyo-Polonio}, J.~M., {Pascale}, R., {Battaglia}, G., {et~al.} 2025,
  \href{https://doi.org/10.1051/0004-6361/202554826}{\aap, 699, A347}

\bibitem[{{Astropy Collaboration} {et~al.}(2022){Astropy Collaboration},
  {Price-Whelan}, {Lim}, {et~al.}}]{astropy2022}
{Astropy Collaboration}, {Price-Whelan}, A.~M., {Lim}, P.~L., {et~al.} 2022,
  \href{https://doi.org/10.3847/1538-4357/ac7c74}{\apj, 935, 167}

\bibitem[{{Battaglia} {et~al.}(2008){Battaglia}, {Helmi}, {Tolstoy}, {Irwin},
  {Hill}, \& {Jablonka}}]{Battaglia2008}
{Battaglia}, G., {Helmi}, A., {Tolstoy}, E., {et~al.} 2008,
  \href{https://doi.org/10.1086/590179}{\apjl, 681, L13}

\bibitem[{{Battaglia} \& {Nipoti}(2022)}]{BattagliaNipoti2022}
{Battaglia}, G. \& {Nipoti}, C. 2022,
  \href{https://doi.org/10.1038/s41550-022-01638-7}{Nature Astronomy, 6, 659}

\bibitem[{{Battaglia} {et~al.}(2022){Battaglia}, {Taibi}, {Thomas}, \&
  {Fritz}}]{Battaglia2022}
{Battaglia}, G., {Taibi}, S., {Thomas}, G.~F., \& {Fritz}, T.~K. 2022,
  \href{https://doi.org/10.1051/0004-6361/202141528}{\aap, 657, A54}

\bibitem[{{Battaglia} {et~al.}(2011){Battaglia}, {Tolstoy}, {Helmi}, {Irwin},
  {Parisi}, {Hill}, \& {Jablonka}}]{Battaglia2011}
{Battaglia}, G., {Tolstoy}, E., {Helmi}, A., {et~al.} 2011,
  \href{https://doi.org/10.1111/j.1365-2966.2010.17745.x}{\mnras, 411, 1013}

\bibitem[{{Bennet} {et~al.}(2024){Bennet}, {Patel}, {Sohn},
  {et~al.}}]{Bennet2024}
{Bennet}, P., {Patel}, E., {Sohn}, S.~T., {et~al.} 2024,
  \href{https://doi.org/10.3847/1538-4357/ad5349}{\apj, 971, 98}

\bibitem[{{Besla} {et~al.}(2007){Besla}, {Kallivayalil}, {Hernquist},
  {et~al.}}]{Besla2007}
{Besla}, G., {Kallivayalil}, N., {Hernquist}, L., {et~al.} 2007,
  \href{https://doi.org/10.1086/521385}{\apj, 668, 949}

\bibitem[{{Binney} \& {Mamon}(1982)}]{BinneyMamon1982}
{Binney}, J. \& {Mamon}, G.~A. 1982,
  \href{https://doi.org/10.1093/mnras/200.2.361}{\mnras, 200, 361}

\bibitem[{{Boylan-Kolchin} {et~al.}(2013){Boylan-Kolchin}, {Bullock}, {Sohn},
  {et~al.}}]{BoylanKolchin2013}
{Boylan-Kolchin}, M., {Bullock}, J.~S., {Sohn}, S.~T., {et~al.} 2013,
  \href{https://doi.org/10.1088/0004-637X/768/2/140}{\apj, 768, 140}

\bibitem[{{Byrd} {et~al.}(1995){Byrd}, {Lu}, {Nocedal}, \& {Zhu}}]{Byrd1995}
{Byrd}, R.~H., {Lu}, P., {Nocedal}, J., \& {Zhu}, C. 1995,
  \href{https://doi.org/10.1137/0916069}{SIAM Journal on Scientific Computing,
  16, 1190}

\bibitem[{{Cerny} {et~al.}(2026){Cerny}, {Geha}, {Simon}, {Li}, {Pace}, {van
  der Marel}, {Kallivayalil}, {Ji}, {et~al.}}]{Cerny2026b}
{Cerny}, W., {Geha}, M., {Simon}, J.~D., {et~al.} 2026, arXiv e-prints,
  arXiv:2610.07182

\bibitem[{{Cerny} {et~al.}(2023){Cerny}, {Mart{\'\i}nez-V{\'a}zquez},
  {Drlica-Wagner}, {Pace}, {Mutlu-Pakdil}, {Li}, {Riley}, {Crnojevi{\'c}},
  {et~al.}}]{Cerny2023}
{Cerny}, W., {Mart{\'\i}nez-V{\'a}zquez}, C.~E., {Drlica-Wagner}, A., {et~al.}
  2023, \href{https://doi.org/10.3847/1538-4357/acdd78}{\apj, 953, 1}

\bibitem[{{Charles} {et~al.}(2023){Charles}, {Collins}, {Rich}, {Read}, {Kim},
  {Ibata}, {Martin}, {Chapman}, {et~al.}}]{Charles2023}
{Charles}, E.~J.~E., {Collins}, M.~L.~M., {Rich}, R.~M., {et~al.} 2023,
  \href{https://doi.org/10.1093/mnras/stad752}{\mnras, 521, 3527}

\bibitem[{{Coleman} {et~al.}(2004){Coleman}, {Da Costa}, {Bland-Hawthorn},
  {Mart{\'\i}nez-Delgado}, {Freeman}, \& {Malin}}]{Coleman2004}
{Coleman}, M., {Da Costa}, G.~S., {Bland-Hawthorn}, J., {et~al.} 2004,
  \href{https://doi.org/10.1086/381298}{\aj, 127, 832}

\bibitem[{{Collins} {et~al.}(2013){Collins}, {Chapman}, {Rich}, {Ibata},
  {Martin}, {Irwin}, {Bate}, {Lewis}, {et~al.}}]{Collins2013}
{Collins}, M.~L.~M., {Chapman}, S.~C., {Rich}, R.~M., {et~al.} 2013,
  \href{https://doi.org/10.1088/0004-637X/768/2/172}{\apj, 768, 172}

\bibitem[{{de Bruijne} {et~al.}(2026){de Bruijne}, {Massalkhi}, {C{\'a}novas},
  {et~al.}}]{deBruijne2026}
{de Bruijne}, J.~H.~J., {Massalkhi}, S., {C{\'a}novas}, H., {et~al.} 2026,
  \aap, submitted [\eprint[arXiv]{2612.02808}]

\bibitem[{{de Wit} {et~al.}(2025){de Wit}, {Mu{\~n}oz-Sanchez}, {Maravelias},
  {Bonanos}, {Antoniadis}, {Garc{\'\i}a-{\'A}lvarez}, {Britavskiy}, {Ruiz},
  {et~al.}}]{deWit2025}
{de Wit}, S., {Mu{\~n}oz-Sanchez}, G., {Maravelias}, G., {et~al.} 2025,
  \href{https://doi.org/10.1051/0004-6361/202453571}{\aap, 698, A279}

\bibitem[{{del Pino}(2026)}]{delPino2026}
{del Pino}, A. 2026, \aap, in press [\eprint[arXiv]{2611.07227}]

\bibitem[{{del Pino} {et~al.}(2017){del Pino}, {Aparicio}, {Hidalgo}, \&
  {{\L}okas}}]{delPino2017}
{del Pino}, A., {Aparicio}, A., {Hidalgo}, S.~L., \& {{\L}okas}, E.~L. 2017,
  \href{https://doi.org/10.1093/mnras/stw3016}{\mnras, 465, 3708}

\bibitem[{{del Pino} {et~al.}(2021){del Pino}, {Fardal}, {van der Marel},
  {{\L}okas}, {Mateu}, \& {Sohn}}]{delPino2021}
{del Pino}, A., {Fardal}, M.~A., {van der Marel}, R.~P., {et~al.} 2021,
  \href{https://doi.org/10.3847/1538-4357/abd5bf}{\apj, 908, 244}

\bibitem[{{del Pino} {et~al.}(2022){del Pino}, {Libralato}, {van der Marel},
  {Bennet}, {Fardal}, {Anderson}, {Bellini}, {Sohn}, \&
  {Watkins}}]{delPino2022}
{del Pino}, A., {Libralato}, M., {van der Marel}, R.~P., {et~al.} 2022,
  \href{https://doi.org/10.3847/1538-4357/ac70cf}{\apj, 933, 76}

\bibitem[{{Drimmel} \& {Poggio}(2018)}]{DrimmelPoggio2018}
{Drimmel}, R. \& {Poggio}, E. 2018,
  \href{https://doi.org/10.3847/2515-5172/aaef8b}{Research Notes of the AAS, 2,
  210}

\bibitem[{{Fritz} {et~al.}(2018){Fritz}, {Battaglia}, {Pawlowski},
  {et~al.}}]{Fritz2018}
{Fritz}, T.~K., {Battaglia}, G., {Pawlowski}, M.~S., {et~al.} 2018,
  \href{https://doi.org/10.1051/0004-6361/201833343}{\aap, 619, A103}

\bibitem[{{Fritz} {et~al.}(2019){Fritz}, {Carrera}, {Battaglia}, \&
  {Taibi}}]{Fritz2019}
{Fritz}, T.~K., {Carrera}, R., {Battaglia}, G., \& {Taibi}, S. 2019,
  \href{https://doi.org/10.1051/0004-6361/201833458}{\aap, 623, A129}

\bibitem[{{Gaia Collaboration} {et~al.}(2026{\natexlab{a}}){Gaia
  Collaboration}, {Brown}, {Vallenari}, {et~al.}}]{GaiaDR4}
{Gaia Collaboration}, {Brown}, A.~G.~A., {Vallenari}, A., {et~al.}
  2026{\natexlab{a}}, \href{https://doi.org/10.1051/0004-6361/202663679}{\aap}, in press

\bibitem[{{Gaia Collaboration} {et~al.}(2018){Gaia Collaboration}, {Helmi},
  {van Leeuwen}, {et~al.}}]{Helmi2018}
{Gaia Collaboration}, {Helmi}, A., {van Leeuwen}, F., {et~al.} 2018,
  \href{https://doi.org/10.1051/0004-6361/201832698}{\aap, 616, A12}

\bibitem[{{Gaia Collaboration} {et~al.}(2026{\natexlab{b}}){Gaia
  Collaboration}, {Jim{\'e}nez-Arranz}, {Fouesneau},
  {et~al.}}]{GaiaJimenezArranz2026}
{Gaia Collaboration}, {Jim{\'e}nez-Arranz}, {\'O}., {Fouesneau}, M., {et~al.}
  2026{\natexlab{b}}, \href{https://doi.org/10.1051/0004-6361/202662982}{\aap}, in press

\bibitem[{{Gaia Collaboration} {et~al.}(2026{\natexlab{c}}){Gaia
  Collaboration}, {Klioner}, {Gerlach}, {et~al.}}]{Klioner2026}
{Gaia Collaboration}, {Klioner}, S.~A., {Gerlach}, E., {et~al.}
  2026{\natexlab{c}}, \aap, submitted

\bibitem[{{Gaia Collaboration} {et~al.}(2021){Gaia Collaboration}, {Luri},
  {Chemin}, {et~al.}}]{GaiaLuri2021}
{Gaia Collaboration}, {Luri}, X., {Chemin}, L., {et~al.} 2021,
  \href{https://doi.org/10.1051/0004-6361/202039588}{\aap, 649, A7}

\bibitem[{{Gaia Collaboration} {et~al.}(2016){Gaia Collaboration}, {Prusti},
  {de Bruijne}, {et~al.}}]{GaiaMission2016}
{Gaia Collaboration}, {Prusti}, T., {de Bruijne}, J.~H.~J., {et~al.} 2016,
  \href{https://doi.org/10.1051/0004-6361/201629272}{\aap, 595, A1}

\bibitem[{{Gaia Collaboration} {et~al.}(2023){Gaia Collaboration}, {Vallenari},
  {Brown}, {et~al.}}]{GaiaDR3}
{Gaia Collaboration}, {Vallenari}, A., {Brown}, A.~G.~A., {et~al.} 2023,
  \href{https://doi.org/10.1051/0004-6361/202243940}{\aap, 674, A1}

\bibitem[{{Geha} {et~al.}(2006){Geha}, {Guhathakurta}, {Rich}, \&
  {Cooper}}]{Geha2006}
{Geha}, M., {Guhathakurta}, P., {Rich}, R.~M., \& {Cooper}, M.~C. 2006,
  \href{https://doi.org/10.1086/498686}{\aj, 131, 332}

\bibitem[{{Geha} {et~al.}(2026){Geha}, {Pelliccia}, {Prochaska}, {Cerny},
  {Davies}, {Hennawi}, {Holden}, {Reichwein}, \& {Westfall}}]{Geha2026}
{Geha}, M., {Pelliccia}, D., {Prochaska}, J.~X., {et~al.} 2026,
  \href{https://doi.org/10.3847/1538-4357/ae290d}{\apj, 999, 140}

\bibitem[{{Geha} {et~al.}(2010){Geha}, {van der Marel}, {Guhathakurta},
  {Gilbert}, {Kalirai}, \& {Kirby}}]{Geha2010}
{Geha}, M., {van der Marel}, R.~P., {Guhathakurta}, P., {et~al.} 2010,
  \href{https://doi.org/10.1088/0004-637X/711/1/361}{\apj, 711, 361}

\bibitem[{{GRAVITY Collaboration} {et~al.}(2018){GRAVITY Collaboration},
  {Abuter}, {Amorim}, {et~al.}}]{GRAVITY2018}
{GRAVITY Collaboration}, {Abuter}, R., {Amorim}, A., {et~al.} 2018,
  \href{https://doi.org/10.1051/0004-6361/201833718}{\aap, 615, L15}

\bibitem[{{Harris} {et~al.}(2020){Harris}, {Millman}, {van der Walt},
  {et~al.}}]{Harris2020}
{Harris}, C.~R., {Millman}, K.~J., {van der Walt}, S.~J., {et~al.} 2020,
  \href{https://doi.org/10.1038/s41586-020-2649-2}{\nat, 585, 357}

\bibitem[{{Heiger} {et~al.}(2024){Heiger}, {Li}, {Pace}, {Simon}, {Ji},
  {Chiti}, {Bom}, {Carballo-Bello}, {et~al.}}]{Heiger2024}
{Heiger}, M.~E., {Li}, T.~S., {Pace}, A.~B., {et~al.} 2024,
  \href{https://doi.org/10.3847/1538-4357/ad0cf7}{\apj, 961, 234}

\bibitem[{{Hern{\'a}ndez} {et~al.}(2026){Hern{\'a}ndez}, {Lindegren},
  {Klioner}, {et~al.}}]{Hernandez2026}
{Hern{\'a}ndez}, J., {Lindegren}, L., {Klioner}, S., {et~al.} 2026,
  \href{https://doi.org/10.1051/0004-6361/202662345}{\aap}, in press

\bibitem[{{Hunt} \& {Reffert}(2023)}]{HuntReffert2023}
{Hunt}, E.~L. \& {Reffert}, S. 2023,
  \href{https://doi.org/10.1051/0004-6361/202346285}{\aap, 673, A114}

\bibitem[{{Hunter}(2007)}]{Hunter2007}
{Hunter}, J.~D. 2007, \href{https://doi.org/10.1109/MCSE.2007.55}{Computing in
  Science and Engineering, 9, 90}

\bibitem[{{Ibata} {et~al.}(2021){Ibata}, {Malhan}, {Martin},
  {et~al.}}]{Ibata2021}
{Ibata}, R., {Malhan}, K., {Martin}, N., {et~al.} 2021,
  \href{https://doi.org/10.3847/1538-4357/abfcc2}{\apj, 914, 123}

\bibitem[{{Jim{\'e}nez-Arranz} {et~al.}(2023){Jim{\'e}nez-Arranz},
  {Romero-G{\'o}mez}, {Luri}, {et~al.}}]{JimenezArranz2023}
{Jim{\'e}nez-Arranz}, {\'O}., {Romero-G{\'o}mez}, M., {Luri}, X., {et~al.}
  2023, \href{https://doi.org/10.1051/0004-6361/202244601}{\aap, 669, A91}

\bibitem[{{Kacharov} {et~al.}(2017){Kacharov}, {Battaglia}, {Rejkuba}, {Cole},
  {Carrera}, {Fraternali}, {Wilkinson}, {Gallart}, {et~al.}}]{Kacharov2017}
{Kacharov}, N., {Battaglia}, G., {Rejkuba}, M., {et~al.} 2017,
  \href{https://doi.org/10.1093/mnras/stw3188}{\mnras, 466, 2006}

\bibitem[{{Kallivayalil} {et~al.}(2018){Kallivayalil}, {Sales}, {Zivick},
  {et~al.}}]{Kallivayalil2018}
{Kallivayalil}, N., {Sales}, L.~V., {Zivick}, P., {et~al.} 2018,
  \href{https://doi.org/10.3847/1538-4357/aadfee}{\apj, 867, 19}

\bibitem[{{Kallivayalil} {et~al.}(2006){Kallivayalil}, {van der Marel},
  {Alcock}, {et~al.}}]{Kallivayalil2006}
{Kallivayalil}, N., {van der Marel}, R.~P., {Alcock}, C., {et~al.} 2006,
  \href{https://doi.org/10.1086/498972}{\apj, 638, 772}

\bibitem[{{Kallivayalil} {et~al.}(2013){Kallivayalil}, {van der Marel},
  {Besla}, {et~al.}}]{Kallivayalil2013}
{Kallivayalil}, N., {van der Marel}, R.~P., {Besla}, G., {et~al.} 2013,
  \href{https://doi.org/10.1088/0004-637X/764/2/161}{\apj, 764, 161}

\bibitem[{{Kirby} {et~al.}(2014){Kirby}, {Bullock}, {Boylan-Kolchin},
  {Kaplinghat}, \& {Cohen}}]{Kirby2014}
{Kirby}, E.~N., {Bullock}, J.~S., {Boylan-Kolchin}, M., {Kaplinghat}, M., \&
  {Cohen}, J.~G. 2014, \href{https://doi.org/10.1093/mnras/stu025}{\mnras, 439,
  1015}

\bibitem[{{Kirby} {et~al.}(2020){Kirby}, {Gilbert}, {Escala}, {Wojno},
  {Guhathakurta}, {Majewski}, \& {Beaton}}]{Kirby2020}
{Kirby}, E.~N., {Gilbert}, K.~M., {Escala}, I., {et~al.} 2020,
  \href{https://doi.org/10.3847/1538-3881/ab5f0f}{\aj, 159, 46}

\bibitem[{{Koposov} {et~al.}(2015){Koposov}, {Casey}, {Belokurov}, {Lewis},
  {Gilmore}, {Worley}, {Hourihane}, {Randich}, {et~al.}}]{Koposov2015}
{Koposov}, S.~E., {Casey}, A.~R., {Belokurov}, V., {et~al.} 2015,
  \href{https://doi.org/10.1088/0004-637x/811/1/62}{\apj, 811, 62}

\bibitem[{{Lazar} \& {Bullock}(2020)}]{LazarBullock2020}
{Lazar}, A. \& {Bullock}, J.~S. 2020,
  \href{https://doi.org/10.1093/mnras/staa692}{\mnras, 493, 5825}

\bibitem[{{Li} {et~al.}(2021){Li}, {Hammer}, {Babusiaux}, {et~al.}}]{Li2021}
{Li}, H., {Hammer}, F., {Babusiaux}, C., {et~al.} 2021,
  \href{https://doi.org/10.3847/1538-4357/ac0436}{\apj, 916, 8}

\bibitem[{{Li} {et~al.}(2017){Li}, {Simon}, {Drlica-Wagner}, {Bechtol}, {Wang},
  {Garc{\'\i}a-Bellido}, {Frieman}, {Marshall}, {et~al.}}]{Li2017}
{Li}, T.~S., {Simon}, J.~D., {Drlica-Wagner}, A., {et~al.} 2017,
  \href{https://doi.org/10.3847/1538-4357/aa6113}{\apj, 838, 8}

\bibitem[{{Li} {et~al.}(2018){Li}, {Simon}, {Pace}, {Torrealba}, {Kuehn},
  {Drlica-Wagner}, {Bechtol}, {Vivas}, {et~al.}}]{Li2018}
{Li}, T.~S., {Simon}, J.~D., {Pace}, A.~B., {et~al.} 2018,
  \href{https://doi.org/10.3847/1538-4357/aab666}{\apj, 857, 145}

\bibitem[{{Libralato} {et~al.}(2024){Libralato}, {Bedin}, {Griggio},
  {et~al.}}]{Libralato2024}
{Libralato}, M., {Bedin}, L.~R., {Griggio}, M., {et~al.} 2024,
  \href{https://doi.org/10.1051/0004-6361/202452295}{\aap, 692, A96}

\bibitem[{{Libralato} {et~al.}(2023){Libralato}, {Bellini}, {van der Marel},
  {et~al.}}]{Libralato2023}
{Libralato}, M., {Bellini}, A., {van der Marel}, R.~P., {et~al.} 2023,
  \href{https://doi.org/10.3847/1538-4357/acd04f}{\apj, 950, 101}

\bibitem[{{Lindegren} {et~al.}(2021){Lindegren}, {Klioner}, {Hern{\'a}ndez},
  {et~al.}}]{Lindegren2021a}
{Lindegren}, L., {Klioner}, S.~A., {Hern{\'a}ndez}, J., {et~al.} 2021,
  \href{https://doi.org/10.1051/0004-6361/202039709}{\aap, 649, A2}

\bibitem[{{Lindegren} {et~al.}(2026){Lindegren}, {Torra}, {Ramos-Lerate},
  {et~al.}}]{Lindegren2026}
{Lindegren}, L., {Torra}, F., {Ramos-Lerate}, M., {et~al.} 2026,
  \href{https://doi.org/10.1051/0004-6361/202661211}{\aap}, in press

\bibitem[{{Mart{\'\i}nez-Garc{\'\i}a}
  {et~al.}(2023{\natexlab{a}}){Mart{\'\i}nez-Garc{\'\i}a}, {del Pino}, \&
  {Aparicio}}]{Martinez-Garcia2023}
{Mart{\'\i}nez-Garc{\'\i}a}, A.~M., {del Pino}, A., \& {Aparicio}, A.
  2023{\natexlab{a}}, \href{https://doi.org/10.1093/mnras/stac3305}{\mnras,
  518, 3083}

\bibitem[{{Mart{\'\i}nez-Garc{\'\i}a}
  {et~al.}(2021){Mart{\'\i}nez-Garc{\'\i}a}, {del Pino}, {Aparicio}, {van der
  Marel}, \& {Watkins}}]{Martinez-Garcia2021}
{Mart{\'\i}nez-Garc{\'\i}a}, A.~M., {del Pino}, A., {Aparicio}, A., {van der
  Marel}, R.~P., \& {Watkins}, L.~L. 2021,
  \href{https://doi.org/10.1093/mnras/stab1568}{\mnras, 505, 5884}

\bibitem[{{Mart{\'\i}nez-Garc{\'\i}a}
  {et~al.}(2023{\natexlab{b}}){Mart{\'\i}nez-Garc{\'\i}a}, {del Pino},
  {{\L}okas}, {van der Marel}, \& {Aparicio}}]{Martinez-Garcia2023b}
{Mart{\'\i}nez-Garc{\'\i}a}, A.~M., {del Pino}, A., {{\L}okas}, E.~L., {van der
  Marel}, R.~P., \& {Aparicio}, A. 2023{\natexlab{b}},
  \href{https://doi.org/10.1093/mnras/stad2941}{\mnras, 526, 3589}

\bibitem[{{Mart{\'\i}nez-Garc{\'\i}a}
  {et~al.}(2026{\natexlab{a}}){Mart{\'\i}nez-Garc{\'\i}a}, {del Pino}, {van der
  Marel}, {Battaglia}, {{\L}okas}, {Vitral}, {McKinnon}, {Watkins},
  {Kallivayalil}, {Sohn}, {Thomas}, {Cardona-Barrero}, {Anguiano},
  {Alzate-Trujillo}, {Nogueras-Lara}, {Bennet}, \&
  {Hidalgo-Pinilla}}]{Martinez-Garcia2026}
{Mart{\'\i}nez-Garc{\'\i}a}, A.~M., {del Pino}, A., {van der Marel}, R.~P.,
  {et~al.} 2026{\natexlab{a}},
  \href{https://doi.org/10.1051/0004-6361/202661398}{\aap, 714, A206}

\bibitem[{{Mart{\'\i}nez-Garc{\'\i}a}
  {et~al.}(2026{\natexlab{b}}){Mart{\'\i}nez-Garc{\'\i}a}, {del Pino}, {van der
  Marel}, {Battaglia}, {{\L}okas}, {Watkins}, {Arroyo-Polonio},
  {Cardona-Barrero}, {McKinnon}, {Thomas}, \&
  {Alzate-Trujillo}}]{Martinez-Garcia2026b}
{Mart{\'\i}nez-Garc{\'\i}a}, A.~M., {del Pino}, A., {van der Marel}, R.~P.,
  {et~al.} 2026{\natexlab{b}}, \aap, submitted [\eprint[arXiv]{2612.37454}]

\bibitem[{{Massari} {et~al.}(2018){Massari}, {Breddels}, {Helmi}, {Posti},
  {Brown}, \& {Tolstoy}}]{Massari2018}
{Massari}, D., {Breddels}, M.~A., {Helmi}, A., {et~al.} 2018,
  \href{https://doi.org/10.1038/s41550-017-0322-y}{Nature Astronomy, 2, 156}

\bibitem[{{Massari} \& {Helmi}(2018)}]{MassariHelmi2018}
{Massari}, D. \& {Helmi}, A. 2018,
  \href{https://doi.org/10.1051/0004-6361/201833367}{\aap, 620, A155}

\bibitem[{{Massari} {et~al.}(2020){Massari}, {Helmi}, {Mucciarelli}, {Sales},
  {Spina}, \& {Tolstoy}}]{Massari2020}
{Massari}, D., {Helmi}, A., {Mucciarelli}, A., {et~al.} 2020,
  \href{https://doi.org/10.1051/0004-6361/201935613}{\aap, 633, A36}

\bibitem[{{McConnachie}(2012)}]{McConnachie2012}
{McConnachie}, A.~W. 2012,
  \href{https://doi.org/10.1088/0004-6256/144/1/4}{\aj, 144, 4}

\bibitem[{{McConnachie} \& {Venn}(2020{\natexlab{a}})}]{McConnachie2020a}
{McConnachie}, A.~W. \& {Venn}, K.~A. 2020{\natexlab{a}},
  \href{https://doi.org/10.3847/1538-3881/aba4ab}{\aj, 160, 124}

\bibitem[{{McConnachie} \& {Venn}(2020{\natexlab{b}})}]{McConnachie2020b}
{McConnachie}, A.~W. \& {Venn}, K.~A. 2020{\natexlab{b}},
  \href{https://doi.org/10.3847/2515-5172/abd18b}{Research Notes of the AAS, 4,
  229}

\bibitem[{{McKinney}(2010)}]{McKinney2010}
{McKinney}, W. 2010, \href{https://doi.org/10.25080/Majora-92bf1922-00a}{in
  Proceedings of the 9th Python in Science Conference, ed. S.~{van der Walt} \&
  J.~{Millman}}, 56--61

\bibitem[{{McKinnon} {et~al.}(2024){McKinnon}, {del Pino}, {Rockosi},
  {et~al.}}]{McKinnon2024}
{McKinnon}, K.~A., {del Pino}, A., {Rockosi}, C.~M., {et~al.} 2024,
  \href{https://doi.org/10.3847/1538-4357/ad5834}{\apj, 972, 150}

\bibitem[{{McKinnon} \& {van der Marel}(2026)}]{McKinnon2026}
{McKinnon}, K.~A. \& {van der Marel}, R.~P. 2026,
  \href{https://doi.org/10.1088/1538-3873/ae5a73}{\pasp, 138, 044507}

\bibitem[{{Merrifield} \& {Kent}(1990)}]{MerrifieldKent1990}
{Merrifield}, M.~R. \& {Kent}, S.~M. 1990,
  \href{https://doi.org/10.1086/115438}{\aj, 99, 1548}

\bibitem[{{Minor} {et~al.}(2010){Minor}, {Martinez}, {Bullock}, {Kaplinghat},
  \& {Trainor}}]{Minor2010}
{Minor}, Q.~E., {Martinez}, G., {Bullock}, J., {Kaplinghat}, M., \& {Trainor},
  R. 2010, \href{https://doi.org/10.1088/0004-637X/721/2/1142}{\apj, 721, 1142}

\bibitem[{{Pace}(2025)}]{Pace2024}
{Pace}, A.~B. 2025, \href{https://doi.org/10.33232/001c.144859}{The Open
  Journal of Astrophysics, 8, 142}

\bibitem[{{Pace} {et~al.}(2022){Pace}, {Erkal}, \& {Li}}]{Pace2022}
{Pace}, A.~B., {Erkal}, D., \& {Li}, T.~S. 2022,
  \href{https://doi.org/10.3847/1538-4357/ac997b}{\apj, 940, 136}

\bibitem[{{Pace} {et~al.}(2020){Pace}, {Kaplinghat}, {Kirby}, {Simon},
  {Tollerud}, {Mu{\~n}oz}, {C{\^o}t{\'e}}, {Djorgovski}, \& {Geha}}]{Pace2020}
{Pace}, A.~B., {Kaplinghat}, M., {Kirby}, E., {et~al.} 2020,
  \href{https://doi.org/10.1093/mnras/staa1419}{\mnras, 495, 3022}

\bibitem[{{Pace} {et~al.}(2021){Pace}, {Walker}, {Koposov}, {Caldwell},
  {Mateo}, {Olszewski}, {Bailey}, \& {Wang}}]{Pace2021}
{Pace}, A.~B., {Walker}, M.~G., {Koposov}, S.~E., {et~al.} 2021,
  \href{https://doi.org/10.3847/1538-4357/ac2cd2}{\apj, 923, 77}

\bibitem[{{Pascale} {et~al.}(2026){Pascale}, {Battaglia}, {Arroyo-Polonio},
  {Vasiliev}, {Nipoti}, \& {Thomas}}]{Pascale2026}
{Pascale}, R., {Battaglia}, G., {Arroyo-Polonio}, J.~M., {et~al.} 2026,
  \href{https://doi.org/10.1051/0004-6361/202660016}{\aap, 710, A291}

\bibitem[{{Perryman} {et~al.}(1997){Perryman}, {Lindegren}, {Kovalevsky},
  {et~al.}}]{Perryman1997}
{Perryman}, M.~A.~C., {Lindegren}, L., {Kovalevsky}, J., {et~al.} 1997, \aap,
  323, L49

\bibitem[{{Piatek} {et~al.}(2002){Piatek}, {Pryor}, {Olszewski},
  {et~al.}}]{Piatek2002}
{Piatek}, S., {Pryor}, C., {Olszewski}, E.~W., {et~al.} 2002,
  \href{https://doi.org/10.1086/344767}{\aj, 124, 3198}

\bibitem[{{Preston} {et~al.}(2019){Preston}, {Collins}, {Ibata}, {Tollerud},
  {Rich}, {Bonaca}, {McConnachie}, {Mackey}, {et~al.}}]{Preston2019}
{Preston}, J., {Collins}, M.~L.~M., {Ibata}, R.~A., {et~al.} 2019,
  \href{https://doi.org/10.1093/mnras/stz2529}{\mnras, 490, 2905}

\bibitem[{{Pryor} \& {Meylan}(1993)}]{Pryor1993}
{Pryor}, C. \& {Meylan}, G. 1993, in Astronomical Society of the Pacific
  Conference Series, Vol.~50, Structure and Dynamics of Globular Clusters, ed.
  S.~G. {Djorgovski} \& G.~{Meylan}, 357

\bibitem[{{Rasmussen} \& {Williams}(2006)}]{RasmussenWilliams2006}
{Rasmussen}, C.~E. \& {Williams}, C.~K.~I. 2006, {Gaussian Processes for
  Machine Learning} (Cambridge, MA: MIT Press)

\bibitem[{{Read} {et~al.}(2021){Read}, {Mamon}, {Vasiliev}, {Watkins},
  {Walker}, {Pe{\~n}arrubia}, {Wilkinson}, {Dehnen}, \& {Das}}]{Read2021}
{Read}, J.~I., {Mamon}, G.~A., {Vasiliev}, E., {et~al.} 2021,
  \href{https://doi.org/10.1093/mnras/staa3663}{\mnras, 501, 978}

\bibitem[{{Read} \& {Steger}(2017)}]{ReadSteger2017}
{Read}, J.~I. \& {Steger}, P. 2017,
  \href{https://doi.org/10.1093/mnras/stx1798}{\mnras, 471, 4541}

\bibitem[{{Riello} {et~al.}(2021){Riello}, {De Angeli}, {Evans},
  {et~al.}}]{Riello2021}
{Riello}, M., {De Angeli}, F., {Evans}, D.~W., {et~al.} 2021,
  \href{https://doi.org/10.1051/0004-6361/202039587}{\aap, 649, A3}

\bibitem[{{Sanderson} {et~al.}(2019){Sanderson}, {Bellini}, {Casertano},
  {et~al.}}]{Sanderson2019}
{Sanderson}, R.~E., {Bellini}, A., {Casertano}, S., {et~al.} 2019,
  \href{https://doi.org/10.1117/1.JATIS.5.4.044005}{Journal of Astronomical
  Telescopes, Instruments, and Systems, 5, 044005}

\bibitem[{{Sanderson} {et~al.}(2026){Sanderson}, {McKinnon}, {Thob},
  {et~al.}}]{Sanderson2026}
{Sanderson}, R.~E., {McKinnon}, K.~A., {Thob}, A.~C.~R., {et~al.} 2026,
  \apjs, submitted [\eprint[arXiv]{2603.12981}]

\bibitem[{{Sandford} {et~al.}(2026){Sandford}, {Li}, {Koposov}, {Hayashi},
  {Pace}, {Erkal}, {Bovy}, {Da Costa}, {et~al.}}]{Sandford2026}
{Sandford}, N.~R., {Li}, T.~S., {Koposov}, S.~E., {et~al.} 2026,
  \href{https://doi.org/10.3847/1538-4357/ae2fe5}{\apj, 998, 47}

\bibitem[{{Simon}(2018)}]{Simon2018}
{Simon}, J.~D. 2018, \href{https://doi.org/10.3847/1538-4357/aacdfb}{\apj, 863,
  89}

\bibitem[{{Simon}(2019)}]{Simon2019}
{Simon}, J.~D. 2019,
  \href{https://doi.org/10.1146/annurev-astro-091918-104453}{\araa, 57, 375}

\bibitem[{{Simon} {et~al.}(2017){Simon}, {Li}, {Drlica-Wagner}, {Bechtol},
  {Marshall}, {James}, {Wang}, {Strigari}, {et~al.}}]{Simon2017}
{Simon}, J.~D., {Li}, T.~S., {Drlica-Wagner}, A., {et~al.} 2017,
  \href{https://doi.org/10.3847/1538-4357/aa5be7}{\apj, 838, 11}

\bibitem[{{Simon} {et~al.}(2020){Simon}, {Li}, {Erkal}, {Pace},
  {Drlica-Wagner}, {James}, {Marshall}, {Bechtol}, {et~al.}}]{Simon2020}
{Simon}, J.~D., {Li}, T.~S., {Erkal}, D., {et~al.} 2020,
  \href{https://doi.org/10.3847/1538-4357/ab7ccb}{\apj, 892, 137}

\bibitem[{{Smith} {et~al.}(2026){Smith}, {McConnachie}, {de Boer}, {Chambers},
  {Gwyn}, {Hildebrandt}, {Jensen}, {Magnier}, {Martin}, {Viswanathan}, \&
  {Zhang}}]{Smith2026}
{Smith}, S.~E.~T., {McConnachie}, A.~W., {de Boer}, T., {et~al.} 2026,
  \apj, in press [\eprint[arXiv]{2611.34775}]

\bibitem[{{Sohn} {et~al.}(2012){Sohn}, {Anderson}, \& {van der
  Marel}}]{Sohn2012}
{Sohn}, S.~T., {Anderson}, J., \& {van der Marel}, R.~P. 2012,
  \href{https://doi.org/10.1088/0004-637X/753/1/7}{\apj, 753, 7}

\bibitem[{{Sohn} {et~al.}(2013){Sohn}, {Besla}, {van der Marel},
  {et~al.}}]{Sohn2013}
{Sohn}, S.~T., {Besla}, G., {van der Marel}, R.~P., {et~al.} 2013,
  \href{https://doi.org/10.1088/0004-637X/768/2/139}{\apj, 768, 139}

\bibitem[{{Spencer} {et~al.}(2018){Spencer}, {Mateo}, {Olszewski}, {Walker},
  {McConnachie}, \& {Kirby}}]{Spencer2018}
{Spencer}, M.~E., {Mateo}, M., {Olszewski}, E.~W., {et~al.} 2018,
  \href{https://doi.org/10.3847/1538-3881/aae3e4}{\aj, 156, 257}

\bibitem[{{Strigari} {et~al.}(2007){Strigari}, {Bullock}, \&
  {Kaplinghat}}]{Strigari2007}
{Strigari}, L.~E., {Bullock}, J.~S., \& {Kaplinghat}, M. 2007,
  \href{https://doi.org/10.1086/512976}{\apjl, 657, L1}

\bibitem[{{Thompson} {et~al.}(2016){Thompson}, {Ryan}, \&
  {Sibbons}}]{Thompson2016}
{Thompson}, G.~P., {Ryan}, S.~G., \& {Sibbons}, L.~F. 2016,
  \href{https://doi.org/10.1093/mnras/stw1193}{\mnras, 462, 3376}

\bibitem[{{Tollerud} {et~al.}(2012){Tollerud}, {Beaton}, {Geha}, {Bullock},
  {Guhathakurta}, {Kalirai}, {Majewski}, {Kirby}, {et~al.}}]{Tollerud2012}
{Tollerud}, E.~J., {Beaton}, R.~L., {Geha}, M.~C., {et~al.} 2012,
  \href{https://doi.org/10.1088/0004-637X/752/1/45}{\apj, 752, 45}

\bibitem[{{Tolstoy} {et~al.}(2025){Tolstoy}, {Battaglia}, {Arroyo-Polonio},
  {Brown}, {van Essen}, {Massari}, {Sk{\'u}lad{\'o}ttir}, {Irwin}, {Taibi}, \&
  {Pritchard}}]{Tolstoy2025}
{Tolstoy}, E., {Battaglia}, G., {Arroyo-Polonio}, J.~M., {et~al.} 2025,
  \href{https://doi.org/10.1051/0004-6361/202554176}{\aap, 698, A53}

\bibitem[{{Tolstoy} {et~al.}(2023){Tolstoy}, {Sk{\'u}lad{\'o}ttir},
  {Battaglia}, {Brown}, {Massari}, {Irwin}, {Starkenburg}, {Salvadori}, {Hill},
  {Jablonka}, {Salaris}, {van Essen}, {Olsthoorn}, {Helmi}, \&
  {Pritchard}}]{Tolstoy2023}
{Tolstoy}, E., {Sk{\'u}lad{\'o}ttir}, {\'A}., {Battaglia}, G., {et~al.} 2023,
  \href{https://doi.org/10.1051/0004-6361/202245717}{\aap, 675, A49}

\bibitem[{{van der Marel} {et~al.}(2012){van der Marel}, {Fardal}, {Besla},
  {Beaton}, {Sohn}, {Anderson}, {Brown}, \& {Guhathakurta}}]{vanderMarel2012}
{van der Marel}, R.~P., {Fardal}, M., {Besla}, G., {et~al.} 2012,
  \href{https://doi.org/10.1088/0004-637X/753/1/8}{\apj, 753, 8}

\bibitem[{{van der Marel} {et~al.}(2019){van der Marel}, {Fardal}, {Sohn},
  {et~al.}}]{vanderMarel2019}
{van der Marel}, R.~P., {Fardal}, M.~A., {Sohn}, S.~T., {et~al.} 2019,
  \href{https://doi.org/10.3847/1538-4357/ab001b}{\apj, 872, 24}

\bibitem[{{Vasiliev}(2023)}]{Vasiliev2023}
{Vasiliev}, E. 2023, \href{https://doi.org/10.3390/galaxies11020059}{Galaxies,
  11, 59}

\bibitem[{{Vasiliev} \& {Baumgardt}(2021)}]{Vasiliev2021}
{Vasiliev}, E. \& {Baumgardt}, H. 2021,
  \href{https://doi.org/10.1093/mnras/stab1475}{\mnras, 505, 5978}

\bibitem[{{Vasiliev} \& {Belokurov}(2020)}]{VasilievBelokurov2020}
{Vasiliev}, E. \& {Belokurov}, V. 2020,
  \href{https://doi.org/10.1093/mnras/staa2114}{\mnras, 497, 4162}

\bibitem[{{Virtanen} {et~al.}(2020){Virtanen}, {Gommers}, {Oliphant},
  {et~al.}}]{Virtanen2020}
{Virtanen}, P., {Gommers}, R., {Oliphant}, T.~E., {et~al.} 2020,
  \href{https://doi.org/10.1038/s41592-019-0686-2}{Nature Methods, 17, 261}

\bibitem[{{Vitral}(2021)}]{Vitral2021}
{Vitral}, E. 2021, \href{https://doi.org/10.1093/mnras/stab947}{\mnras, 504,
  1355}

\bibitem[{{Vitral} {et~al.}(2024){Vitral}, {van der Marel}, {Sohn},
  {Libralato}, {del Pino}, {Watkins}, {Bellini}, {Walker}, {Besla},
  {Pawlowski}, \& {Mamon}}]{Vitral2024}
{Vitral}, E., {van der Marel}, R.~P., {Sohn}, S.~T., {et~al.} 2024,
  \href{https://doi.org/10.3847/1538-4357/ad571c}{\apj, 970, 1}

\bibitem[{{Vitral} {et~al.}(2026){Vitral}, {van der Marel}, {Sohn},
  {Pe{\~n}arrubia}, {Patel}, {Watkins}, {Libralato}, {McKinnon}, {Bellini},
  {del Pino}, \& {Bennet}}]{Vitral2026}
{Vitral}, E., {van der Marel}, R.~P., {Sohn}, S.~T., {et~al.} 2026,
  \href{https://doi.org/10.3847/1538-4357/ae1f8a}{\apj, 998, 206}

\bibitem[{{Walker} {et~al.}(2023){Walker}, {Caldwell}, {Mateo}, {Olszewski},
  {Pace}, {Bailey}, {Koposov}, \& {Roederer}}]{Walker2023}
{Walker}, M.~G., {Caldwell}, N., {Mateo}, M., {et~al.} 2023,
  \href{https://doi.org/10.3847/1538-4365/acdd79}{\apjs, 268, 19}

\bibitem[{{Walker} {et~al.}(2008){Walker}, {Mateo}, \&
  {Olszewski}}]{Walker2008}
{Walker}, M.~G., {Mateo}, M., \& {Olszewski}, E.~W. 2008,
  \href{https://doi.org/10.1086/595586}{\apjl, 688, L75}

\bibitem[{{Walker} {et~al.}(2009){Walker}, {Mateo}, \&
  {Olszewski}}]{Walker2009a}
{Walker}, M.~G., {Mateo}, M., \& {Olszewski}, E.~W. 2009,
  \href{https://doi.org/10.1088/0004-6256/137/2/3100}{\aj, 137, 3100}

\bibitem[{{Walker} {et~al.}(2006){Walker}, {Mateo}, {Olszewski}, {Bernstein},
  {Wang}, \& {Woodroofe}}]{Walker2006}
{Walker}, M.~G., {Mateo}, M., {Olszewski}, E.~W., {et~al.} 2006,
  \href{https://doi.org/10.1086/500193}{\aj, 131, 2114}

\bibitem[{{Walker} {et~al.}(2015){Walker}, {Olszewski}, \&
  {Mateo}}]{Walker2015}
{Walker}, M.~G., {Olszewski}, E.~W., \& {Mateo}, M. 2015,
  \href{https://doi.org/10.1093/mnras/stv099}{\mnras, 448, 2717}

\bibitem[{{Warfield} {et~al.}(2026{\natexlab{a}}){Warfield}, {Kallivayalil},
  {Sohn}, {et~al.}}]{Warfield2026}
{Warfield}, J.~T., {Kallivayalil}, N., {Sohn}, S.~T., {et~al.}
  2026{\natexlab{a}}, \apj, submitted [\eprint[arXiv]{2611.28381}]

\bibitem[{{Warfield} {et~al.}(2023){Warfield}, {Kallivayalil}, {Zivick},
  {et~al.}}]{Warfield2023}
{Warfield}, J.~T., {Kallivayalil}, N., {Zivick}, P., {et~al.} 2023,
  \href{https://doi.org/10.1093/mnras/stac3647}{\mnras, 519, 1189}

\bibitem[{{Warfield} {et~al.}(2026{\natexlab{b}}){Warfield}, {McKinnon},
  {Sohn}, {et~al.}}]{Warfield2026DracoII}
{Warfield}, J.~T., {McKinnon}, K.~A., {Sohn}, S.~T., {et~al.}
  2026{\natexlab{b}}, \href{https://doi.org/10.3847/1538-4357/ae29f2}{\apj,
  998, 3}

\bibitem[{{Wenger} {et~al.}(2000){Wenger}, {Ochsenbein}, {Egret}, {Dubois},
  {Bonnarel}, {Borde}, {Genova}, {Jasniewicz}, {et~al.}}]{Wenger2000}
{Wenger}, M., {Ochsenbein}, F., {Egret}, D., {et~al.} 2000,
  \href{https://doi.org/10.1051/aas:2000332}{\aaps, 143, 9}

\bibitem[{{Wheeler} {et~al.}(2017){Wheeler}, {Pace}, {Bullock},
  {et~al.}}]{Wheeler2017}
{Wheeler}, C., {Pace}, A.~B., {Bullock}, J.~S., {et~al.} 2017,
  \href{https://doi.org/10.1093/mnras/stw2583}{\mnras, 465, 2420}

\bibitem[{{Zivick} {et~al.}(2021){Zivick}, {Kallivayalil}, \& {van der
  Marel}}]{Zivick2021}
{Zivick}, P., {Kallivayalil}, N., \& {van der Marel}, R.~P. 2021,
  \href{https://doi.org/10.3847/1538-4357/abe1bb}{\apj, 910, 36}

\end{thebibliography}
\end{document}